\documentclass[pdflatex,iicol,sn-nature]{sn-jnl}
\newif\ifWithSI
\WithSItrue
\usepackage{newtxtext,newtxmath}%
\usepackage{graphicx}%
\usepackage{multirow}%
\usepackage{amsmath,amsfonts}%
\usepackage{mathrsfs}%
\usepackage{xcolor}%
\usepackage{textcomp}%
\usepackage{manyfoot}%
\usepackage{booktabs}%
\usepackage{array}%
\usepackage{stfloats}%
\usepackage{flushend}%
\graphicspath{{./figures/}}

\renewcommand{\addressfont}{\normalfont\fontsize{9.5bp}{12bp}\selectfont\titraggedcenter}%
\AtBeginDocument{\fontsize{9.2}{10.9}\selectfont
  \def\bibfont{\fontsize{9}{9.35}\selectfont\clubpenalty=10000\widowpenalty=10000 }}%
\unnumbered%

\DeclareRobustCommand{\SIonly}[1]{\ifWithSI#1\fi}
\DeclareRobustCommand{\SIchoice}[2]{\ifWithSI#1\else#2\fi}
\DeclareRobustCommand{\SIsec}[1]{\hyperref[#1]{Supplementary Sec.~\ref*{#1}}}
\ifWithSI
  \usepackage{xurl,bm}
  \usepackage[labelstoglobalaux]{bibunits}
  \let\SIaddtocontents\addtocontents
  \renewcommand{\addtocontents}[2]{}
\fi

\begin{document}

\title[Building fault-tolerant quantum computers: a systems roadmap]{Building fault-tolerant quantum computers: a systems roadmap}

\author[1]{\fnm{Zhou} \sur{You}}
\equalcont{These authors contributed equally to this work.}

\author[2]{\fnm{Ruipeng} \sur{Xing}}
\equalcont{These authors contributed equally to this work.}

\author[3]{\fnm{Bujiao} \sur{Wu}}

\author[4]{\fnm{Zichen} \sur{He}}

\author[5]{\fnm{Haipeng} \sur{Xie}}

\author[4,6]{\fnm{Pei} \sur{Zeng}}

\author*[7]{\fnm{Xiaoxia} \sur{Cai}}

\author*[5]{\fnm{Ying} \sur{Li}}

\author*[1]{\fnm{Xiao} \sur{Yuan}}

\author*[1]{\fnm{Yuan} \sur{Yao}}

\equalcontfalse

\affil[1]{Center on Frontiers of Computing Studies, School of Computer Science, Peking University, Beijing 100871, China}
\affil[2]{Beijing Yuanjie Exploration Quantum Technology Co., Ltd., Beijing 100800, China}
\affil[3]{International Quantum Academy, Shenzhen, 518048, China}
\affil[4]{Institute of Natural Sciences, Shanghai Jiao Tong University, Shanghai 200240, China}
\affil[5]{Graduate School of China Academy of Engineering Physics, Beijing 100193, China}
\affil[6]{School of Physics and Astronomy, Shanghai Jiao Tong University, Shanghai 200240, China}
\affil[7]{Institute of High Energy Physics, Chinese Academy of Sciences, Beijing 100049, China}

\makeatletter
\providecommand{\RoadmapMail}[1]{\href{mailto:#1}{#1}}
\providecommand{\RoadmapMainAuthorNotes}{%
  \renewcommand{\footnoterule}{%
    \kern-3pt\hrule width .36\columnwidth height .4pt\kern2.6pt}%
  \begingroup
    \renewcommand{\thefootnote}{}%
    \long\def\@makefntext##1{\noindent##1}%
    \footnotetext[0]{%
      \normalfont\fontsize{8.5}{10.2}\selectfont
      \begin{tabular}{@{}l@{\enspace}l@{}}
        \textsuperscript{\textdagger} & These authors contributed equally to this work.\\
        \textsuperscript{*} & Correspondence to Xiaoxia Cai (\RoadmapMail{xxcai@ihep.ac.cn}),\\
        & Ying Li (\RoadmapMail{yli@gscaep.ac.cn}),\\
        & Xiao Yuan (\RoadmapMail{xiaoyuan@pku.edu.cn})\\
        & and Yuan Yao (\RoadmapMail{yuan.yao@pku.edu.cn}).
      \end{tabular}}%
  \endgroup}
\makeatother

\abstract{Progress toward fault-tolerant quantum computing has largely been driven by improvements in physical qubit operations and demonstrations of quantum error suppression for a single logical encoding. As quantum processors advance from isolated logical operations toward large-scale fault-tolerant computation, the challenge increasingly extends beyond quantum hardware to the architecture of integrated quantum--classical execution. Yet it remains unclear which architectural functions are intrinsic to fault-tolerant computation, which arise from limitations of existing hardware, and how the architecture should evolve as these limitations are overcome. Here we propose a hardware-agnostic, three-stage architectural framework, centered on explicit \emph{commit points}, that separates the intrinsic requirements of fault-tolerant computation from hardware-dependent mechanisms. We establish three workload-level criteria---logical reliability, closed-loop timing, and resource overhead---to assess architectural requirements and determine when architectural transitions become feasible. Within this framework, the core execution loop is intrinsic to fault-tolerant computation, whereas the necessity of additional architectural mechanisms depends on hardware capabilities. Cross-platform analyses illustrate how advances in hardware capabilities shift system bottlenecks and reshape architectural requirements. This roadmap establishes a foundation for the co-design and evolution of quantum hardware and classical architectures toward scalable fault-tolerant quantum computing.}

\maketitle
\RoadmapMainAuthorNotes

\section{Introduction}
As quantum hardware advances toward fault tolerance, the central challenge of quantum computing is shifting from improving physical operations to establishing system-level computational capabilities. Experimental efforts have long focused on reducing errors in initialization, gates, and readout to levels compatible with quantum error correction. Several platforms have now reached this regime for certain encoded operations. Superconducting circuits have suppressed logical memory errors exponentially across tested code distances~\cite{acharya2025quantum} and demonstrated magic-state preparation~\cite{ye2023magic,rosenfeld2025cultivation} and lattice surgery~\cite{wang2026lattice,lin2026surface}. Reconfigurable neutral-atom arrays have realized logical entangling operations and zoned architectures~\cite{bluvstein2024logical,bluvstein2026architecture}, and trapped-ion processors have demonstrated fault-tolerant logical teleportation~\cite{ryananderson2024teleportation}. Meanwhile, photonic approaches are advancing modular networking~\cite{aghaeerad2025photonic} and bosonic encodings are advancing hardware-efficient error correction~\cite{putterman2025bosonic}. Despite these advances, platforms differ substantially in clock speed, qubit connectivity, dominant error channels, measurement latency, and external control bandwidth. Progress toward fault-tolerant quantum computing (FTQC) must therefore be assessed not only through physical and logical operation fidelities, but also through the ability of an integrated system to sustain reliable and scalable computation.

The transition from quantum error suppression to universal fault-tolerant computation introduces fundamental dependencies between quantum execution and classical processing. In quantum memory experiments, syndrome extraction follows a predetermined sequence, primarily imposing throughput requirements on classical decoding rather than requiring a correction before each subsequent operation. Adaptive logical computation, by contrast, introduces measurement-dependent execution decisions that must be resolved within specific deadlines~\cite{litinski2019game}. For example, magic-state-based non-Clifford operations require measurement-dependent corrections or subsequent execution choices. These dependencies impose latency constraints beyond the throughput requirements of quantum error correction (QEC). On a 72-qubit Willow superconducting processor, real-time decoding kept pace with $1.1~\mu\mathrm{s}$ syndrome rounds in a distance-5 memory, yet returned the final correction an average of $63~\mu\mathrm{s}$ after the decoder received the final round's data~\cite{acharya2025quantum}, illustrating the distinction between decoding throughput and feedback latency. In adaptive computation, these timing constraints extend across decoding backlogs and the full classical processing chain, from signal acquisition and decoding to control dispatch~\cite{terhal2015quantum,skoric2023parallel,battistel2023real}. Scalable fault-tolerant computation therefore requires an integrated quantum--classical architecture that jointly satisfies logical reliability, closed-loop timing, and resource constraints.

Existing studies have addressed important aspects of fault-tolerant system design, but the implications of hardware advances for architectural requirements remain less clear. These efforts include a hardware-agnostic architecture linking logical programs, fault tolerance and physical execution~\cite{wang2026threeLayer}, compilation and layout frameworks~\cite{litinski2019game,tang2026lowcost}, and resource estimates for specific algorithms~\cite{beverland2022assessing,gidney2025factor,sun2026crossover}. Despite these advances, two fundamental architectural questions remain open. First, how should quantum and classical components coordinate during fault-tolerant execution across hardware platforms with diverse physical characteristics and control constraints? Second, which architectural functions are intrinsic to fault-tolerant computation, and which arise from current hardware limitations and can evolve as these limitations are overcome? Both questions involve coupled requirements on logical reliability, closed-loop timing, and resource overhead across different hardware platforms and timescales. Addressing them requires a unified architectural framework that connects hardware capabilities, system-level execution requirements, and architectural evolution.

\begin{figure*}[t]
\centering
\includegraphics[width=0.95\textwidth]{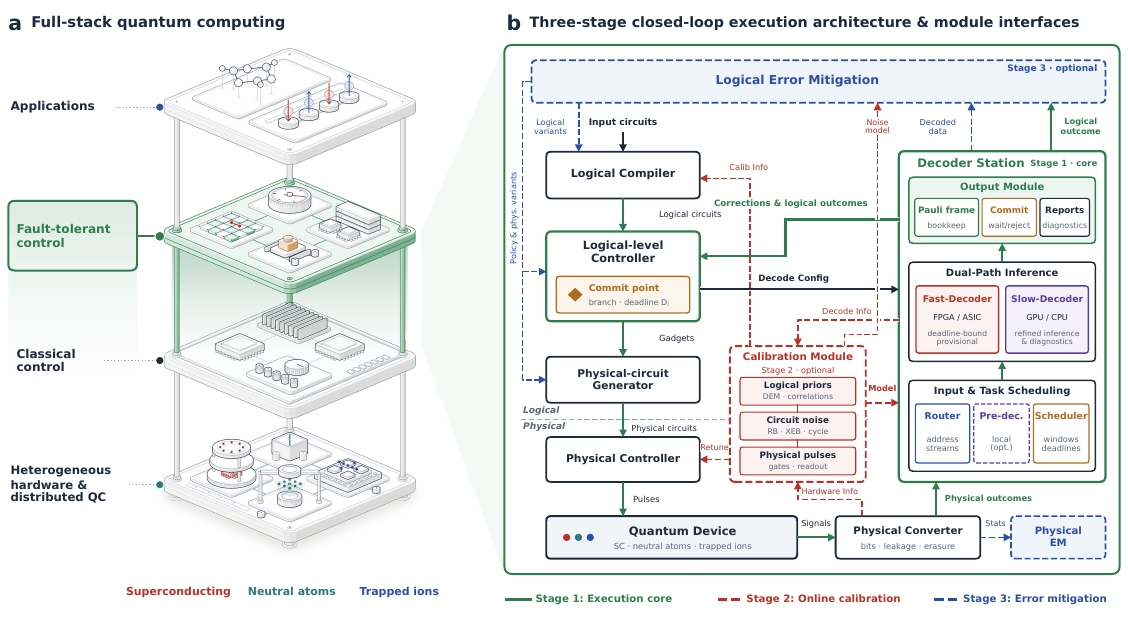}
\caption{\textbf{Closed-loop fault-tolerant architecture within the quantum computing stack.} \textbf{a},~Full-stack view placing the fault-tolerant control layer between heterogeneous hardware platforms (superconducting, neutral-atom, and trapped-ion processors, with optical links for modular scaling) and classical control electronics below, and quantum applications above. Decoding and calibration interface directly with lower-level classical control. \textbf{b},~Three-stage functional architecture showing the \emph{Logical/Physical} boundary and named interfaces. \emph{Stage~1} (solid green) forms the execution core from compilation and logical control (with \emph{commit points} and deadlines $D_i$ for decisions indexed by $i$) through physical execution and readout conversion to the dual-path Decoder Station. \emph{Stage~2} (dashed crimson) adds an optional three-level online Calibration Module (physical pulses, circuit noise, logical priors). \emph{Stage~3} (dashed blue) adds optional Logical and Physical Error Mitigation across repeated executions. The application can also receive the final logical outcome directly.}
\label{fig:hero}
\end{figure*}

Here we propose a hardware-agnostic, three-stage architectural framework for the design and evolution of fault-tolerant quantum computing systems (Fig.~\ref{fig:hero}). The framework provides a unified organization of quantum and classical components, captures platform-dependent constraints, and derives the corresponding software and runtime requirements. We establish three workload-level criteria---logical reliability, closed-loop timing, and resource overhead---to assess architectural requirements and guide architectural evolution. Within this framework, we identify the core execution loop as an intrinsic architectural requirement, while additional mechanisms compensate for gaps between hardware capabilities and workload demands. As these gaps narrow, additional mechanisms may be simplified, integrated, or eliminated. This distinction reveals two qualitatively different forms of technological progress: improvements that enhance performance within an existing architecture, and advances that fundamentally change architectural requirements. Timing models across three quantum computing platforms illustrate how diverse hardware capabilities give rise to distinct execution bottlenecks and opportunities for architectural evolution. Together, these results establish a roadmap for the co-design and evolution of quantum hardware and classical architectures toward scalable fault-tolerant quantum computing.

\section{Fault-tolerant architecture and software-layer requirements}

A central requirement of fault-tolerant quantum computing is to establish and maintain a reliable logical abstraction over imperfect physical hardware. Unlike conventional classical computing, where hardware errors are largely managed below the architectural abstraction boundary, establishing this abstraction in quantum computing requires coordination across physical execution, logical compilation, decoding, and runtime control. Beyond reliable logical execution, time-varying hardware characteristics and residual logical errors may introduce additional requirements for hardware adaptation and application-level estimation. Figure~\ref{fig:hero}a situates the fault-tolerant control layer between heterogeneous physical hardware and its classical control electronics below and quantum applications above. Figure~\ref{fig:hero}b organizes this layer into three functional stages operating at different scopes and timescales: a required real-time execution core (Stage~1), an optional online calibration loop (Stage~2), and optional error mitigation across repeated executions (Stage~3). This organization separates the intrinsic requirements of fault-tolerant execution from additional mechanisms whose necessity depends on hardware capabilities and workload demands.

\textbf{Stage~1: Core execution.}
Stage~1 establishes the core execution loop that coordinates logical operations, physical execution, decoding, and classical feedback. An algorithm is compiled into a sequence of fault-tolerant logical operations together with their data dependencies (Fig.~\ref{fig:hero}b). The Logical-level Controller schedules these operations, manages ancilla blocks and magic-state supply, and dispatches circuit specifications to the physical control layer driving the quantum device. As the device executes syndrome rounds and logical measurements, the Physical Converter digitizes raw readout signals into indexed syndrome records labeled by operation and round. The Decoder Station interprets these records against the active circuit noise model to infer logical outcomes. Many inferred corrections require only a classical bookkeeping update to the \emph{Pauli frame}, which tracks accumulated Pauli errors in software and adjusts the interpretation of later measurements without altering physical pulses~\cite{knill2005quantum,riesebos2017pauli}. Other outcomes introduce additional execution dependencies. For example, the measurement-dependent Clifford correction associated with a magic-state-based non-Clifford gate may affect subsequent physical instructions. Although such corrections can sometimes be deferred or tracked in software, the corresponding decoded outcome must be resolved before a dependent operation proceeds. We call this moment in the control flow a \emph{commit point}, binding an adaptive decision to its required syndrome records, subsequent control action, and deadline. Together, these components establish the closed execution loop required for reliable logical computation.

\begin{figure*}[t]
\centering
\includegraphics[width=0.95\textwidth]{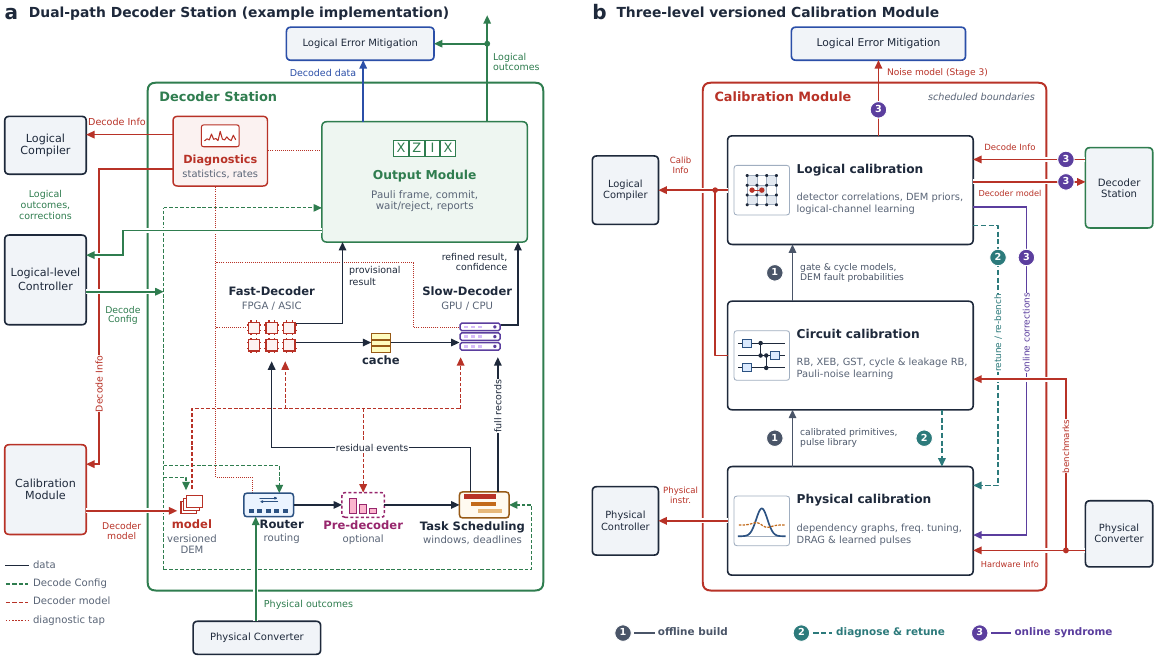}
\caption{\textbf{Internal runtime organization of dual-path decoding and three-level versioned calibration.} \textbf{a},~Example implementation of the Stage~1 Decoder Station: physical outcomes pass through the Router, optional Pre-decoder, and deadline-aware Task Scheduling to a latency-bound Fast-Decoder (FPGA/ASIC) and higher-accuracy Slow-Decoder (GPU/CPU) linked via a result cache. Task Scheduling retains the unfiltered records for the slow path. The Output Module manages the Pauli frame, commit/wait/reject policy, and reports, while Diagnostics taps rates into \emph{Decode Info} and a versioned store combines circuit definitions from \emph{Decode Config} with priors from the \emph{Decoder model} to form a detector error model (DEM). \textbf{b},~Three-level Stage~2 Calibration Module coupling physical pulses, circuit benchmarking, and logical priors across offline construction~(1), diagnostic retuning~(2), and online syndrome-driven updates~(3) activated at scheduled boundaries.}
\label{fig:runtime}
\end{figure*}

\textbf{Stage~2: Online calibration.}
Stage~2 extends the core execution loop to maintain reliable logical execution under time-varying hardware conditions. The core Stage~1 loop assumes a characterized device and a matched decoding model. Over long computations, however, hardware parameters drift. Under the conventional surface-code logical error scaling model~\cite{beverland2022assessing}, a uniform $10\%$ rise in physical error rates at fixed threshold can roughly double the logical error rate of a distance-15 surface code. Where drift threatens the workload error budget, Stage~2 integrates a three-level online calibration module (Fig.~\ref{fig:runtime}b) that closes feedback across physical control pulses, circuit-level error parameters, and the error probabilities assumed by the decoder (decoder priors) across offline construction, diagnostic retuning, and online syndrome-driven loops~\cite{kelly2016scalable,dai2021calibration,sivak2024optimization,bhardwaj2026adaptive,sivak2026reinforcement}. Integrating calibration into a live fault-tolerant stack imposes strict software consistency requirements. Applying updated pulse parameters or decoder priors arbitrarily mid-round may introduce inconsistencies between the active circuit configuration, physical control parameters, and decoder weights. Control updates must therefore activate only at scheduled update boundaries, every decoding task must bind to the model versions active when its syndrome records were acquired, and priors fitted from syndrome data should be validated on independent syndrome records before deployment. The necessity of Stage~2 therefore depends on hardware stability, workload duration, and logical reliability requirements.

\textbf{Stage~3: Error mitigation.}
Stage~3 addresses residual errors at the level of application observables. Even with active error correction and, where necessary, online calibration, near-term fault-tolerant processors may operate at limited code distances where residual logical errors still bias application observables. Stage~3 optionally adds physical or logical error mitigation~\cite{temme2017mitigation,li2017variational,piveteau2021encoded,suzuki2022universal} across repeated runs of a circuit. Quantum error correction protects the encoded logical state within each run, whereas error mitigation combines results from many runs to reduce the bias of an estimated observable at the cost of more samples. Its primary software requirements are outer-loop orchestration: interleaving circuit variants, tracking calibration versions across shots, and managing total sampling budgets alongside Stage~1 execution. The necessity of Stage~3 depends on residual logical errors, application-level accuracy requirements, and the available sampling budget.

While the three stages define the functional organization of the architecture, their practical realization across heterogeneous quantum computing platforms imposes additional requirements on hardware abstraction, runtime execution, and classical inference.

\textbf{Hardware abstraction.}
A hardware-independent architecture requires well-defined interfaces that preserve common logical execution semantics while accommodating platform-specific capabilities and constraints. Below the Physical-circuit Generator, each platform implements logical operations with its own native primitives, such as joint parity measurements between neighboring encoded blocks (lattice surgery) on fixed superconducting grids, or transversal gates between atoms or ions transported into a shared interaction zone. Above the Physical Converter, syndrome records carry platform-specific flags, such as leakage or atom loss, in a common indexed format. Commit-point deadlines are specified according to platform-specific timing constraints, allowing one logical scheduling framework to accommodate both microsecond and millisecond syndrome rounds. These interfaces provide a unified representation of logical operations, measurement records, and execution constraints while accommodating differences in their physical implementations.

\textbf{Dynamic execution.}
Efficient fault-tolerant execution requires distinguishing \emph{real-time performance} from \emph{dynamic execution}. Real-time performance is a timing property: the classical pipeline must sustain the incoming syndrome rate without unbounded backlog and deliver adaptive decisions before their deadlines~\cite{terhal2015quantum,skoric2023parallel,battistel2023real}. Dynamic execution is an ordering property: independent activities proceed concurrently and synchronize at data dependencies, subject to available hardware resources~\cite{wu2024lego,liyanage2025network}. While one logical block awaits a decoded outcome at a commit point, the Logical-level Controller should continue dispatching independent operations, advancing syndrome rounds on idle logical qubits, and preparing resource states for upcoming gates. Supporting this concurrency places two requirements on upper-layer software. The compiler must expose a dependency graph instead of a strictly sequential instruction list. In turn, the controller must maintain active circuit metadata (labeled \emph{Decode Config} in Figs.~\ref{fig:hero}b and~\ref{fig:runtime}a) so the Decoder Station can match each incoming record stream to its logical observables and syndrome rounds. These software capabilities allow the runtime system to satisfy real-time constraints without unnecessarily blocking independent logical operations.

\textbf{Dual-path decoding.}
The coordination between logical execution and online calibration motivates a decoding infrastructure that supports both latency-critical inference and longer-timescale diagnostic feedback (Fig.~\ref{fig:runtime}a). Inside Stage~1, the Decoder Station routes syndrome records, partitions continuous histories into overlapping decoding windows~\cite{skoric2023parallel}, and separates inference into fast and slow paths. The fast path, typically implemented on dedicated field-programmable gate arrays (FPGAs), application-specific integrated circuits (ASICs), or streaming accelerators, prioritizes low latency to deliver timely Pauli-frame updates and commit-point decisions on the critical path. The slow path retains broader measurement histories and runs decoders that model correlated errors off the immediate critical path. This separation serves two architectural purposes. First, when a dependent physical action has not yet been triggered, refined estimates from the slow path can update pending logical decisions or Pauli frames before they take effect. Second, richer syndrome statistics collected over longer windows can support diagnostic inference of drifting physical error rates, crosstalk, and correlated faults. That diagnostic stream forms the software interface between Stage~1 decoding and Stage~2 calibration (Fig.~\ref{fig:runtime}b). The dual-path organization thus provides a mechanism for coordinating real-time logical inference with longer-timescale hardware diagnostics.

Together, the three-stage architecture and its associated software requirements provide a unified framework for fault-tolerant quantum execution across heterogeneous hardware platforms. While the core execution loop constitutes an intrinsic architectural requirement, the necessity and complexity of additional mechanisms depend on hardware capabilities and workload demands. This distinction provides the basis for evaluating architectural requirements and understanding how fault-tolerant architectures can evolve as hardware improves.

\section{Workload-level criteria and architectural evolution}

\begin{figure*}[t]
\centering
\includegraphics[width=0.96\textwidth]{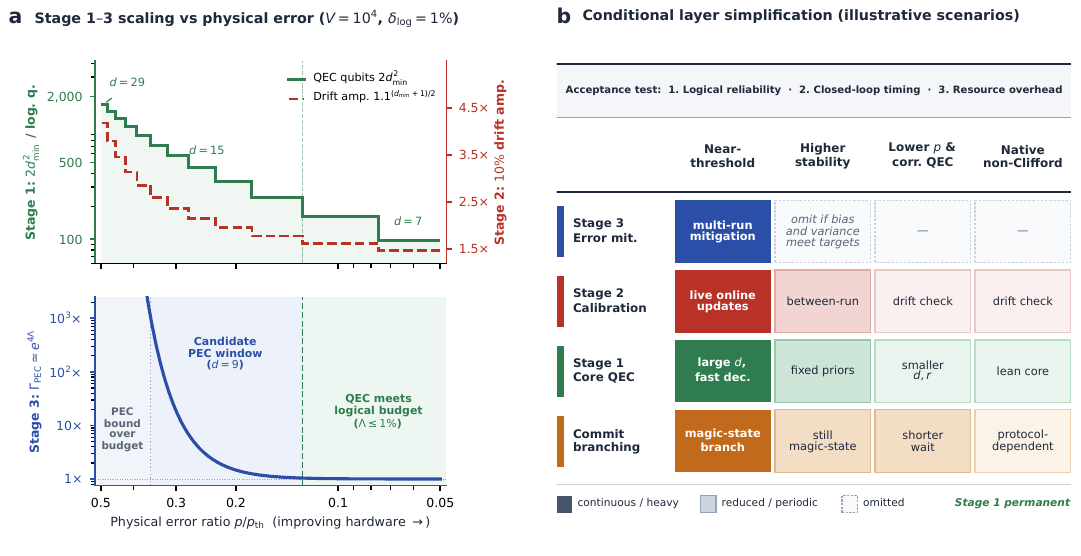}
\caption{\textbf{Quantitative overhead scaling and conditional architectural simplification.} \textbf{a},~Surface-code resource and error-mitigation scaling for a fixed benchmark workload ($V=10^4$ logical qubit-steps, logical failure budget $\delta_{\mathrm{log}}=1\%$) under the phenomenological error model $P(d)=0.03\,(p/p_{\mathrm{th}})^{(d+1)/2}$ per logical qubit per $d$-round logical time step~\cite{beverland2022assessing}. Here $d$ is the code distance, $p$ the physical error rate and $p_{\mathrm{th}}$ the threshold. \emph{Top}: for the minimum odd code distance $d_{\min}\ge 3$ satisfying $VP(d)\le \delta_{\mathrm{log}}$, estimated physical-qubit count per patch $2d_{\min}^2$ (green solid) and $10\%$ relative physical-drift amplification $1.1^{(d_{\min}+1)/2}$ at fixed $d$ and $p_{\mathrm{th}}$ (crimson dashed) both fall steeply as $p/p_{\mathrm{th}}$ improves left to right. \emph{Bottom}: at a fixed near-term distance cap $d=9$, assuming independent, characterized weak stochastic logical Pauli noise of total rate $P(9)$ per qubit-step (expected error count $\Lambda=VP(9)$), probabilistic error cancellation (PEC) with ideal Pauli corrections gives a variance bound with overhead factor $\Gamma_{\mathrm{PEC}}\simeq e^{4\Lambda}$~\cite{suzuki2022universal,piveteau2021encoded}. Shading distinguishes the regime in which the bound exceeds an illustrative $10^3\times$ sampling budget, a candidate PEC window for observable estimation, and unmitigated QEC meeting $\Lambda\le 1\%$ (omitting mitigation also depends on observable bias and variance targets).\SIonly{ See \SIsec{subsec:si-resources} for the calculation.} \textbf{b},~Conditional layer-simplification matrix across illustrative hardware-evolution scenarios gated by the three coupled workload-level criteria ($r$, syndrome rounds per logical operation; corr.~QEC, QEC with correlated decoding; scenarios are illustrative and do not map one-to-one onto intervals in~\textbf{a}). Native non-Clifford gates bypass magic-state injection, but the fault-tolerant protocol may still require branching on decoded outcomes.}
\label{fig:evolution}
\end{figure*}

The requirements and evolution of a fault-tolerant architecture are jointly determined by hardware capabilities and computational workload demands. Individual performance metrics, such as physical gate fidelity or average decoder throughput, are insufficient to assess system-level feasibility because reliability, execution timing, and resource overhead are tightly coupled across architectural layers. To evaluate the feasibility of a given architecture and determine whether its mechanisms can be simplified or removed, we establish three coupled workload-level criteria:

\begin{enumerate}
\fontsize{9.2}{10.9}\selectfont
\setlength{\itemsep}{2pt}
\setlength{\parsep}{0pt}
\item \emph{Logical reliability.} Logical errors arising from physical operations, imperfect decoding models, and delayed or incorrect feedback must remain within the workload's failure budget. For workloads involving statistical estimation, the resulting bias and uncertainty of application-level observables must also remain within the required accuracy targets.
\item \emph{Closed-loop timing.} The decoder must keep its queues stable under the workload’s sustained rates, bursts and routing constraints. In addition, each adaptive decision must meet its deadline with the required probability when invoked; average latency alone is insufficient because rare tail delays can cause a long computation to miss a commit point\SIonly{ (\SIsec{subsec:si-deadlines})}.
\item \emph{Physical and control resource overhead.} Physical qubit counts, ancilla and magic-state supply rates, classical compute and communication bandwidth, external control wiring, and total wall-clock runtime must remain within the hardware and operational budgets of the machine.
\end{enumerate}

These three criteria must be evaluated jointly, as improvements in one dimension may introduce additional costs in another. Together, they provide a system-level acceptance test for architectural design and evolution (Fig.~\ref{fig:evolution}). An architectural mechanism can be simplified or removed only if the resulting system continues to satisfy all three criteria for the intended workload.

\textbf{Conditional architectural layers.} The necessity of architectural mechanisms is determined by the gap between hardware capabilities and workload demands, as evaluated through the three workload-level criteria. Within the architecture in Fig.~\ref{fig:hero}b, Stage~1 provides the intrinsic functionality required for reliable logical execution, whereas Stages~2 and~3 address additional requirements arising from hardware limitations and workload demands.
Even within Stage~1, intrinsic functions must be distinguished from their implementation mechanisms. Reliable logical execution requires the suppression of physical errors and the resolution of measurement-dependent operations. In current measurement-based QEC architectures, these functions are realized through syndrome extraction, decoding, Pauli-frame tracking, and feedback control. By contrast, the number of syndrome rounds per logical operation and the density of adaptive commit points on the critical path depend on physical error rates and how non-Clifford gates are implemented. Similarly, Stages~2 and~3 can be simplified, invoked less often, or removed once a leaner stack meets the same criteria. Importantly, architectural simplification must be assessed relative to a fixed target workload. As improved hardware enables larger or deeper computations, the gap between hardware capabilities and workload demands may widen again, reintroducing mechanisms such as online calibration or higher-distance encoding.

First, when higher operation fidelities and device stability prevent parameter drift from eroding the logical error budget during a run (as drift amplification eases at smaller code distance; Fig.~\ref{fig:evolution}a, top), Stage~2 online calibration can relax into between-run maintenance, removing live model-versioning overhead from the runtime loop. Second, once unmitigated logical outputs already satisfy the application's observable accuracy and variance targets (Fig.~\ref{fig:evolution}a, bottom), Stage~3 error mitigation can be omitted, removing its sampling overhead. Third, within Stage~1, lower physical error rates can reduce the code distance needed to reach a target logical error rate~\cite{beverland2022assessing,gidney2025factor} (Fig.~\ref{fig:evolution}a, top), while transversal protocols with correlated decoding can reduce the number of syndrome rounds per logical operation where validated under circuit-level noise~\cite{zhou2025low}. Lighter encoding reduces physical qubit counts, syndrome bandwidth, and classical decoding load.

Hardware and architectural advances can affect fault-tolerant systems in two qualitatively different ways: by improving performance within an existing architecture or by changing the architectural requirements themselves. Beyond reducing execution overhead, such advances can reshape the boundary between physical hardware, classical control, and logical software. At the control interface, a recent theoretical proposal shows that a universal fault-tolerant processor can in principle be driven through a constant number of external control lines addressing a few qubits, with the remaining qubits evolving under a fixed, periodic circuit of local gates~\cite{pattison2026minimal}. Such designs would move much of the control burden, and part of the feedback loop, from external electronics into the chip layout. Improved native qubit connectivity or physical qubit transport similarly lowers logical routing overhead~\cite{bluvstein2026architecture}. If native fault-tolerant non-Clifford gates can replace all magic-state injections in a workload, for example through codes supporting transversal non-Clifford gates with code switching or gauge fixing~\cite{paetznick2013universal,bombin2015gauge}, the system can dispense with magic-state preparation and supply, along with the extra decoding and commit points required for injection (Fig.~\ref{fig:evolution}b). The decoder must still deliver each result before the first operation that depends on it. In our timing models, post-merge syndrome acquisition and decoding limit superconducting feedback, shared readout limits the neutral-atom schedule, and cooling or transport limits the trapped-ion schedule (Table~\ref{tab:platforms}). These examples illustrate that technological progress can not only improve the efficiency of an existing architecture but also change the distribution and necessity of its architectural functions.

\begin{table*}[b]
\caption{\textbf{Illustrative timing models of one adaptive four-qubit workload ($d=15$, 14 non-Clifford rotations).} Models assume ideal decoding accuracy and therefore isolate closed-loop timing bottlenecks and their migration under improved hardware.}\label{tab:platforms}
\footnotesize
\renewcommand{\arraystretch}{1.12}
\begin{tabular*}{\textwidth}{@{\extracolsep{\fill}} >{\bfseries\raggedright\arraybackslash}p{0.19\textwidth} >{\raggedright\arraybackslash}p{0.25\textwidth} >{\raggedright\arraybackslash}p{0.24\textwidth} >{\raggedright\arraybackslash}p{0.24\textwidth} @{}}
\toprule
Platform & Logical operations \& feedback & Reference bottleneck & After hardware or protocol changes \\
\midrule
Superconducting ($1.1~\mu\mathrm{s}$ rounds~\cite{acharya2025quantum}) & Lattice surgery; decoded parity selects $X$ or $Z$ on the correction patch~\cite{litinski2019game} & Batch FPGA decoding and post-merge syndrome wait & Halving the cycle overloads the FPGA; streaming exposes window/links \\
\addlinespace[2.5pt]
Neutral atoms (zoned arrays~\cite{bluvstein2026architecture}) & Transversal gates and teleportation; cross-block syndromes~\cite{cain2024correlated,zhou2025low} & Shared optical readout lane & Exposure overlaps extraction. Fewer rounds cut runtime \\
\addlinespace[2.5pt]
Trapped-ion QCCD (modeled grid~\cite{jones2025architecting,delaney2024scalable}) & Transversal gates and teleportation; cross-block syndromes & Cooling-limited syndrome rounds (masking decoding) & More gate zones, faster cooling and fewer rounds expose ion transport \\
\botrule
\end{tabular*}
\end{table*}

\textbf{Implications for future software stacks and system benchmarks.} Even as runtime compensation layers simplify, the software stack remains essential, with its focus shifting toward hardware-aware compilation, cross-layer code-to-hardware mapping~\cite{tang2026lowcost,sun2026crossover}, lightweight dependency scheduling, and low-latency control interfaces~\cite{caune2026demonstrating,liu2026scalable} tailored to each platform's native capabilities. Evaluating this architectural evolution requires system-level benchmarks that translate the three workload-level criteria into measurable quantities, moving beyond isolated memory lifetimes and offline decoder throughput. System-level benchmarks should jointly report four verifiable quantities on complete adaptive workloads: (i)~logical error rates per operation under realistic circuit-level noise and drift; (ii)~sustained pipeline utilization under multi-block contention; (iii)~full commit-point latency distributions between declared timing endpoints; and (iv)~end-to-end physical qubit, external control, and classical processing overhead per logical operation.

\section{Illustration on three platforms}

\begin{figure*}[t]
\centering
\includegraphics[width=0.88\textwidth]{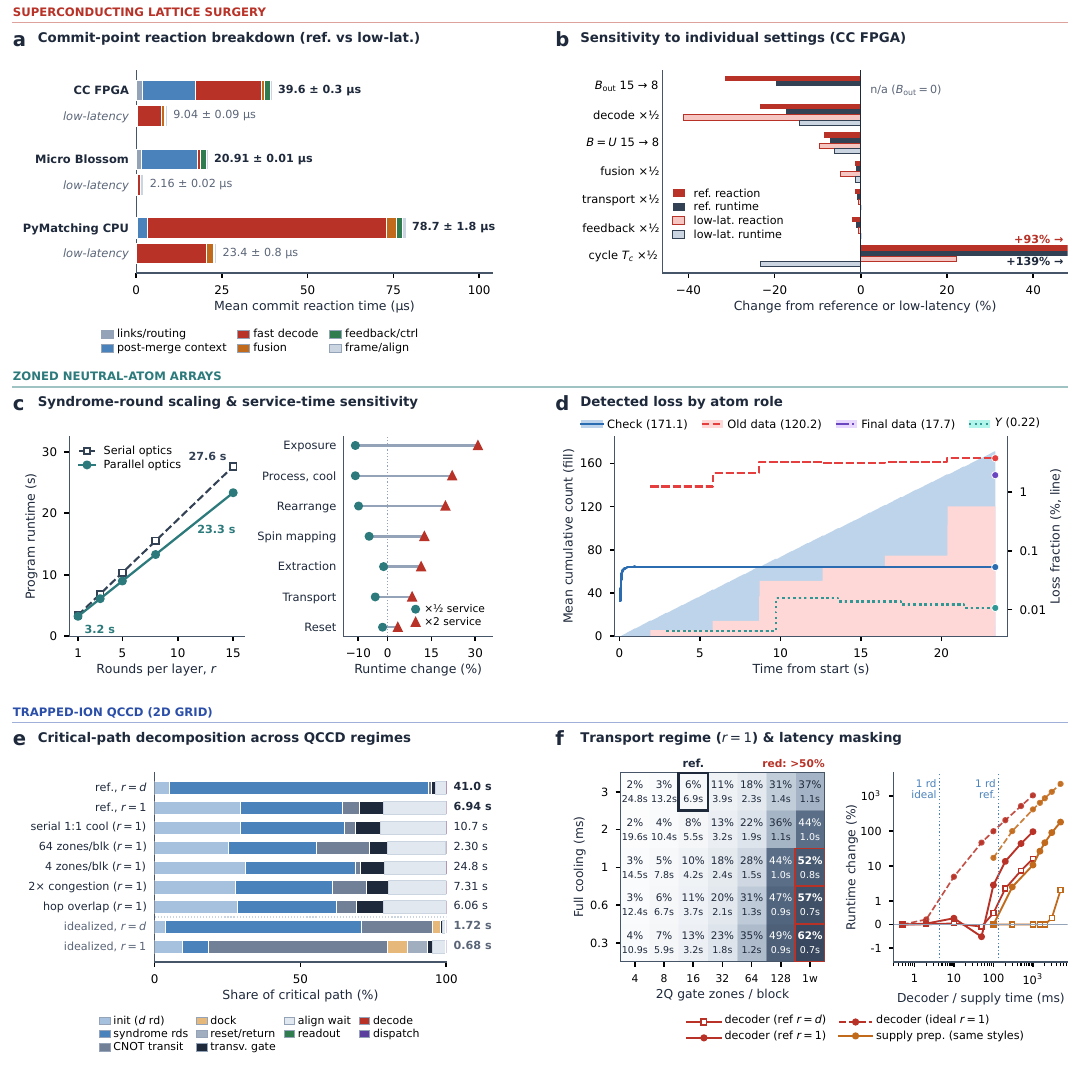}
\caption{\textbf{Cross-platform closed-loop timing, sensitivity, and bottleneck migration ($d=15$, 14 non-Clifford rotations).} \textbf{a},~Superconducting lattice surgery: commit-point reaction breakdown across three decoder stacks, including Collision Clustering (CC) FPGA (14 rotations per seed, mean and approximate 95\% confidence interval across 20 seeds), comparing the reference scenario ($B_{\mathrm{out}}=15$ post-merge rounds) with a low-latency scenario ($B_{\mathrm{out}}=0$, sub-microsecond links, linear batch scaling). Reaction time runs from the end of the merge to the start of the correction-patch measurement and includes cycle alignment. \textbf{b},~CC FPGA sensitivity to individual settings (buffer and hand-over depths $B=U$, syndrome-round period $T_c=1.1~\mu\mathrm{s}$): halving $T_c$ exceeds nominal decoder capacity in the reference scenario ($+93\%$ reaction, $+139\%$ runtime). \textbf{c},~Zoned neutral-atom arrays: time to the logical results versus syndrome rounds per layer $r$ for serial and parallel optics (left), and service-time sensitivity with parallel optics at $r=15$ (right). \textbf{d},~Detected atom loss at $r=15$ with parallel optics. For each role, shading shows the mean cumulative loss count over 1,024 runs (left axis, final means in parentheses). Lines show the percentage lost among site uses recorded so far for that role (right axis, logarithmic). Checks account for the most losses, but old data have the highest loss fraction. \textbf{e},~Trapped-ion QCCD critical-path composition for seed~1 from initialization through final decoding across reference, single-change (including pipelined hop overlap), and idealized regimes. \textbf{f},~Transversal-CNOT transit share and runtime at $r=1$ versus two-qubit (2Q) gate zones per block (left, 1w denotes single-wave gates, other parameters as in the reference, red outlines mark shares $>50\%$) paired with decoder and supply-prep latency masking (right, changes relative to each scenario’s baseline, symmetric-log scale; verticals mark $135.2$ and $4.28~\mathrm{ms}$ single rounds).}
\label{fig:platforms}
\end{figure*}

Two claims above can be checked on a small adaptive workload: that one architecture can serve heterogeneous hardware, and that hardware upgrades move the bottleneck to another subsystem. We map the same four-qubit Ising-model simulation, containing 14 non-Clifford rotations encoded in distance-15 surface codes, onto timing models of three platforms (Fig.~\ref{fig:platforms}\SIchoice{,}{ and} Table~\ref{tab:platforms}\SIonly{ and \hyperref[tab:cross-platform-synthesis]{Supplementary Table~\ref*{tab:cross-platform-synthesis}}}). Because these models assume ideal decoding accuracy, they probe closed-loop timing and selected resource costs.

On a superconducting processor modeled with $1.1~\mu\mathrm{s}$ syndrome rounds~\cite{acharya2025quantum} and FPGA and link timings from refs.~\cite{barber2025real,caune2026demonstrating}, batch decoding and post-merge syndrome acquisition dominate the commit wait (Fig.~\ref{fig:platforms}a\SIonly{ and \SIsec{subsec:example-attribution}}): our reference batch-FPGA model averages $39.6 \pm 0.3~\mu\mathrm{s}$ per commit point (versus $78.7~\mu\mathrm{s}$ for a PyMatching CPU pool), and halving the round time without faster decoding exceeds nominal decoder capacity ($+93\%$ reaction, $+139\%$ runtime; Fig.~\ref{fig:platforms}b). A streaming decoder~\cite{wu2025micro} modeled without separate inter-patch fusion lowers the reference mean to $20.91~\mu\mathrm{s}$ (still dominated by the post-merge syndrome window), whereas a separate low-latency scenario without that lookahead ($B_{\mathrm{out}}=0$) and with a sub-microsecond communication and control budget assembled from prototype timings~\cite{vora2024ml,liu2026scalable,yang2026real} reaches $9.04~\mu\mathrm{s}$ (batch) or $2.16~\mu\mathrm{s}$ (streaming). Decoding still dominates the batch case, while communication, decoder latency and cycle alignment jointly limit the streaming case.

In zoned neutral-atom arrays~\cite{bluvstein2026architecture}, the modeled decoder spends $7.4~\mathrm{ms}$ across the program, whereas the first pair of $ZZ$ commit decisions in our reference trace waits $0.949~\mathrm{s}$ for new syndrome records to pass through a shared optical readout lane\SIonly{ (\SIsec{subsec:tb-execution})}. Accordingly, overlapping readout with extraction reduces runtime from $27.6$ to $23.3~\mathrm{s}$ while halving the extraction time with parallel optics saves only $1.35\%$, and parallel optical readout with fewer rounds cuts runtime to $3.24~\mathrm{s}$ (Fig.~\ref{fig:platforms}c); in our vacuum-loss model (Fig.~\ref{fig:platforms}d), delayed atom-loss detection ($3.12~\mathrm{s}$ median lag on old data carriers) accompanies a rise in refill demand as more rounds are added. With a $150~\mathrm{s}$ mean lifetime based on Ref.~\cite{chiu2025continuous} and a reserve of 297 atoms, full-batch completion falls from $99.8\%$ at $r=11$ to $19.8\%$ at $r=14$ (\SIchoice{\hyperlink{si-atom-sweeps}{Supplementary Fig.~\ref*{fig:tb-sweeps}d}}{Supplementary Fig.~S10d}).

In trapped-ion quantum charge-coupled device (QCCD) processors modeled with shared sympathetic cooling~\cite{ransford2025helios}, post-layer syndrome rounds, dominated by cooling, account for $89\%$ of the $41.0~\mathrm{s}$ reference trace at 15 rounds per layer (Fig.~\ref{fig:platforms}e) and mask decoding delays of tens of milliseconds (Fig.~\ref{fig:platforms}f, right). With single-wave gates, faster cooling and shorter split and merge times, modeled runtime falls by more than an order of magnitude ($1.72~\mathrm{s}$ at $r=d$, $0.68~\mathrm{s}$ at $r=1$), and once fewer syndrome rounds are needed per layer, inter-block ion transport~\cite{delaney2024scalable} overtakes cooling ($62\%$ transversal-CNOT transit, $75\%$ including docking, reset and return but excluding motion within syndrome rounds) while shorter $4.28~\mathrm{ms}$ rounds unmask classical decoding and supply-preparation delays (Fig.~\ref{fig:platforms}e,f\SIonly{ and \SIsec{subsec:qccd-timing}}).

The binding timing constraint thus sits in a different physical layer on each platform, yet surfaces at the same place in the architecture, in the schedule of operations leading to a commit point. Where lower physical error rates permit fewer syndrome rounds at the required logical accuracy, they could shorten this path on all three platforms. More broadly, these contrasts show that there is no single universal bottleneck for fault-tolerant quantum computing. Priorities for hardware and software co-design must diverge across platforms, and within a single platform they shift as individual subsystems improve. A shared logical architecture can unify the upper software stack while leaving lower-level optimization free to follow each platform's changing constraints. Software for fault-tolerant machines should accordingly be designed to meet present workload criteria while allowing individual layers to be simplified or dropped once hardware no longer needs them.

\section{Outlook}

As fault-tolerant quantum computers grow in scale and support a wider range of algorithms, their operation will require closer coordination between quantum hardware and classical control. At the same time, advances in hardware may simplify the architecture needed to execute a given algorithm. A programmable logical processor must protect quantum information throughout a computation and resolve measurement-dependent decisions at the commit points where they first affect execution. These requirements are common to all platforms, although the division of work between quantum hardware, classical control and software will continue to evolve. Compilers and runtime systems will need to adapt to bottlenecks that differ across platforms and shift over time. Some scheduling constraints may disappear when a compiler can replace magic-state injection with a reliable native non-Clifford logical gate. Greater device stability may allow calibration to take place between runs, while lower logical error rates may allow applications to reach the required accuracy without error mitigation. Yet the longer computations made possible by these advances may still require both. As hardware improves, we expect the emphasis of fault-tolerant software to shift from compensating for hardware limitations toward exploiting the native capabilities of each platform and determining how much protection each computation requires. The scope for simplification will depend on whether the resulting system can meet its logical reliability and closed-loop timing requirements within the available resources. Ultimately, hardware and software co-design should expand the range of computations that can be performed reliably with a given resource budget and reduce the cost of performing a given computation to a specified accuracy.

\section*{Data availability}

The simulation data supporting the findings of this study are available from the authors upon reasonable request.

\section*{Code availability}

The code used to run the simulations and analyze the results is available from the authors upon reasonable request.

\ifWithSI
  \flushcolsend\clearpage\raggedcolsend
  \let\addtocontents\SIaddtocontents
  \def\SIincluded{}
  \ifdefined\SIincluded
  \makeatletter
  \def\@extra@b@citeb{.SI}
  \immediate\write\@auxout{\string\gdef\string\@extra@binfo{.SI}}
  \newgeometry{top=.76in,bottom=.76in,left=.75in,right=.75in,columnsep=.24in}
  \pagestyle{empty}
  \def\@oddfoot{\hfil\normalfont\small\thepage\hfil}
  \let\@evenfoot\@oddfoot
  \setlength{\footskip}{24pt}
  \setcounter{page}{1}
  \hypersetup{pageanchor=false,linkcolor=teal,citecolor=teal,urlcolor=teal}
  \setcounter{secnumdepth}{2}
  \setcounter{section}{0}
  \setcounter{equation}{0}
  \setcounter{figure}{0}
  \setcounter{table}{0}
  \renewcommand{\thesubsection}{\Alph{subsection}}
  \def\p@subsection{\thesection\,}
  \renewcommand{\theHsection}{SI.\arabic{section}}
  \renewcommand{\theHsubsection}{\theHsection.\arabic{subsection}}
  \renewcommand{\theHfigure}{SI.\arabic{figure}}
  \renewcommand{\theHtable}{SI.\arabic{table}}
  \renewcommand{\theHequation}{SI.\arabic{equation}}
  \renewcommand{\normalsize}{\@setfontsize\normalsize{10}{12}%
    \abovedisplayskip 10pt plus 2pt minus 5pt\belowdisplayskip\abovedisplayskip
    \abovedisplayshortskip 0pt plus 3pt\belowdisplayshortskip 6pt plus 3pt minus 3pt}
  \normalsize
  \def\sectionfont{\normalfont\bfseries\centering}
  \let\subsectionfont\sectionfont
  \def\@seccntformat#1{\csname the#1\endcsname.\enspace}
  \renewcommand{\bibsection}{\section*{References}\addcontentsline{toc}{section}{References}}
  \def\bibfont{\fontsize{9}{10.5}\selectfont}
  \def\figurecaptionfont{\fontsize{9}{10.5}\selectfont}
  \makeatother
  \begin{bibunit}[unsrt]
\fi
\renewcommand{\thesection}{S\arabic{section}}
\renewcommand{\thefigure}{S\arabic{figure}}
\renewcommand{\thetable}{S\arabic{table}}
\renewcommand{\theequation}{S\arabic{equation}}

\newcommand{\SIpaperTitle}{Supplementary Material for\texorpdfstring{\\}{ }Building fault-tolerant quantum computers: a systems roadmap}
\newcommand{\SIauthorA}{Zhou~You}
\newcommand{\SIauthorB}{Ruipeng~Xing}
\newcommand{\SIauthorC}{Bujiao~Wu}
\newcommand{\SIauthorD}{Zichen~He}
\newcommand{\SIauthorE}{Haipeng~Xie}
\newcommand{\SIauthorF}{Pei~Zeng}
\newcommand{\SIauthorG}{Xiaoxia~Cai}
\newcommand{\SIauthorH}{Ying~Li}
\newcommand{\SIauthorI}{Xiao~Yuan}
\newcommand{\SIauthorJ}{Yuan~Yao}
\newcommand{\SIaddressA}{Center on Frontiers of Computing Studies, School of Computer Science, Peking University, Beijing 100871, China}
\newcommand{\SIaddressB}{Beijing Yuanjie Exploration Quantum Technology Co., Ltd., Beijing 100800, China}
\newcommand{\SIaddressC}{International Quantum Academy, Shenzhen, 518048, China}
\newcommand{\SIaddressD}{Institute of Natural Sciences, Shanghai Jiao Tong University, Shanghai 200240, China}
\newcommand{\SIaddressE}{Graduate School of China Academy of Engineering Physics, Beijing 100193, China}
\newcommand{\SIaddressF}{School of Physics and Astronomy, Shanghai Jiao Tong University, Shanghai 200240, China}
\newcommand{\SIaddressG}{Institute of High Energy Physics, Chinese Academy of Sciences, Beijing 100049, China}
\makeatletter
\providecommand{\RoadmapMail}[1]{\href{mailto:#1}{#1}}
\providecommand{\RoadmapAuthorNotes}{%
  \renewcommand{\footnoterule}{%
    \kern-5pt\hrule width .36\columnwidth height .4pt\kern5pt}%
  \begingroup
    \renewcommand{\thefootnote}{}%
    \long\def\@makefntext##1{\noindent##1}%
    \footnotetext[0]{%
      \normalfont\fontsize{8.5}{10.2}\selectfont
      \begin{tabular}{@{}l@{\enspace}l@{}}
        \textsuperscript{\textdagger} & These authors contributed equally to this work.\\
        \textsuperscript{*} & Correspondence to Xiaoxia Cai (\RoadmapMail{xxcai@ihep.ac.cn}),\\
        & Ying Li (\RoadmapMail{yli@gscaep.ac.cn}),\\
        & Xiao Yuan (\RoadmapMail{xiaoyuan@pku.edu.cn})\\
        & and Yuan Yao (\RoadmapMail{yuan.yao@pku.edu.cn}).
      \end{tabular}}%
  \endgroup}
\makeatother
\newcommand{\SIabstract}{%
Fault-tolerant computation requires a closed execution loop that protects logical information and resolves measurement-dependent decisions in time. The three-stage architecture in the main text distinguishes this core loop from additional mechanisms whose use depends on the hardware and the workload.  Sections~\ref{sec:realtime-architecture}--\ref{sec:mitigation} describe how compilation, control and decoding support logical execution (Figs.~1 and~2) and examine when device drift and residual errors warrant online calibration or error mitigation. Section~\ref{sec:budgets} relates missed deadlines to the workload's failure budget and examines when the same workload can run with a smaller code, less frequent calibration or no error mitigation (Fig.~3). Sections~\ref{sec:example}--\ref{sec:qccd-transversal} develop the timing models behind Fig.~4 and Table~1. For the same adaptive Ising simulation, the reference schedules are limited by post-merge syndrome acquisition and decoding in superconducting circuits, shared optical readout in neutral-atom arrays and cooling in trapped-ion processors. As these bottlenecks shift, compilers and runtime systems must adapt their schedules. Simplifying the architecture for a given workload requires preserving logical reliability and meeting closed-loop timing requirements within the available resources.}
\ifdefined\SIincluded
  \twocolumn[{\centering
    \pdfbookmark[0]{Supplementary Material}{si-start}
    {\large\bfseries\SIpaperTitle\par}\vspace{7pt}
    \SIauthorA\textsuperscript{1\textdagger},
    \SIauthorB\textsuperscript{2\textdagger},
    \SIauthorC\textsuperscript{3},
    \SIauthorD\textsuperscript{4},
    \SIauthorE\textsuperscript{5},\\
    \SIauthorF\textsuperscript{4,6},
    \SIauthorG\textsuperscript{7*},
    \SIauthorH\textsuperscript{5*},
    \SIauthorI\textsuperscript{1*}, and
    \SIauthorJ\textsuperscript{1*}\par
    {\small\itshape
      \textsuperscript{1}\SIaddressA\par
      \textsuperscript{2}\SIaddressB\par
      \textsuperscript{3}\SIaddressC\par
      \textsuperscript{4}\SIaddressD\par
      \textsuperscript{5}\SIaddressE\par
      \textsuperscript{6}\SIaddressF\par
      \textsuperscript{7}\SIaddressG\par}\vspace{8pt}
    \begin{minipage}{.83\textwidth}\fontsize{9}{10.5}\selectfont\SIabstract\end{minipage}\par
    \vspace{12pt}\pdfbookmark[1]{Contents}{si-contents}
    {\large\bfseries Contents\par}\vspace{6pt}}]
\fi
\RoadmapAuthorNotes
\begingroup
\makeatletter
\hypersetup{linktoc=all,linkcolor=black}
\let\toc@pre\relax
\let\toc@post\relax
\let\l@title\@gobbletwo
\let\l@abstract\@gobbletwo
\def\SIentry#1#2#3#4{%
  \par\begingroup
  \parindent\z@ \leftskip#1\relax
  \rightskip1.55em plus 1fil \parfillskip-1.55em
  \def\numberline##1{\makebox[#2][l]{\color{teal}##1}}%
  \hangindent#2\relax \hangafter=1
  \noindent#3\unskip\nobreak\hspace{.4em}%
  {\color{black!32}\leaders\hbox to .47em{\hss.\hss}\hfill}%
  \nobreak\makebox[1.55em][r]{\color{teal}#4}\par
  \endgroup}
\def\SIsectiongap{4pt}
\def\SIleading{10.8}
\def\SIrightcolumn{\newpage\def\SIsectiongap{5pt}\def\SIleading{11.5}}
\def\l@section#1#2{%
  \addvspace{\SIsectiongap}%
  {\fontsize{9.6}{12}\selectfont\bfseries\SIentry{0pt}{1.72em}{#1}{#2}}%
  \nobreak\vskip 1.5pt}
\def\l@subsection#1#2{%
  {\fontsize{9}{\SIleading}\selectfont\SIentry{1.85em}{1.25em}{#1}{#2}}}
\@starttoc{toc}
\makeatother
\endgroup
\clearpage

\section{Architecture and interfaces for fault-tolerant execution}\label{sec:realtime-architecture}

\label{sec:three-stages}

The same logical program can run on processors with very different gate and readout times. The compiler identifies which operations depend on each measurement. The runtime system schedules quantum error correction (QEC) to protect the data and delivers each decoded result in time for the operation that needs it. This execution loop forms Stage~1. Two further tasks depend on the device and the workload. Stage~2 tracks drift and updates control settings and noise models during execution. Stage~3 combines results across runs to reduce bias in observable estimates.

Figure~\ref{fig:roadmap} expands the interfaces in Figs.~1 and~2 of the main text. The Calibration Gadget in the diagrams below corresponds to the Calibration Module in the main text. In Fig.~\ref{fig:roadmap}a, colours identify modules and dashed outlines mark optional services.

\begin{figure*}[t]
\centering
\includegraphics[width=\textwidth]{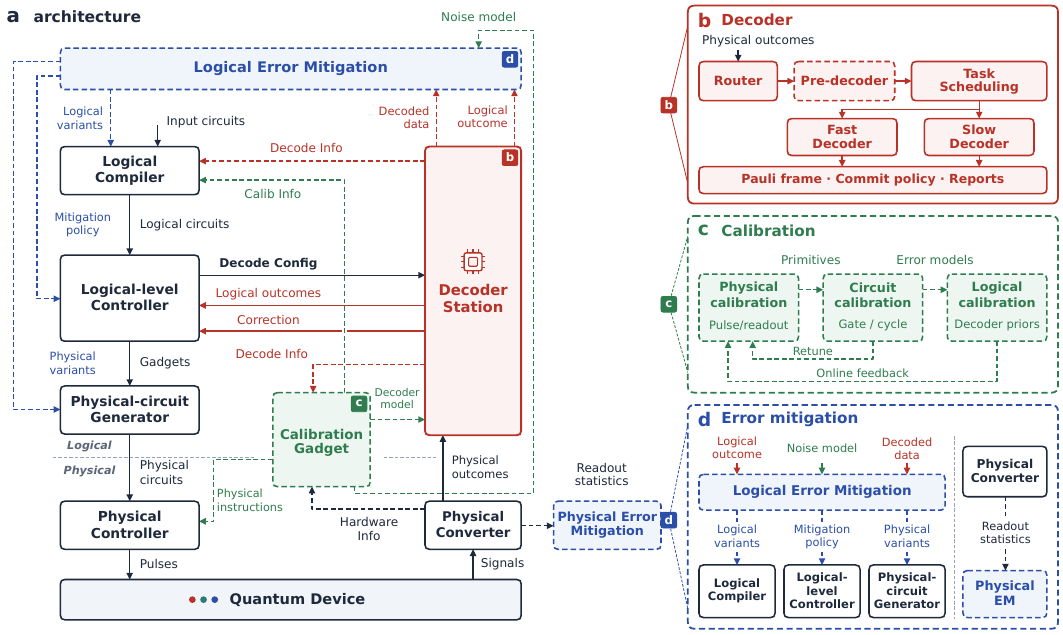}
\caption{Real-time fault-tolerant architecture with optional enhancement modules. (a) The solid black execution modules and red Decoder Station form the real-time core. Corrections and intermediate logical outcomes return to the Logical-level Controller; the final logical outcome is an application result and can also enter Logical Error Mitigation. Green calibration and blue mitigation modules and their enhancement interfaces are dashed to indicate optional runtime integration, not asynchronous timing or a weaker latency requirement. Initial device characterization and a suitable decoder model remain necessary. Arrow colours identify the source module. (b) A simplified Decoder Station: routing, optional pre-decoding and task scheduling feed fast and slow inference paths. Task Scheduling retains the unfiltered records for the slow path, and the output policy determines when provisional or refined results can be committed. (c) Physical, circuit and logical calibration exchange characterized primitives, error models and feedback. (d) Logical Error Mitigation supplies variants or policies at three execution interfaces; Physical Error Mitigation receives readout statistics separately. The dashed boundaries of (c) and (d) identify optional services. Paired unarrowed guides denote detail expansions, not data flow. The grey horizontal guide in (a) separates logical and physical layers.}
\label{fig:roadmap}
\end{figure*}

\subsection{Dispatch and measurement records}\label{subsec:execution-loop}

\label{sec:realtime-loop}
\label{subsec:stage-execution}

The Logical Compiler specifies the dependencies and resource requirements of each logical operation. For example, the synthesis tolerance of a rotation constrains the Clifford+$T$ sequence the compiler can choose~\cite{Ross2016}. The Logical-level Controller allocates resources for a \emph{gadget}, such as a joint parity measurement or a gate teleportation, and dispatches it with its dependencies, resource requirements and completion conditions~\cite{litinski2019game,gidney2024magic}. Through \emph{Decode Config}, the controller identifies the code, the measured observables and the streams that supply each decoding task.

The Physical-circuit Generator expands the gadget into ordered preparations, gates, measurements and resets. The Physical Controller schedules the corresponding pulses. On readout, the Physical Converter associates each outcome with a qubit, operation and round. A record can carry a likelihood or a flag alongside its binary value. For example, a missing atom flags an erasure at a known site~\cite{bluvstein2026architecture}. The readout can identify the site even when the time of loss remains uncertain.

A decoded measurement can change the next physical instruction. For example, in lattice surgery the decoded merge parity selects the measurement basis of a correction patch~\cite{litinski2019game}. The point at which this choice first affects a physical instruction is a \emph{commit point}.

In a dynamic schedule, the controller can dispatch independent gadgets while a decision is pending~\cite{wu2024lego,liyanage2025network}. Idle patches can continue their QEC cycles. The Decoder Station returns frame updates and logical outcomes to the controller, which releases each dependent action when its inputs are available. Section~\ref{subsec:decoder-output} compares clock-aligned and dependency-driven schedules.

\subsection{Activation of calibration updates}\label{subsec:stage-calibration}

\label{subsec:optional-enhancements}
\label{sec:optional-enhancements}

The Calibration Gadget receives hardware measurements through \emph{Hardware Info} and detector statistics through \emph{Decode Info}. It returns control settings to the Physical Controller, \emph{Calib Info} to the compiler and a \emph{Decoder model} directly to the Decoder Station. The model supplies statistical parameters such as fault probabilities~\cite{sivak2024optimization}. The controller supplies the circuit and task definitions separately through \emph{Decode Config}.

Control changes take effect at scheduled boundaries. A task spanning an update uses the model version applicable to each part of its record, even if an update arrives while the task is queued.

\subsection{Mitigation across repeated executions}\label{subsec:stage-mitigation}

A variant identifier links each shot to the circuit or policy used for that run. Depending on the estimator, the compiler varies the logical circuit, the controller applies a sampled policy or the circuit generator varies the physical implementation~\cite{suzuki2022universal,piveteau2021encoded,zhang2026logical}. Logical Error Mitigation combines the resulting logical outcomes with decoded data and, where needed, a noise model. Physical Error Mitigation uses readout statistics to correct observable estimates~\cite{bravyi2021readout}. These estimates cannot replace the individual syndrome bits used for feedback. When both procedures are enabled, their reconstruction rules must account for each error source only once.

\section{Decoding requirements and data flow}\label{sec:decoder}

The Decoder Station turns measurement records into decisions that guide fault-tolerant execution. In the architecture of Fig.~\ref{fig:roadmap} it closes the execution loop of Stage~1 (Sec.~\ref{subsec:stage-execution}). Every QEC cycle adds a new layer of syndrome data to this loop. If a gadget's next action depends on a decoded outcome and the Pauli frame cannot absorb that dependence, the Logical-level Controller must wait for the outcome before dispatching the action. Decoding therefore runs alongside the computation from its first cycle to its last~\cite{acharya2025quantum,ziad2025local}.

A decoder that falls persistently behind accumulates a backlog, and if successive adaptive non-Clifford gates must then wait for it while QEC cycles continue, the waiting time grows exponentially with the number of such gates~\cite{terhal2015quantum}. Decoding accuracy, in turn, determines how much of the protection provided by the quantum hardware reaches the logical level.

Current decoders meet these demands only in part. Real-time decoding has kept pace with a distance-5 surface-code memory at a $1.1~\mu\mathrm{s}$ cycle, with a decoder latency of $63\pm17~\mu\mathrm{s}$ (mean $\pm$ standard deviation) without feeding the result back into the logical circuit~\cite{acharya2025quantum}. Closed feedback loops on quantum devices have so far involved small experiments. Examples include a nine-round experiment with a response time of $9.6~\mu\mathrm{s}$~\cite{caune2026demonstrating} and a distance-3 surface-code feedback loop closed in $550~\mathrm{ns}$, from the end of the readout drive pulse to the start of the feedback pulse~\cite{yang2026real}.

Most decoder studies report the time an algorithm or hardware core takes to process one simulated syndrome round. A feedforward deadline constrains the end-to-end latency of the complete system. At the code sizes and feedback deadlines of interest, current implementations trade accuracy against latency, and real-time decoding of logical operations and of quantum low-density parity-check (qLDPC) codes is only beginning. Decoders also rely on models of a device that drifts, which ties their accuracy to calibration.

\subsection{Decoding problem and system requirements}\label{subsec:decoder-problem}

The \emph{algorithm} defines the inference rule. A \emph{hardware decoder} implements it on a concrete platform, as software on a CPU or GPU or as logic in an FPGA or ASIC, and thereby fixes its speed and resource use~\cite{liyanage2024fpga,wu2025micro,barber2025real}. A \emph{decoding system} moves syndrome data from the Physical Converter to that hardware, partitions and schedules the work and returns the results~\cite{liyanage2025network,zhang2025latte}. Most decoder research addresses the algorithm and the hardware decoder, whereas the Decoder Station of Fig.~\ref{fig:roadmap} is a decoding system.

Detectors are parities of measurement outcomes that are deterministic in the absence of faults. Their flips define detection events. Most-likely-error decoding seeks the most probable set of faults compatible with the observed detection events. Degenerate maximum-likelihood decoding instead sums the probabilities of compatible fault sets with the same logical effect and selects the most probable logical class. In the cited worst-case formulations, the first is NP-hard and the second \#P-hard, both for general stabilizer codes under independent $X$ and $Z$ noise~\cite{iyer2015hardness} and for the surface code under qubit-dependent Pauli noise~\cite{fischer2024hardness}. Efficient exact decoding is possible in special cases, including the surface code with independent $X$ and $Z$ errors and noiseless syndrome measurements~\cite{bravyi2014efficient}.

Practical decoders therefore trade accuracy for speed through tractable objectives or approximations, from matching, union-find and clustering decoders to tensor networks~\cite{bravyi2014efficient} and neural networks~\cite{bausch2024learning}. Streaming implementations must return each decision before the operation that depends on it. Algorithmic details are reviewed elsewhere~\cite{demarti2024decoding,battistel2023real}.

Matching and clustering suit surface codes, whereas qLDPC codes are decoded more naturally by belief propagation (BP) with post-processing~\cite{dennis2002topological,delfosse2021almost,higgott2025sparse,panteleev2021degenerate,roffe2020decoding}. Logical operations also change the decoding problem. Lattice surgery merges and splits decoding graphs. Transversal gates propagate errors between code blocks, making joint decoding preferable~\cite{cain2024correlated,zhou2025low}.

Many decoders use a detector error model (DEM), which lists the fault mechanisms of the executed circuit as independent events, each with a prior probability and the set of detectors and observables it flips~\cite{gidney2021stim}. The Decoder Station builds this approximation to device noise from two inputs. Decode Config identifies the circuit, detectors and observables. Calibration supplies the fault probabilities. Physical Outcome records can sharpen inference by carrying side information beyond the hard syndrome bits, such as soft readout likelihoods, timestamps, leakage flags and erasure or atom-loss locations.

End-to-end neural decoders instead learn the map from detection events to corrections or logical classes and need no explicit DEM at inference~\cite{baireuther2018machine,varbanov2025neural}. The leading experimental demonstrations still pretrain on simulated or DEM-based data before fine-tuning on experimental records~\cite{bausch2024learning,senior2025scalable}. The Decoder model input supplies probabilities and priors in the representation required by the selected decoder, which may use a DEM or another model. Stage~1 starts from a model installed before execution, and from Stage~2 on the Calibration Gadget updates it through the Decoder model path (Sec.~\ref{subsec:stage-calibration}).

For platforms with slow QEC cycles, such as the millisecond cycles of neutral-atom arrays~\cite{bluvstein2026architecture}, software decoding on a CPU or GPU can suffice if it meets both the throughput of the workload and the feedback deadlines. The microsecond cycles of superconducting processors often motivate dedicated acceleration close to the device. The limits of that hardware, such as on-chip memory, arithmetic precision and parallelism, in turn reshape the algorithm and its software~\cite{maurer2025real}. A decoding system should therefore be specified at a level of abstraction that admits both software and hardware implementations. At the output, updates of a physical or logical Pauli frame, decoded logical measurement outcomes, acceptance decisions and error or halt messages must arrive at the times and in the forms expected by the compiled program and by the Logical-level Controller that schedules it, as Secs.~\ref{subsec:decoder-processing} and~\ref{subsec:decoder-output} discuss. Together, these input, hardware and output constraints lead to four requirements for the Decoder Station:
\begin{enumerate}
\item \emph{Throughput}, the sustained rate at which the assigned syndrome workload is processed. Its inverse $T^{\mathrm{dec}}_{\mathrm{inv}}$, the elapsed time per completed round of that workload including window overlap, boundary processing and bursts such as lattice-surgery merges, must not exceed the QEC cycle time $T_{c}$, otherwise backlog accumulates~\cite{terhal2015quantum}, and because workloads fluctuate, practical systems also need a capacity margin and buffers sized for the latency tail.
\item \emph{Latency}, measured from the beginning of the final readout of the triggering measurement until the dependent feedback action can begin. A decision waits for the end-to-end sum
\begin{equation}
\begin{split}
T_{\mathrm{e2e}} ={}& T_{\mathrm{readout}} + T_{\mathrm{classify}} + T_{\mathrm{agg}} + T_{\mathrm{route}}\\
&+ T_{\mathrm{wait}} + T_{\mathrm{queue}} + T_{\mathrm{dec}} + T_{\mathrm{feedback}}
\end{split}
\label{eq:e2e-latency}
\end{equation}
of readout, classification of raw signals into outcomes, aggregation into syndrome packets, routing, waiting for additional syndrome records or earlier Pauli frames, queueing, decoding and feedback, whose terms count only non-overlapping contributions along the critical path. A per-round processing time, however small, bounds neither $T_{\mathrm{dec}}$ nor $T_{\mathrm{e2e}}$, and since one late result can stall the computation, the tail of the latency distribution matters more than its mean.
\item \emph{Accuracy}, the logical error rate reached by the complete system, together with the discard rate of post-selected protocols. It depends on the inference algorithm and its approximations, on how the algorithm is deployed, for example through reduced-precision arithmetic, window sizes and partition boundaries, and on what the decoder knows about the device through its priors and side information.
\item \emph{Resources}, the classical hardware, power and communication bandwidth, and their scaling with the number of logical qubits.
\end{enumerate}
The machine's cycle time, feedback deadlines and target logical error rate determine which decoding approximations are acceptable. More accurate decoders are usually slower. Parallel decoding can raise throughput at the cost of additional hardware, while cascading decoders can improve accuracy at the cost of a longer latency tail. Selecting a decoder therefore requires comparing algorithms together with their hardware implementations and the systems in which they run. Section~\ref{sec:example} works through one such comparison.

We organize the Decoder Station into input, processing and output groups to address these requirements. The groups are shown by function in Fig.~\ref{fig:decoder}a and as one connected instance in Fig.~\ref{fig:decoder}b. The Router, optional Pre-decoder and Task Scheduling prepare tasks for one or more decoders. In this design the Fast-Decoder and Slow-Decoder process the tasks and pass their results to the Output Module.

Two external inputs configure these groups. The Logical-level Controller supplies Decode Config, which specifies the task and circuit. When Stage~2 is enabled, the Calibration Gadget supplies noise parameters and priors through the Decoder model. Updates take effect at task boundaries (Sec.~\ref{subsec:stage-calibration}).

\begin{figure*}[tp]
\centering
\includegraphics[width=\textwidth]{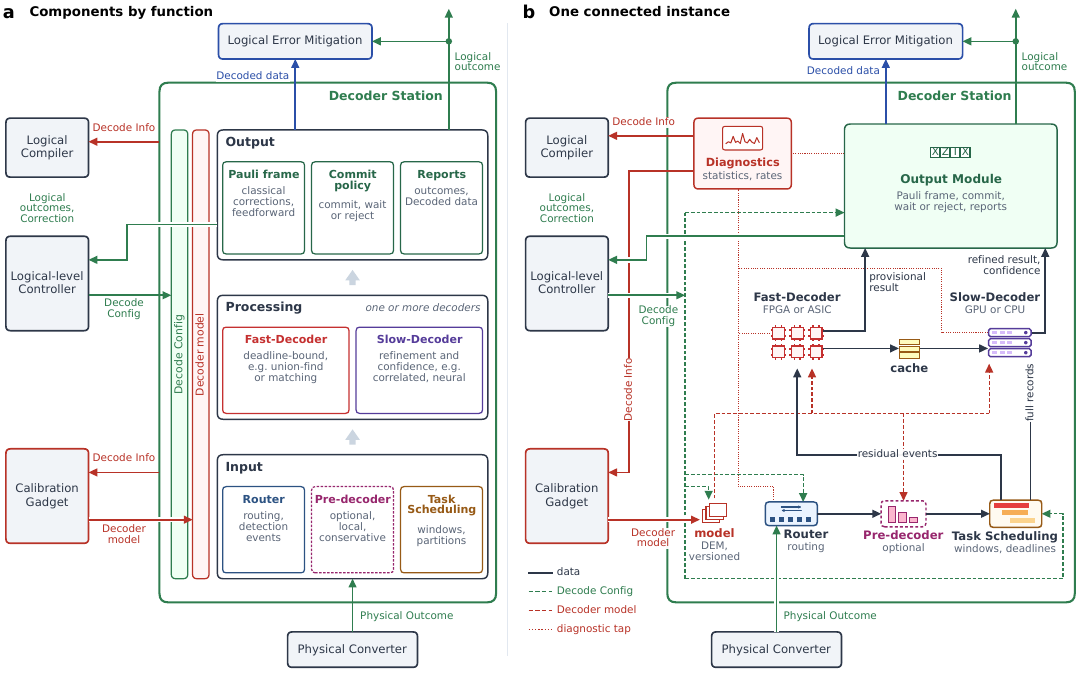}
\caption{Organization of the Decoder Station. (a)~Components by function. The Router, optional Pre-decoder (dashed outline) and Task Scheduling turn Physical Outcome records into decoding tasks. One or more decoders process these tasks, here a Fast-Decoder and a Slow-Decoder. The Output Module tracks the Pauli frame, applies the commit, wait or reject policy and issues reports. Decode Config and the Decoder model configure the three groups. All three contribute to Decode Info. (b)~One connected instance with two decoding paths. Task Scheduling gives the Fast-Decoder the detection events left after pre-decoding and the Slow-Decoder the full records of the same task. The Fast-Decoder sends provisional results to the Output Module and caches them for the Slow-Decoder. The Slow-Decoder then reports refined results and confidence. Decode Config reaches the Router, Task Scheduling and the Output Module. A versioned model store combines the Decoder model with circuit definitions from Decode Config and supplies the resulting model (e.g., a DEM) to the Pre-decoder and both decoders. The Diagnostics block collects statistics from the input modules, decoders and Output Module for Decode Info. In both panels, boxes outside the station follow Fig.~\ref{fig:roadmap}. Arrow colours identify interfaces introduced in Stage~1 (green), Stage~2 (red) and Stage~3 (blue). Outline colours distinguish components. In Stage~3 the Logical outcome also reaches Logical Error Mitigation, and in Stage~1 the station starts from a model installed before execution.}
\label{fig:decoder}
\end{figure*}

\subsection{Input: from a syndrome stream to decoding tasks}\label{subsec:decoder-input}

The Router delivers each measurement stream to the decoding task that needs it, as specified by Decode Config. Routing starts in the hardware, because each readout unit, such as a radio-frequency system-on-chip (RFSoC) board, digitizes only a limited group of qubits, so the syndrome of one code patch can arrive from several units and must be addressed and assembled before it is decoded~\cite{liu2026scalable}. For a single idle patch the mapping is static, but logical operations change it, for example when lattice surgery joins the streams of merging patches into one task and separates them again when the patches split, or when transversal gates and code deformation change which detectors must be decoded together. The Router follows these changes through the gadget schedule issued by the Logical-level Controller, and it must follow them exactly, because an error in the mapping hands the decoder the wrong decoding graph.

The Pre-decoder reduces the volume of syndrome data before it reaches the main decoder. For example, $10^{4}$ logical qubits in rotated planar distance-31 surface-code patches, each measuring $31^{2}-1=960$ stabilizers per $1~\mu\mathrm{s}$ cycle, already produce $9.6\times10^{12}$ hard syndrome bits per second, about $1.2~\mathrm{TB/s}$ before transport overhead. Side information multiplies this figure. Transmitting only the addresses of detection events helps only when they are sparse, so the achievable compression depends on the physical error rate.

A pre-decoder instead resolves simple, isolated configurations of detection events with local logic, retains local corrections for the Pauli frame and the records needed for any permitted refinement and forwards only the remaining detection events to the main decoder~\cite{delfosse2020hierarchical,smith2023local}. For about $10^{4}$ logical qubits at a physical error rate of $10^{-5}$, such a lazy local decoder was estimated to cut the bandwidth by a factor of about 1500 and the number of full decoding units from 20{,}000 to 13. At $10^{-4}$ it still saved about $98\%$ of the units~\cite{delfosse2020hierarchical}. The saving shrinks as the error rate rises, so the Pre-decoder is optional. A wrong local decision can reduce the effective code distance. The Pre-decoder must therefore defer ambiguous configurations to the main decoder.

Where the Pre-decoder sits matters once decoding is partitioned and scheduled. Placed close to the quantum hardware, in the readout or control electronics, it reduces both the data to be transmitted and the load on the main decoder~\cite{delfosse2020hierarchical,smith2023local}, whereas inside the decoder, as in the learned pre-decoders paired with global matching in GPU-based pipelines~\cite{johnson2026cuda}, it mainly reduces the decoder load. Small memory experiments hardly distinguish the two placements, because transmission bandwidth is rarely limiting and the stream is seldom partitioned in space or scheduled. In a partitioned system, however, a pre-decoder near the readout acts on local data before Task Scheduling and must defer detection events near the boundaries of its data, whereas one inside a decoder worker acts on tasks that have already been assigned, so the two belong to different modules. The implementation in Fig.~\ref{fig:decoder} places the Pre-decoder close to the quantum hardware, as part of the input side.

Task Scheduling partitions the unbounded stream into bounded tasks that can be decoded in real time. Offline benchmarks can decode the complete record as a single block, but a running computation cannot wait for the record to end, so the scheduler resolves the dependencies between neighbouring tasks, assigns them to decoder workers and orders them by the deadlines that follow from the task dependencies in Decode Config. The partitions can be sliding windows with buffer and commit regions~\cite{dennis2002topological}, parallel windows whose seams are resolved afterwards~\cite{skoric2023parallel,tan2023scalable}, fixed-length blocks joined by a later fuse step, as in the Google real-time decoder with its 10-cycle blocks~\cite{acharya2025quantum}, or spatial partitions of large or merged patches~\cite{bombin2023modular,zhang2025latte}. For suitable codes and noise models, single-shot correction removes the repeated rounds otherwise needed to suppress measurement noise~\cite{bombin2015single,gu2024single}, although gadget dependencies still set task boundaries, and the scheduler should accept such tasks without a separate pipeline.

Whatever partition it uses, the scheduler faces a load that varies with the program, since an idle patch produces a steady stream of tasks, whereas a lattice-surgery merge between distant patches couples tasks across patches and briefly needs several workers at once. The networked DECONET system has been tested on such a load. Decoding synthetic syndromes for 100 distance-5 logical qubits on five FPGAs, with adjacent blocks randomly merged and split, it sustains a $1~\mu\mathrm{s}$ cycle, but its mean latency exceeds one cycle (Table~\ref{tab:decoder-status})~\cite{liyanage2025network}.

The input side is needed from Stage~1, and its scale grows with the number of logical patches and the amount of side information. In Stage~2, models arriving through the Decoder model path apply from the next task boundary (Sec.~\ref{subsec:stage-calibration}), so the input side must tag each task with the model versions applicable to its records.

\subsection{Processing: fast and slow decoding paths}\label{subsec:decoder-processing}

Most reported systems target memory or stability experiments, and only a few, such as DECONET, also address lattice surgery~\cite{liyanage2025network}. To keep up with superconducting cycle times, many rely on union-find and clustering algorithms, which meet throughput targets but can be less accurate than matching or more expensive decoders, depending on the noise model and the side information available~\cite{liyanage2024fpga,barber2025real,ziad2025local,caune2026demonstrating}. Results are also mostly reported as throughput, which alone does not establish per-decision or tail latency, including for batched GPU decoders~\cite{johnson2026cuda}.

Long computations impose two further demands. The decoder must keep failure and discard rates low. It must also respond quickly because waiting on the critical path lengthens the computation and adds storage errors. We use separate fast and slow paths to meet both demands. A machine whose single decoder is fast and accurate enough for its cycle time, feedback deadlines, accuracy target and classical hardware can merge them.

The Fast-Decoder supplies results within the deadlines of dependent gadgets. It runs close to the device, delivers provisional results to the Output Module and caches them so that the Slow-Decoder can compare its refined result with them.

Candidate hardware decoders are mostly characterized on simulated syndromes by their amortized processing time per round, often the time needed to decode a block of $d$ rounds divided by $d$, where $d$ is the code distance (Table~\ref{tab:decoder-status}). This measure equals the inverse throughput only when it includes window overlap and boundary processing. On this measure Helios, an FPGA implementation of distributed union-find, reaches $11.5~\mathrm{ns}$ per round at distance 21 under phenomenological noise~\cite{liyanage2024fpga}. The Collision Clustering decoder needs $810~\mathrm{ns}$ per round at distance 21 on an FPGA and about $240~\mathrm{ns}$ at distance 23 in a post-layout ASIC estimate~\cite{barber2025real}.

Fewer designs report latency, the quantity a feedback deadline constrains. Micro Blossom returns exact minimum-weight perfect matchings on average $0.8~\mu\mathrm{s}$ after the syndrome is ready, at distance 13 and physical error rate $p=0.1\%$, including CPU--FPGA transfers but excluding external controller I/O~\cite{wu2025micro}. An FPGA neural-network decoder has a simulated inference time of $124~\mathrm{ns}$ within a feedback loop that closes on a device in $550~\mathrm{ns}$, from the end of the readout drive pulse to the start of feedback~\cite{yang2026real}.

The Slow-Decoder trades latency for accuracy. It uses more expensive methods, such as correlated matching~\cite{fowler2013optimal}, tensor-network decoding~\cite{bravyi2014efficient}, neural decoding~\cite{bausch2024learning} or decoder ensembles~\cite{shutty2026efficient}.
The slow stage may have a long latency, but its capacity must sustain its assigned workload with margin for bursts, for example through parallel instances, or it too accumulates backlog. In the instance of Fig.~\ref{fig:decoder}b, the Fast-Decoder receives the detection events left after pre-decoding and the Slow-Decoder the full records of the same task, so refinement can also revise local decisions. The Output Module then combines local and decoded corrections in the frame without counting either twice.

The boundary between the two paths moves as methods mature, and a recent neural decoder family shows why throughput and latency must be kept apart. Its full model reaches near-optimal accuracy, while a compact real-time variant with somewhat lower accuracy processes a cycle in under $1~\mu\mathrm{s}$ on average on commercial accelerators yet returns its result up to $500~\mu\mathrm{s}$ after the last cycle~\cite{senior2025scalable}. The compact variant can therefore keep pace as a Slow-Decoder. Its suitability for the fast path depends on the machine's feedback deadline.

The two paths interact through the Pauli frame. A commit point occurs when a decoded result first controls an action that a later frame update cannot revise, such as a conditional non-Pauli operation or the choice of a measurement basis. This point in the computation differs from the commit region of a decoding window. Until then, the result affects only the classical frame, so a better estimate can replace it at no quantum cost~\cite{knill2005quantum,riesebos2017pauli}. The Slow-Decoder thus has until the next commit point that depends on the result, even if several QEC cycles intervene.

If the slow result arrives in time, the operation proceeds on it. Otherwise the Output Module follows the policy agreed with the controller. Where the gadget's validated error budget permits, the module can commit the fast result. Speculative window decoding instead checks predicted dependencies between windows before releasing a blocking operation~\cite{viszlai2025swiper}. The alternatives are to wait or to reject the preparation or run.

A later disagreement between the two paths does not by itself establish which result is correct. A characterized arbitration policy selects the error estimate to use. Any repair must account for that estimate and the recorded execution history. The response depends on what the committed result has already caused:
\begin{itemize}
\item \emph{An isolated resource state not yet consumed} is simply rejected. Magic-state distillation and cultivation can reject flagged outputs before use. Protocols with soft postselection also use decoder confidence, for example the matching-weight gap between competing logical classes~\cite{gidney2024magic,bombin2024fault,meister2024efficient,smith2024exclusive}. A confidence estimate from the Slow-Decoder, validated for the chosen acceptance rule, can inform this decision provided it arrives before the state is consumed and before earlier adaptive deadlines, with the storage errors incurred while waiting included in the error budget. Rejection leaves every data-carrying block untouched, and the Logical-level Controller schedules the retry as in Stage~1, at the cost of factory time and of any delay to the operations waiting for the state.
\item \emph{A frame error that has crossed only Clifford gates} is still a Pauli error, and a classical frame update repairs it.
\item \emph{A frame error that has crossed a $T$ gate} can become more than a Pauli error. A $Z$ error commutes with $T$, but an $X$ or $Y$ error acquires a Clifford part, since $TXT^{\dagger}=e^{-i\pi/4}SX$, so a wrong frame, from which both the Pauli update and the conditional $S$ correction of a teleported $T$ gate are chosen, can leave a residual $S$ or $S^{\dagger}$ behind. The Pauli part stays in the frame, whereas in a Pauli-frame-only implementation the $S$ part must be applied as an inserted gate, or absorbed into later operations, before it corrupts a decision that depends on it. This repair stays Clifford while the error meets only Clifford gates or commuting $T$ gates, but once Clifford gates make it non-diagonal and it then crosses another $T$ gate, the repair can require a non-Clifford operation that consumes magic states, and multi-qubit Clifford gates spread it over more qubits. Auto-corrected $\pi/8$ gates, which defer the choice of the $S$ correction by selective teleportation, relax the same deadline from the other side~\cite{fowler2012time,litinski2019game}.
\item \emph{A frame error with irreversible consequences}, such as a measurement made in the wrong basis or a faulty resource state already consumed, may have destroyed information that no later operation can restore. The same verdict applies when repair would cost more than restarting. An unknown quantum state cannot be copied into a reusable checkpoint, so discarding a data-carrying run means re-executing it.
\end{itemize}
Between the last two cases lies a trade-off between forward repair and re-execution, which depends on the propagated error, on the feasibility and reliability of the repair and on the cost of restarting, which grows with the length of the run. This graded response is an architectural expectation, since how often each case arises in realistic algorithms, and where the thresholds between them lie, remain open.

Both paths gain accuracy from what the decoder knows about the device. Circuit-level DEMs capture error propagation and correlations that phenomenological models omit, and side information adds measurable gains. AlphaQubit uses soft readout and leakage probabilities and retains its accuracy advantage on simulated data with realistic noise up to distance 11~\cite{bausch2024learning}, combining loss information and hybrid decoding reduced the logical error per round by a factor of $1.73(13)$ relative to bare most-likely-error decoding in a four-round neutral-atom surface-code experiment~\cite{bluvstein2026architecture}, and the Local Clustering Decoder adapts its decoding graph to heralded leakage in real time~\cite{ziad2025local}. Optimizing the priors themselves against experimental data also lowers the logical error rate~\cite{sivak2024optimization}. Every additional input costs bandwidth and computation, so which priors and side information a decoder uses is part of the stack design. The priors reach both paths through the Decoder model path, Decode Config selects which side information a task uses, and the side information itself arrives with the Physical Outcome records, while the estimation of the priors is the subject of Sec.~\ref{sec:calibration}.

The hardware shapes both the decoding algorithm and the interpretation of its reported timing. Relay-BP, a BP variant designed for real-time use~\cite{muller2025improved}, has been implemented on FPGAs for the $[[144,12,12]]$ bivariate bicycle (gross) code memory, with a $24~\mathrm{ns}$ BP iteration and an average processing time per cycle projected from hardware timing to stay below $1~\mu\mathrm{s}$ at circuit error rates below $3\times10^{-3}$~\cite{maurer2025real}. For separate $X$ and $Z$ decoding, the implementation uses as few as four bits per message and still matches the logical error rate of a floating-point decoder. BP updates messages on every edge of the decoding graph. This implementation maps the graph one to one onto dedicated compute nodes, so FPGA resource use grows with the graph.

GPUs accommodate large neural decoders more easily than FPGAs do. The ``latency per round'' of $2.1~\mu\mathrm{s}$ that NVIDIA reports for a neural pre-decoder combined with matching on a distance-13 surface code is obtained by splitting each 104-round shot into eight batches~\cite{johnson2026cuda}. This amortized time measures throughput. In a separate FPGA--GPU round-trip benchmark across platforms, NVIDIA reported a minimum of $2.80~\mu\mathrm{s}$ for transport alone and a maximum of $9.69~\mu\mathrm{s}$ with three-kernel dispatch~\cite{caldwell2026introducing}. On a trapped-ion system, GPU decoding with BP and ordered-statistics post-processing has supported real-time feedforward on a $[[30,8,3]]$ qLDPC code with a reported median decoding time of $67~\mu\mathrm{s}$~\cite{caldwell2025nvidia,quantinuum2026real}.

The two-path structure is the same in all stages. In Stage~2 the rate at which the paths disagree becomes a diagnostic reported through Decode Info, and in Stage~3 the confidence produced by the Slow-Decoder also serves error mitigation.

\subsection{Output: committing decoded results}\label{subsec:decoder-output}

The Pauli frame keeps most corrections classical. Applying every correction as a pulse would slow the machine and introduce new faults, so the Output Module records corrections in the frame, which is propagated through Clifford operations and applied to the interpretation of later measurements~\cite{knill2005quantum,riesebos2017pauli}. Depending on the decoder, the frame tracks physical Pauli corrections or only their logical effect. The Correction interface of Fig.~\ref{fig:roadmap} carries frame updates to the Logical-level Controller when a gadget requires them.

Feedforward decisions limit the logical clock wherever dependent operations form a sequential chain. Teleported non-Clifford gates, measurement-basis choices and the acceptance of resource states all wait for decoded outcomes. The Output Module returns these results as Logical outcomes by the time the dependent operation identified in Decode Config needs them. If the slow result is late, the module applies the commit, wait or rejection policy agreed with the controller. Independent operations can proceed in parallel, but resource estimates for algorithms dominated by sequential non-Clifford gates already budget the reaction time explicitly. The estimate that 2048-bit RSA integers can be factored in under a week with fewer than a million noisy qubits, for example, assumes a $10~\mu\mathrm{s}$ reaction time at a $1~\mu\mathrm{s}$ cycle~\cite{gidney2025factor}.

Closed loops on quantum devices~\cite{yang2026real,caune2026demonstrating} and control systems tested with emulated measurement inputs~\cite{liu2026scalable,qblox2026qblox} report feedback latencies from $446~\mathrm{ns}$ to $11.9~\mu\mathrm{s}$ for small codes (Table~\ref{tab:decoder-status}). These short feedback intervals have different start and end points, which also differ from those assumed in the resource estimate. The required reaction time has yet to be demonstrated at the code distances and scale needed for the algorithm. Because rare slow instances miss deadlines, the Output Module also needs a defined fallback for late results.

The Output Module and the Logical-level Controller must agree on when a dependent operation can start. Both common scheduling disciplines allow independent operations to proceed and can align operation starts to QEC-cycle boundaries.

A clock-aligned schedule reserves a fixed number of rounds for reaction before each dependent operation. Only the branch is selected at run time. An early result leaves reserved rounds unused, and a late result triggers the agreed fallback policy.

A dependency-driven schedule makes an operation eligible when its decoded inputs arrive, subject to resource availability and permitted start boundaries. The affected patches can continue QEC cycles until the next eligible boundary. Dependency-driven dispatch removes reserved slack but makes timing depend on measurement outcomes and decoder completion times. The Logical Compiler fixes conditional branches and dependencies in advance. The Logical-level Controller determines start times at run time. eQASM distinguishes deterministic and measurement-dependent timing~\cite{fu2019eqasm}. OpenQASM~3 expresses timed operations and real-time classical control~\cite{cross2022openqasm}.

Beyond the execution loop, the Output Module supplies results to the application, to calibration and to error mitigation. It exports the final Logical outcome after reconciling the last measurements with the tracked frame (Stage~1). When Stage~2 is enabled, the station sends Decode Info to the Calibration Gadget and the Logical Compiler. Diagnostics draws on the station's inputs, decoders and Output Module (Fig.~\ref{fig:decoder}b). It reports detection-event statistics, the frequency of each fault mechanism in corrections, acceptance rates and the rate of fast--slow disagreements. These diagnostics can reveal drift before it becomes measurable in the logical error rate.

When Stage~3 is enabled, the station supplies the Logical outcome together with Decoded data to Logical Error Mitigation. Frame records, acceptance flags and decoder confidence inform the mitigation model without revealing undetected logical errors (Sec.~\ref{subsec:stage-mitigation}).

\subsection{Status and open problems}\label{subsec:decoder-status}

Representative real-time and hardware decoding results each meet part of the requirements above, but none yet meets all of them at the scale useful algorithms require. Table~\ref{tab:decoder-status} collects these results in standard fields.

\begin{table*}[tp]
\centering
\caption{Representative real-time and hardware decoding results. Values are as reported by each source and are not directly comparable across rows. Abbreviations and field definitions are given below the table.}
\label{tab:decoder-status}
\footnotesize
\setlength{\tabcolsep}{3pt}
\renewcommand{\arraystretch}{1.22}
\begin{tabular}{>{\raggedright\arraybackslash}p{0.06\textwidth}>{\raggedright\arraybackslash}p{0.14\textwidth}>{\raggedright\arraybackslash}p{0.10\textwidth}>{\raggedright\arraybackslash}p{0.11\textwidth}>{\raggedright\arraybackslash}p{0.14\textwidth}>{\raggedright\arraybackslash}p{0.09\textwidth}>{\raggedright\arraybackslash}p{0.09\textwidth}>{\raggedright\arraybackslash}p{0.09\textwidth}>{\raggedright\arraybackslash}p{0.05\textwidth}}
\hline
Source & Platform & Code, $d$ & Algorithm & Hardware & Time per round & Decoder latency & Feedback latency (as reported) & Feed-back \\
\hline
\cite{acharya2025quantum} & SC, 72-qubit processor & Surface, 5 & Sparse blossom (matching) & Workstation CPU & Keeps pace ($1.1~\mu\mathrm{s}$ cycle) & $63\pm17~\mu\mathrm{s}$ & -- & No \\
\cite{caune2026demonstrating} & SC, Rigetti Ankaa-2 & Stability, 8 qubits (no $d$) & Collision Clustering & Control-system FPGA & $0.44$--$0.79~\mu\mathrm{s}$ & $6.5~\mu\mathrm{s}$ (9-round run) & $9.6~\mu\mathrm{s}$ & Yes \\
\cite{yang2026real} & SC, 66-qubit processor & Surface, 3 & Neural network & AMD Kintex-7 XC7K410T FPGA & $184~\mathrm{ns}$ (min.\ period) & $124~\mathrm{ns}$ (NN core, simulated) & $550~\mathrm{ns}$ (after drive pulse) & Yes \\
\cite{caldwell2025nvidia}$^{\ast}$ & Trapped ion, Quantinuum Helios & Bring~\cite{breuckmann2024fold}, $[[30,8,3]]$ & BP+OSD & NVIDIA GH200 & -- & $67~\mu\mathrm{s}$ (median) & -- & Yes \\
\cite{liu2026scalable} & Emul. & Surface, 3 & Union-find (Helios) & 3$\times$ AMD ZCU216 RFSoC & -- & $56~\mathrm{ns}$ (worst-case pattern) & $446~\mathrm{ns}$ (bits to feedback ready) & Emul. \\
\cite{qblox2026qblox}$^{\ast}$ & Emul. & Surface, 3--9 & -- & Qblox Cluster + Riverlane Deltaflow~2 & -- & -- & $6.9$--$11.9~\mu\mathrm{s}$ & Emul. \\
\cite{liyanage2025network} & Sim., phen., $p=0.1\%$ & $100\times$ surface, 5 & Union-find, networked & 5$\times$ Xilinx VMK180 (Versal) & $0.84~\mu\mathrm{s}$ & $12.01~\mu\mathrm{s}$ (Sec.~V-E) & -- & -- \\
\cite{liyanage2024fpga} & Sim., phen., $p=0.1\%$ & Surface, 21 & Union-find (Helios) & Xilinx VCU129 & $11.5~\mathrm{ns}$ & -- & -- & -- \\
\cite{barber2025real} & Sim., circ., $p=0.1\%$ & Surface, 21 / 23 & Collision Clustering & Xilinx XCVU3P FPGA / 12~nm ASIC (post-layout estimate) & $810~\mathrm{ns}$ / $240~\mathrm{ns}$ & -- & -- & -- \\
\cite{ziad2025local} & Sim., circ.\ with leakage & Surface, $\le17$ & Local Clustering & Xilinx VU19P FPGA & $<1~\mu\mathrm{s}$ & -- & -- & -- \\
\cite{wu2025micro} & Sim., circ., $p=0.1\%$ & Surface, 13 & Exact MWPM (Micro Blossom) & Xilinx VMK180 (FPGA + Arm CPU) & -- & $0.8~\mu\mathrm{s}$ mean (incl.\ CPU--FPGA I/O) & -- & -- \\
\cite{maurer2025real} & Sim., circ., $p<0.3\%$ & $[[144,12,12]]$ & Relay-BP & AMD XCVU19P FPGA & $<1~\mu\mathrm{s}$ (projected) & -- & -- & -- \\
\cite{johnson2026cuda}$^{\ast}$ & Sim., circ., $p=0.3\%$ & Surface, 13 & NN pre-decoder + PyMatching & NVIDIA B300 GPU + Grace CPU & $2.1~\mu\mathrm{s}$ (batched) & -- & -- & -- \\
\cite{senior2025scalable} & Sim., circ., $p=0.15\%$ & Surface, $\le11$ & Neural network (AQ2-RT) & Google Trillium TPU & $<1~\mu\mathrm{s}$ & $<500~\mu\mathrm{s}$ & -- & -- \\
\hline
\end{tabular}
\par\smallskip
\begin{minipage}{0.96\textwidth}
\footnotesize
Platform: SC, superconducting quantum processor. Emul., control system tested with emulated measurement inputs and no qubits. Sim., synthetic syndromes from noise simulation (phen., phenomenological, circ., circuit-level, $p$, physical error rate). OSD denotes ordered statistics decoding, MWPM minimum-weight perfect matching and NN a neural network. Time per round gives the input period or the sustained or amortized processing time per syndrome round of the stated workload and does not measure feedback latency. Decoder and feedback latencies use source-specific endpoints, which can differ from $T_{\mathrm{e2e}}$ of Eq.~\eqref{eq:e2e-latency}. For Caune et al., time per round comes from 5- to 25-round stability experiments and the latencies from a separate nine-round feedback experiment. Yang et al.\ include sampling after the readout drive. Liu et al.\ time the return to the leaf from the last syndrome bits. DECONET gives $2.40~\mu\mathrm{s}$ in its abstract for the same workload, and Barber et al.\ give $210~\mathrm{ns}$ for the ASIC in their conclusion. A dash means not reported. $^{\ast}$Company blog or press release.
\end{minipage}
\end{table*}

\begin{enumerate}
\item \emph{Scale.} Closed loops on quantum devices involve a single small code block, typically at distance 3, whereas useful algorithms need many patches at larger distances, with decoding capacity that grows with them.
\item \emph{Operations beyond memory.} Most results concern memory or stability experiments, and real-time decoding of lattice surgery, transversal gates and magic-state preparation with feedforward is only beginning.
\item \emph{qLDPC codes.} Hardware-timing projections indicate sub-microsecond processing per cycle for a qLDPC memory~\cite{maurer2025real}, and real-time feedforward has been reported for a small qLDPC code~\cite{caldwell2025nvidia}, whereas continuous closed-loop decoding across interacting qLDPC blocks, with the accuracy, throughput and latency the intended logical operations need, remains a target.
\item \emph{Tail latency and robustness.} Guarantees on worst-case latency, and defined behaviour when syndrome data are lost or buffers overflow, are rarely reported.
\item \emph{Common benchmarks.} Published results use different noise models, decoding modes and latency definitions, as the table shows, and comparable benchmarks that include non-memory workloads and end-to-end latency would make progress measurable.
\end{enumerate}
Model mismatch links decoding performance to calibration. It can degrade an otherwise effective Decoder Station, and calibration, the subject of the next section, maintains both the working point of the device and the model used to interpret its records.

\section{Calibration during fault-tolerant execution}\label{sec:calibration}

Calibration keeps the Quantum Device at a characterized working point and keeps the models used to interpret it consistent with the device. QEC makes the whole machine sensitive to how well calibration does both. Stage~1 assumes both conditions (Sec.~\ref{subsec:stage-execution}), and Stage~2 turns their maintenance into an explicit system function carried out by the Calibration Gadget (Sec.~\ref{subsec:stage-calibration}).

For an odd-distance surface code well below its threshold $p_{\mathrm{th}}$, the logical error rate approximately follows $\varepsilon_{L}\propto(p/p_{\mathrm{th}})^{(d+1)/2}$ when the circuit, the decoder and the relative strengths of the fault mechanisms are fixed. A relative change in the physical error rate $p$ is amplified by the exponent $(d+1)/2$. Holding the threshold and prefactor fixed, a uniform $10\%$ rise of all fault probabilities at distance 25 raises $\varepsilon_{L}$ by a factor of about $1.1^{13}\approx3.5$. A mismatch between the decoder priors and the device can degrade performance further~\cite{sivak2024optimization}. Calibration therefore sets both the error rates that QEC must suppress and the model with which the decoder interprets syndromes.

Calibration has traditionally preceded computation. As a result, calibration during execution is less developed than real-time decoding. Automated dependency graphs, joint optimization of coupled parameters and commercial calibration frameworks help bring processors to a working point~\cite{kelly2018physical,klimov2024optimizing,machines2025quantum}, and language-model agents have begun to run parts of this procedure~\cite{cao2025automating,xu2026vibe}.

Surface-code experiments still interleave recalibration with data collection~\cite{acharya2023suppressing}. Hardware demonstrations of control updates from error-detection data have used short, dedicated runs~\cite{kelly2016scalable,sivak2026reinforcement}. Offline optimization of decoder priors has used records from memory experiments with known logical outcomes~\cite{sivak2024optimization}. Simulations have explored adaptive tracking of drifting noise~\cite{bhardwaj2026adaptive}.

\subsection{Offline and online calibration}\label{subsec:calibration-modes}

Offline calibration brings the device from its raw physical response to a working point before any fault-tolerant execution. It characterizes and tunes resonance frequencies, drive amplitudes and phases, readout discrimination and reset. It also benchmarks gates and complete QEC cycles and prepares the initial decoder model, including DEM fault probabilities where applicable. Every stage, including Stage~1, requires this preparation. Its output is a pulse library with hardware metadata for the Physical Controller, gate and cycle error models, and the initial decoder model, which is installed in the Decoder Station before execution and later updated through the Decoder model path.

The difficulty is scale. The number of parameters grows with the number of qubits, couplers and control lines, and crosstalk couples parameters that would otherwise be tuned independently. Calibration experiments can be arranged in a dependency graph and executed automatically, retuning only the nodes whose checks fail~\cite{kelly2018physical}. Coupled parameters such as operating frequencies can be optimized jointly against a model of the resulting errors. This approach reduced the mean CZ-cycle error measured by cross-entropy benchmarking by a factor of $6.4\pm1.0$ relative to unoptimized configurations on 68 tunable superconducting qubits. A separate model-based projection extended to 1057 qubits~\cite{klimov2024optimizing}. Commercial control stacks package such workflows, and Qolab reported that its QUAlibrate workflow took under 10 minutes compared with up to two hours by hand~\cite{machines2025quantum}.

Language-model agents have begun to take on decisions previously left to experts, such as which experiment to run next and whether to accept its result. The k-agents framework ran calibration experiments for hours on three adjacent qubits of a superconducting processor and prepared entangled states at the level reached by human scientists~\cite{cao2025automating}. In another demonstration, an agent used expert procedures packaged as reusable skills to complete single-qubit bring-up on a 112-qubit superconducting processor. It obtained valid fits for energy relaxation ($T_{1}$) and Ramsey fringes for 108 and 102 qubits, respectively. The procedure took 4.7 hours, compared with an estimated 18 to 24 hours for an expert~\cite{xu2026vibe}.

Online calibration may be needed if drift would exhaust the error budget during a run, particularly for computations projected to last hours or days~\cite{gidney2025factor}. In superconducting processors, changes in relaxation associated with fluctuating two-level-system defects have been observed between measurements separated by about fifteen minutes~\cite{klimov2018fluctuations}, and coherence fluctuates over multi-day measurements~\cite{burnett2019decoherence}. In a trapped-ion processor, qubit detuning drifted over hours together with the laboratory temperature~\cite{proctor2020detecting}. Neutral-atom arrays lose atoms continuously, which continuous reloading has compensated for more than two hours in arrays of over 3000 atoms~\cite{chiu2025continuous}, although reloading does not by itself recalibrate a running encoded computation.

The interleaved recalibration of current surface-code experiments, for example frequency checks and flux-bias corrections between batches of runs~\cite{acharya2023suppressing}, cannot support an uninterrupted multi-day computation if it requires stopping protection or resetting data-carrying qubits. In this regime, Stage~2 allows calibration to continue during execution.

Calibration must preserve the encoded state when resetting or re-preparing data qubits. Three strategies allow calibration around live logical data.

First, the QEC data themselves can serve as the calibration signal, since syndrome statistics carry information about the underlying error rates and reach the Calibration Gadget as Decode Info, while measurement-response data arrive as Hardware Info~\cite{kelly2016scalable,spitz2018adaptive,wagner2023learning,blume2025estimating,sivak2026reinforcement}.

Second, diagnostic experiments can run on idle or spare regions during gaps in the gadget schedule, or on qubits temporarily removed from a patch by code deformation. These measures aim to keep the stored logical information protected during calibration. In one proposed implementation, the isolation region includes qubits affected by calibration-induced crosstalk, and the code is enlarged as needed to compensate for any loss of code distance during deformation~\cite{fang2025caliqec}. The Logical Compiler plans such gaps from the resource availability that calibration reports in Calib Info, and the Logical-level Controller dispatches the experiments.

Third, logical patches can be moved away from a degraded region, which is then recalibrated while idle, as a recent proposal does by detecting transient drift from detector firing rates and remapping the affected logical qubits~\cite{poster2026reloqate}. Such relocation is planned by the Logical Compiler through Calib Info and realized by the Logical-level Controller with fault-tolerant operations (Sec.~\ref{subsec:stage-calibration}).

\begin{figure*}[tp]
\centering
\includegraphics[width=\textwidth]{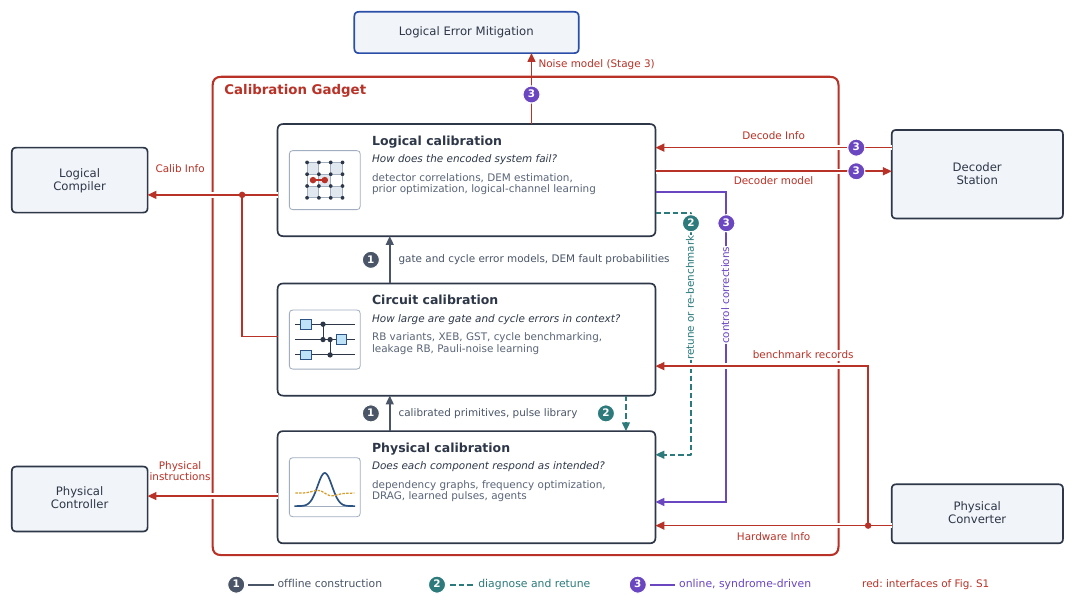}
\caption{Organization of the Calibration Gadget. Physical, circuit and logical calibration are ordered by the scope of the evidence they use, and each level is shown with its question and representative methods (Table~\ref{tab:calibration-levels}). Numbered arrows mark the internal portions of the three loops of Sec.~\ref{subsec:calibration-loops}, which close through the surrounding modules. The offline construction loop~(1) passes calibrated primitives and gate and cycle error models upward. The diagnose-and-retune loop~(2) runs between computations or on withdrawn regions. Circuit and logical calibration can request that physical calibration retune or re-benchmark the device. The online, syndrome-driven loop~(3) turns Decode Info into an updated Decoder model, an updated Noise model and control corrections. Red arrows show the interfaces of Fig.~\ref{fig:roadmap}. Hardware Info also carries the benchmark records used by circuit calibration. The other modules appear as grey-filled boxes. As in Fig.~\ref{fig:roadmap}, the readout characterization that informs Physical Error Mitigation is not drawn as a separate interface.}
\label{fig:calibration}
\end{figure*}

\subsection{Three levels of calibration}\label{subsec:calibration-levels}

The three levels of calibration differ in the scope of their evidence. Physical calibration examines individual components, circuit calibration examines gates and cycles in context, and logical calibration examines encoded execution with a specified code and decoder. Their models inform one another without requiring a strictly sequential calibration pipeline. Table~\ref{tab:calibration-levels} lists the question, input data, estimated quantities, representative methods and consumers of each level.

\begin{table*}[tp]
\centering
\caption{Levels of the Calibration Gadget. $T_2$ denotes the coherence time. DRAG denotes derivative removal by adiabatic gate and RL denotes reinforcement learning.}
\label{tab:calibration-levels}
\footnotesize
\setlength{\tabcolsep}{3pt}
\renewcommand{\arraystretch}{1.3}
\begin{tabular}{>{\raggedright\arraybackslash}p{0.06\textwidth}>{\raggedright\arraybackslash}p{0.13\textwidth}>{\raggedright\arraybackslash}p{0.15\textwidth}>{\raggedright\arraybackslash}p{0.2\textwidth}>{\raggedright\arraybackslash}p{0.22\textwidth}>{\raggedright\arraybackslash}p{0.14\textwidth}}
\hline
Level & Question & Input data & Estimated or tuned quantities & Representative methods & Consumers \\
\hline
Physical & Does each component respond as intended? & Spectroscopy, Rabi, Ramsey and decay curves, readout signals & Qubit, coupler and resonator frequencies, pulse amplitudes and phases, DRAG coefficient, flux predistortion and crosstalk, readout settings, $T_{1}$, $T_{2}$ & Dependency-graph calibration~\cite{kelly2018physical}, frequency optimization~\cite{klimov2024optimizing}, DRAG~\cite{motzoi2009simple}, RL pulse design~\cite{baum2021experimental}, agents~\cite{cao2025automating,xu2026vibe} & Physical Controller, circuit calibration, Physical Error Mitigation \\
Circuit & How do gates, measurements and cycles perform in context? & Measurement records of characterization circuits & Gate/cycle benchmark metrics, identifiable noise parameters, leakage and seepage rates, joint gate/SPAM models & RB variants~\cite{magesan2011scalable,magesan2012efficient}, GST~\cite{blume2017demonstration}, cycle benchmarking~\cite{erhard2019characterizing}, ACES~\cite{hockings2025aces}, MCM-CB~\cite{hines2025pauli}, leakage RB~\cite{wood2018quantification},~\cite{wu2024leakage} & Physical calibration, Logical calibration, Logical Compiler, Logical Error Mitigation \\
Logical & How does the encoded system fail? & Syndromes, detection events, decoder statistics, dedicated logical benchmarks & Detection-event rates, DEM probabilities, decoder priors, logical error per cycle, logical error suppression factor & Correlation analysis~\cite{chen2021exponential}, DEM estimation~\cite{blume2025estimating}, prior optimization~\cite{sivak2024optimization}, RL-guided retuning via physical calibration~\cite{sivak2026reinforcement}, logical Pauli-noise identification~\cite{wagner2023learning}, logical RB~\cite{combes2017logical} & Decoder Station, Logical Compiler, physical calibration, Logical Error Mitigation \\
\hline
\end{tabular}
\end{table*}

Physical calibration tunes the control parameters of individual components. It matters for QEC because residual gate errors, leakage and readout and reset errors can all increase the density of detection events and, below threshold, the logical error rate. Its drift tracking gives an early warning that a component is leaving its working point, and its readout characterization supplies the measurement-response model used by Physical Error Mitigation. Its pulses need not follow fixed analytic shapes, since model-free reinforcement learning has designed gates directly on hardware, producing a $12.4$-ns single-qubit gate versus a $36$-ns default DRAG pulse with no observed increase in leakage, and a cross-resonance gate with up to a $2.38$-fold reduction in measured infidelity relative to the same-day default~\cite{baum2021experimental}.

Circuit calibration combines gate- and cycle-level characterization with targeted retuning and validation under the intended execution schedule. Well-tuned isolated gates do not guarantee a good QEC cycle, because simultaneous gates suffer crosstalk, idle qubits dephase while others are driven and leakage can persist over many cycles. Benchmarking supplies evidence for this loop; a degraded score alone does not identify which control parameter should change.

The characterization method must match the quantity needed. Standard Clifford randomized benchmarking (RB) estimates an error-per-Clifford metric for the implemented gate set under stationary, approximately gate-independent Markovian noise. Stable state-preparation and measurement (SPAM) errors enter nuisance fit parameters; RB does not separately determine those errors. Interleaved RB estimates a selected gate's error with systematic uncertainty from the reference experiment~\cite{magesan2011scalable,magesan2012efficient}. On small subsystems, gate set tomography (GST) jointly estimates gate and SPAM models, with gauge freedom and model-consistency tests that matter when interpreting coherent errors~\cite{blume2017demonstration}. Cross-entropy benchmarking (XEB) instead compares measured samples with ideal circuit probabilities; interpreting its score as fidelity requires a noise model~\cite{arute2019quantum}. Scalar benchmark metrics alone do not specify the fault probabilities required by a decoder.

Cycle benchmarking uses local Pauli randomization to characterize Clifford layers, estimating process fidelity and identifiable Pauli-fidelity combinations for the dressed cycle, which includes the randomizing operations~\cite{erhard2019characterizing}. It does not generally determine every gate-level Pauli error probability: distinct parameter assignments can give the same data unless additional trusted operations or model constraints resolve the ambiguity~\cite{chen2023learnability}. The experimentally demonstrated protocol of Harper et al.\ resolves noise correlations after averaging over local Pauli axes, rather than recovering every $X$, $Y$ and $Z$ error rate separately~\cite{harper2020efficient}. Averaged circuit eigenvalue sampling (ACES) connects characterization more directly to QEC by estimating circuit-relevant Pauli parameters and averaged spatial correlations for syndrome-extraction circuits under a structured noise model~\cite{hockings2025aces}.

A complete QEC cycle also contains measurement and reset, whose errors are not characterized by a unitary-cycle benchmark alone. Mid-circuit measurements require information about both the reported outcomes and the conditional post-measurement states, including disturbances to unmeasured data qubits. Mid-circuit-measurement cycle benchmarking (MCM-CB) applies Pauli-noise learning to such measurement-containing layers using a randomized quantum-instrument model~\cite{hines2025pauli}. Reset and measurement-induced disturbances must be assessed in the schedule in which the qubits are reused. Leakage characterization must likewise distinguish population leaving the computational subspace from seepage back into it~\cite{wood2018quantification}. Pauli-only leakage benchmarking reduces control requirements on leakage subspaces, and its interleaved variant addresses target gates under stated noise assumptions~\cite{wu2024leakage}. Ignoring leakage in an ordinary RB fit can overestimate gate fidelity~\cite{chen2025rbleakage}.

Propagating modeled faults through the stabilizer circuit gives their detector signatures and logical-observable flips. A predictive circuit-level DEM requires validated fault probabilities and an independent-mechanism representation, or an explicit approximation~\cite{gidney2021stim}. Characterization results should therefore record the benchmark metric, execution context, noise assumptions and uncertainty, rather than reporting a generic ``error rate.'' In particular, average gate infidelity, process infidelity and leakage probability are distinct quantities. Model predictions should be checked against independent syndrome data before the resulting decoder model is activated.

Logical calibration uses records from the encoded system to estimate detection-event rates, DEM fault probabilities, decoder priors and logical error rates. It does not directly tune logical qubits or control parameters; its estimates can guide control updates through physical calibration.

Within an assumed noise model, pairwise correlations between detection events yield estimates of the probabilities of graph-like fault mechanisms~\cite{chen2021exponential}. Higher-order correlations in multicycle records can identify more general DEM events. Learning their logical effects can also require final logical measurements or assumptions linking detector and logical signatures~\cite{blume2025estimating}. For a specified decoder, one can optimize priors by minimizing logical failures on dedicated memory data with known logical outcomes~\cite{sivak2024optimization}.

What can syndrome statistics alone identify? Under correlation and correctability assumptions, they determine phenomenological Pauli noise up to logical equivalence~\cite{wagner2023learning}. Recent work extends this approach to Pauli noise in fault-tolerant Clifford circuits, giving explicit identifiability conditions and efficient estimators for learning logical noise from syndrome data under structured circuit-level Pauli models~\cite{zheng2026efficient,xiao2026insitu}. Predicting logical performance and reconstructing the underlying physical faults can require different information.

The records available during execution also determine what can be monitored online. Exporting the required records and decoder diagnostics allows the system to track detection-event rates and decoder statistics during computation. Direct validation of logical error per cycle, of the logical error suppression factor $\varepsilon_L(d)/\varepsilon_L(d+2)$~\cite{acharya2025quantum} and of logical randomized-benchmarking fidelities~\cite{combes2017logical} generally requires known logical states or dedicated runs. This validation takes place offline or on spare resources. Together with the gate and cycle models of circuit calibration, logical calibration supplies the Noise model to Logical Error Mitigation, where model uncertainty contributes to the residual bias through the chosen estimator (Sec.~\ref{subsec:stage-mitigation}).

\subsection{Calibration loops}\label{subsec:calibration-loops}

The three calibration loops differ in when they run and what data trigger an update. Figure~\ref{fig:calibration} shows how these loops connect the calibration levels to the rest of the architecture. The offline construction loop runs before a computation. The diagnose-and-retune loop runs between computations or on regions temporarily withdrawn from service. The online loop uses records from the running computation. The ability to maintain device characterization during execution, either online or by retuning withdrawn regions, distinguishes Stage~2 from Stage~1.

The offline construction loop builds a working point from the bottom up. It runs at bring-up, after a thermal cycle and after other major interventions, and its main parameters are set by simple experiments, each of which fixes one aspect of an operation. On a superconducting processor, spectroscopy and Ramsey measurements set qubit frequencies. A frequency error appears as a phase error. Rabi measurements set pulse amplitudes, whose errors cause over- or under-rotation. The DRAG coefficient sets a derivative quadrature component that suppresses leakage to the second excited state, with a calibrated detuning or phase correction compensating the accompanying phase error~\cite{motzoi2009simple,chen2016measuring}.

Readout frequency, power and duration trade assignment error against measurement-induced transitions and cycle time~\cite{bengtsson2024model}. A calibrated flux-crosstalk matrix compensates the static, locally linear shifts that each bias line causes on other qubits~\cite{dai2021calibration,barrett2023learning}. Pulse predistortion compensates for dynamic distortion of the control waveform~\cite{rol2020time}. For two-qubit gates, the swap angle $\theta$ and conditional phase $\phi$ of a flux-activated fSim-type gate are tuned to their targets together with the accompanying single-qubit phase corrections~\cite{foxen2020demonstrating}. The operating frequencies of all qubits are chosen jointly to avoid defects and frequency collisions~\cite{klimov2024optimizing}.

The resulting pulse library and hardware metadata pass to circuit and logical calibration, which supply the fault probabilities of the initial DEM when the gate and cycle error models are sufficiently resolved. How far this loop is automated (Sec.~\ref{subsec:calibration-modes}) determines how quickly a machine returns to service.

The diagnose-and-retune loop locates and removes the cause of a degradation. A degraded benchmark or health metric, such as a rise in error per Clifford, cycle infidelity, leakage rate or local detection-event rate, triggers this loop but does not identify which pulse parameter, readout setting or crosstalk compensation needs adjustment. Circuit or logical calibration then issues a retune or re-benchmark request. Follow-up experiments walk down the dependency graph until they locate the stale parameter~\cite{kelly2018physical}, and physical calibration corrects it through Physical instructions.

Tensor networks can also support diagnosis by learning the probabilities of fault events from syndrome records and logical observables measured in memory experiments, which can improve decoding~\cite{pancotti2026exact}. Translating these model updates into corrections to pulses or other qubit controls still requires a validated relation between the inferred faults and the control parameters.

Spectral analysis of repeated benchmarks can separate genuine drift from statistical fluctuation and thereby decide when the loop should fire~\cite{proctor2020detecting}. The loop takes the affected region out of service while it runs, so calibration marks the region as unavailable in Calib Info and the Logical Compiler withdraws it from the computation, using the strategies for calibrating around live data described above.

The online, syndrome-driven loop tracks drift from the records of the running computation without interrupting it. The observation window sets the update rate, which can differ from the QEC cycle rate. Decode Info from the Decoder Station supplies detection-event statistics, acceptance rates and fast--slow disagreements.

The loop tracks each detector's detection-event rate, which is sensitive to faults in its spacetime neighbourhood. It also tracks correlations between pairs of detectors. Within an identifiable independent-edge model, these correlations estimate an effective probability $p_{ij}$ for the edge joining detectors $i$ and $j$. For $0<p_{ij}<1/2$, this gives the positive matching weight $\log[(1-p_{ij})/p_{ij}]$. The estimate cannot distinguish physical mechanisms that share a detector signature~\cite{chen2021exponential}. Syndrome correlations of higher order extend this approach to faults that trigger more than two detectors, including correlated errors on several qubits and events represented by hyperedges~\cite{remm2026experimentally,takou2025estimating}. The estimators still assume independent fault mechanisms within the chosen representation, so they remain subject to identifiability constraints and do not reconstruct arbitrary statistically dependent noise.

The observation window must be long enough for statistical precision, yet updates must take effect quickly enough to track drift. Any exploration of control settings must stay within the validated operating regime of the gadgets. Statistics that depend on the current priors, such as how often each fault mechanism appears in corrections, can bias updates derived from them. Raw detection-event statistics of a fixed executed circuit, taken before any decoder-dependent selection, do not depend on the priors.

Syndrome-based estimators can update identifiable fault probabilities as the noise drifts~\cite{spitz2018adaptive,bhardwaj2026adaptive}. In the architecture proposed here, the resulting Decoder model is sent to the Decoder Station and activated at a task boundary (Sec.~\ref{subsec:stage-calibration}). This deployment policy is distinct from the offline decoder-prior optimization of Ref.~\cite{sivak2024optimization}. A Noise model is supplied to Logical Error Mitigation only after validation for that use. Proposed control corrections return to physical calibration, which applies them through Physical instructions. A reduced detection-event rate must also be checked against loss of syndrome sensitivity~\cite{sivak2026reinforcement}.

Parts of the online loop have been demonstrated, mostly in short dedicated experiments or in simulation. Adaptive and windowed estimators track time-dependent noise from syndrome data alone~\cite{spitz2018adaptive,bhardwaj2026adaptive}. An early hardware demonstration used error-detection data to optimize qubit parameters in situ~\cite{kelly2016scalable}. Other approaches use temporal priors to track drift. Gaussian processes predict Pauli error rates from correction records or syndrome patterns to update decoding weights~\cite{huo2017learning}. Sequential Monte Carlo inference uses tensor network likelihoods to track parameters of a specified noise family, including amplitude damping~\cite{kobori2025bayesian}. The latter was tested with ideal syndrome measurements under Markovian noise in a code capacity setting.

In repeated short surface-code experiments on a Willow processor, reinforcement learning used the detection-event rate to steer the control parameters. In the distance-5 experiment with injected drift, this reduced the standard deviation of the logical error rate by a factor of 2.4, or 3.5 when decoder parameters were also optimized using logical-error estimates. Simulations tested uninterrupted steering at distance 3. Separate simulations up to distance 15 found a system-size-independent convergence rate near the optimum~\cite{sivak2026reinforcement}.

Under Pauli twirling and suitable locality and detectability assumptions, the detection-event objective has positive curvature in detector-visible directions near the calibrated point. For slowly varying parameters, theory bounds the dynamic regret of local updates~\cite{gong2026provably}. These local guarantees do not equate detection event rates with logical error rates or establish global convergence of the reinforcement learning policy, so logical performance still needs to be validated.

Identifiability sets a further limit. Within an assumed noise model, syndrome statistics constrain only identifiable combinations of fault probabilities. If mechanisms with indistinguishable detector signatures lead to different predictions or control decisions, the loop needs additional information~\cite{wagner2022pauli,wagner2023learning}.

The results of all three loops leave the Calibration Gadget through the output interfaces of Fig.~\ref{fig:roadmap}. Physical calibration sends Physical instructions to the Physical Controller. Circuit and logical calibration send Calib Info to the Logical Compiler. Logical calibration supplies the Decoder model to the Decoder Station and, in Stage~3, the Noise model to Logical Error Mitigation (Sec.~\ref{subsec:stage-mitigation}). Readout characterization also informs Physical Error Mitigation, which Fig.~\ref{fig:roadmap} does not draw as a separate interface. Each update takes effect at a defined boundary, a scheduled point for control settings and a task boundary for decoder models (Sec.~\ref{subsec:stage-calibration}).

\subsection{Status and open problems}\label{subsec:calibration-status}

Offline calibration, which precedes execution from Stage~1 on, is established practice, whereas the calibration during computation that Stage~2 adds has been demonstrated only in parts, with hardware data for decoder priors and control parameters and in simulation for drift estimation and relocation~\cite{sivak2024optimization,sivak2026reinforcement,bhardwaj2026adaptive,poster2026reloqate}. Supplying characterized models to the error mitigation of Stage~3 adds a further demand on their reliability, and several problems remain open:
\begin{enumerate}
\item \emph{Scaling.} Calibration downtime, unavailable-qubit overhead and classical processing costs must remain manageable as the machine grows; parallel calibration must also respect crosstalk constraints.
\item \emph{Calibrating around live logical data.} Diagnostic experiments, spare regions and patch relocation must be scheduled without disturbing protected information, which requires close cooperation between calibration and the execution planning of the Logical Compiler and the Logical-level Controller.
\item \emph{Identifiability.} Syndrome data determine only part of a general noise model~\cite{wagner2022pauli}, and dedicated gate-set experiments also have unidentifiable parameter combinations~\cite{chen2023learnability}. The division of work must therefore specify which parameters can be learned from each data source and which require extra assumptions or trusted operations.
\item \emph{Consistency.} Mutually dependent updates to the Physical Controller, the Logical Compiler and the Decoder Station require coordinated activation, with the applicable circuit and model versions retained in the execution records.
\item \emph{Certification.} Error mitigation and resource estimation require bounds on both statistical uncertainty and model mismatch. Validation should include data not used for fitting, the effects of drift, and the sensitivity of the intended task to unresolved noise parameters.
\end{enumerate}

\section{Error mitigation for observable estimates}\label{sec:mitigation}

In the architectures considered here, quantum error correction (QEC) protects the encoded state during a computation through repeated syndrome extraction. Quantum error mitigation (QEM) combines data from noisy executions to improve an estimate of an ideal result. Mitigation generally cannot supply a corrected quantum state for the next operation. It trades additional circuit executions, characterization data or quantum resources for a reduction in the error of a specified output estimator~\cite{temme2017mitigation,endo2018practical,cai2023review}. In the architecture of Fig.~\ref{fig:roadmap}, Stage~3 incorporates this capability through Physical Error Mitigation and Logical Error Mitigation. The former addresses errors in physical-level observations and executions, while the latter targets residual errors in the decoded outputs of logical computations.

Error mitigation was initially developed for noisy circuits without full quantum error correction. Zero-noise extrapolation (ZNE) extrapolates measurements taken at deliberately amplified noise levels~\cite{li2017variational,temme2017mitigation}. Probabilistic error cancellation (PEC) statistically inverts characterized noise channels~\cite{temme2017mitigation,endo2018practical}. Subsequent experiments demonstrated their usefulness on superconducting processors. ZNE improved variational calculations~\cite{kandala2019error}, was extended to circuits with up to 26 qubits and 1080 CNOT gates~\cite{kim2023scalable}, and enabled estimates of observables in 127-qubit quantum simulations~\cite{kim2023utility}. Sparse Pauli-Lindblad noise learning made PEC experimentally accessible on larger systems~\cite{vandenberg2023pec}. For these expectation-value estimates, the benefit depends on the accuracy of noise characterization, the sampling budget and the structure of the observable.

The role of mitigation changes when QEC becomes available. An encoded computation can already suppress most physical faults, leaving a smaller residual logical error channel. Mitigating this channel can be less costly than mitigating the full physical circuit, provided its accumulated logical noise remains sufficiently small.

Theoretical proposals have combined protected Clifford operations with mitigation of noisy encoded non-Clifford gates~\cite{piveteau2021encoded}, and examined QEM as a resource-saving component of early fault-tolerant architectures~\cite{suzuki2022universal}. More recently, experiments have applied ZNE to repetition-code and surface-code circuits~\cite{zhang2026logical}, while proposals have used decoder confidence, syndrome information and logical noise models for post-selection, PEC and extrapolation~\cite{smith2024exclusive,xie2026noiseagnostic,zhou2025soft}. These developments suggest that QEM need not disappear as QEC improves, although its usefulness depends on the logical circuit, target accuracy and available execution budget.

\subsection{Mitigation targets and costs}
\label{subsec:mitigation-levels}

We classify mitigation methods by the quantity they estimate. A method can modify physical gates to reduce bias in a logical observable.

Consider an ideal computation represented by a channel $\mathcal{U}$, an input state $\rho_0$ and a target observable $O$. The desired result is
\begin{equation}
\mu=\operatorname{Tr}[O\mathcal{U}(\rho_0)].
\end{equation}
The available device instead implements a noisy channel $\widetilde{\mathcal{U}}$. An error-mitigation protocol constructs an estimator $\widehat{\mu}$ using measurements from one or more accessible circuit configurations. Its performance is determined by both its bias and variance,
\begin{equation}
\operatorname{MSE}(\widehat{\mu})
=
\left(\mathbb{E}[\widehat{\mu}]-\mu\right)^2
+
\operatorname{Var}(\widehat{\mu}).
\label{eq:mitigation-mse}
\end{equation}
A smaller systematic bias does not necessarily imply a more accurate estimate at fixed cost, because mitigation can increase statistical variance. The total resources must include characterization experiments, additional circuit configurations, repeated shots, rejected executions and classical processing~\cite{cai2023review,takagi2022limits}.

At the physical level, mitigation operates on measurement records or on families of physical circuit executions. Readout mitigation estimates the effect of imperfect measurement assignment and compensates for it in the reported statistics. Circuit-level methods instead attempt to remove the influence of gate and idle errors from the target estimator. Some require a calibrated noise model, whereas others rely on controllable noise amplification, known symmetries, classically simulable training circuits or multiple copies of a noisy state. These methods can improve the output of an unencoded physical circuit and may also be applied to physical operations within an encoded computation.

At the logical level, mitigation targets the decoded result. A logical computation consists of encoded state preparation, protected memory and logical operations, syndrome extraction, decoding and logical measurement. Residual errors arise from physical fault combinations that are not corrected, from imperfect logical operations and from preparation and measurement procedures. Logical Error Mitigation uses information about these failures to improve an estimator of the ideal logical result. Its inputs may include decoded logical outcomes, Pauli-frame records, syndrome histories, decoder confidence and an effective logical noise model. Two faults with indistinguishable detector signatures can affect the logical observable differently. Detector statistics alone cannot resolve this difference. A validated DEM predicts the observable flips encoded in its fault mechanisms.

The two levels also differ in their resource scaling. For a PEC representation of an ideal operation,
\begin{equation}
\mathcal{G}
=
\sum_j \eta_j\widetilde{\mathcal{G}}_j,
\qquad
\gamma=\sum_j|\eta_j|,
\end{equation}
the ideal expectation is recovered by sampling accessible noisy operations $\widetilde{\mathcal G}_j$ with signed weights, provided the decomposition and noise model are accurate. At location $\ell$, the absolute values of the signed coefficients $\eta_j$ sum to $\gamma_\ell$. For independently sampled operations and an observable bounded by one in magnitude, the single-shot variance is bounded by
\begin{equation}
\Gamma_{\mathrm{PEC}}
=
\prod_{\ell}\gamma_{\ell}^{2}.
\label{eq:pec-overhead}
\end{equation}
For weak independent logical Pauli noise with total nonidentity probability $p_\ell$ at location $\ell$, inversion with ideal Pauli corrections gives $\gamma_\ell=1+2p_\ell+O(p_\ell^2)$. To leading order, $\Gamma_{\mathrm{PEC}}\simeq\exp(4\sum_\ell p_\ell)$ as in Fig.~3a of the main text~\cite{suzuki2022universal,piveteau2021encoded}. Replacing physical operations by sufficiently reliable logical operations can reduce that accumulated strength, but does not eliminate the fundamental sampling limitation~\cite{temme2017mitigation,takagi2022limits}. Similarly, post-selection with acceptance probability $P_{\mathrm{acc}}$ increases the cost per accepted sample by a factor $1/P_{\mathrm{acc}}$, before accounting for any change in estimator variance.

Table~\ref{tab:mitigation-methods} summarizes representative mitigation methods, their information requirements and their demonstrated maturity. The physical and logical categories identify the target estimator; hybrid methods deliberately connect the two levels.

\begin{table*}[tp]
\centering
\caption{Representative error-mitigation methods and their roles in the execution stack. The status column distinguishes hardware demonstrations from theoretical and numerical proposals.}
\label{tab:mitigation-methods}
\footnotesize
\setlength{\tabcolsep}{3pt}
\renewcommand{\arraystretch}{1.3}
\begin{tabular}{
>{\raggedright\arraybackslash}p{0.10\textwidth}
>{\raggedright\arraybackslash}p{0.19\textwidth}
>{\raggedright\arraybackslash}p{0.20\textwidth}
>{\raggedright\arraybackslash}p{0.29\textwidth}
>{\raggedright\arraybackslash}p{0.12\textwidth}}
\hline
Target & Representative methods & Required information & Main cost or limitation & Status \\
\hline
Physical readout &
Assignment-matrix inversion, matrix-free mitigation~\cite{bravyi2021readout,nation2021readout} &
Readout calibration, correlations between measured qubits &
Calibration cost, noise-model mismatch and amplification of statistical fluctuations; does not undo quantum backaction &
Hardware demonstrated \\
\hline
Physical circuit &
ZNE~\cite{temme2017mitigation,kandala2019error,kim2023utility} &
Controlled noise scaling, measurements at several noise strengths &
Extrapolation bias, additional circuits and increased estimator variance &
Hardware demonstrated \\
\hline
Physical circuit &
PEC~\cite{endo2018practical,vandenberg2023pec} &
Characterized noise channels and an implementable quasiprobability decomposition &
Sampling overhead, model mismatch and noise drift &
Hardware demonstrated \\
\hline
Physical circuit &
Symmetry verification, Clifford data regression, virtual distillation~\cite{bonet2018symmetry,czarnik2021regression,huggins2021distillation} &
Known conserved quantities, classically tractable training data or multiple state copies &
Rejected shots, training-model generalization or additional quantum resources &
Method-dependent demonstrations \\
\hline
Logical circuit &
Encoded-gate PEC and QEC-assisted mitigation~\cite{piveteau2021encoded,suzuki2022universal} &
Encoded gate models, logical error rates and circuit structure &
Sampling cost from residual logical faults; restrictions on circuit and gate set &
Theory and resource analysis \\
\hline
Logical output &
Exclusive decoding and decoder-informed post-selection~\cite{smith2024exclusive,zhou2025soft} &
Syndrome history and a decoder confidence score &
Acceptance probability, selective bias and conditional logical failure rate &
Numerical studies \\
\hline
Logical output &
Logical ZNE and spacetime noise inversion~\cite{zhang2026logical,xie2026noiseagnostic} &
Physical noise scaling or suitable logical-noise information and samplers &
Extrapolation or sampling overhead and assumptions on the logical noise process &
Hardware ZNE; theory for noise inversion \\
\hline
Hybrid &
Physical-level QEM within QEC, error detection combined with PEC~\cite{jeon2026physical,fischer2026spacetime} &
Physical noise models, syndrome records and accepted logical outcomes &
Combined sampling and rejection overhead; correlations after conditioning &
Theory and targeted hardware tests \\
\hline
\end{tabular}
\end{table*}

\subsection{Physical error mitigation}
\label{subsec:physical-mitigation}

Physical Error Mitigation acts on data produced by the Quantum Device or on modified physical executions dispatched by the control stack. Its central task is to construct an improved estimate of an observable despite imperfect physical gates and measurements. The appropriate method depends on the dominant error mechanism, the observable being estimated and the extent to which the noise can be characterized or controlled.

Measurement-error mitigation provides the most direct connection with calibration. For a computational-basis measurement, let $\boldsymbol{p}$ denote the distribution an ideal measurement would give on the actual pre-measurement state and $\boldsymbol{q}$ the observed distribution. Under a classical assignment model,
\begin{equation}
\boldsymbol{q}=A\boldsymbol{p},
\end{equation}
where $A_{yx}$ is the probability of reporting bit string $y$ when the ideal measurement result is $x$. Calibration experiments estimate $A$, and a mitigation procedure uses its inverse or a constrained reconstruction to estimate the desired probabilities or observable expectations. A general assignment matrix grows exponentially with the number of measured qubits. Tensor-product and correlated-noise approximations reduce this burden~\cite{bravyi2021readout}, while matrix-free methods avoid forming and inverting the full matrix by working in a subspace determined by observed bit strings~\cite{nation2021readout}.

Inversion is nevertheless limited by the conditioning of the measurement channel. When columns of $A$ are nearly linearly dependent, inversion amplifies sampling noise and calibration errors and can yield negative entries. Such negative entries are not physical probabilities, although signed intermediate estimates can be useful for estimating observables.

A classical correction to the final record cannot undo the disturbance caused by a mid-circuit measurement. Nor can it reverse a feedback action already triggered by a wrong outcome. Such errors must be addressed by the execution protocol and decoder. Readout mitigation therefore requires readout characterization from the Calibration Gadget, but cannot replace calibrated measurement, reset and syndrome extraction.

Gate and circuit errors motivate methods that modify the executed experiment. ZNE measures an observable at distinct noise scale factors $\lambda_j$ and extrapolates towards the zero-noise limit. For Richardson extrapolation of order $m$ with weights $w_j$ on $m+1$ estimates,
\begin{equation}
\begin{split}
\widehat{\mu}_{\mathrm{ZNE}}
&=
\sum_{j=0}^{m}w_j\widehat{\mu}(\lambda_j), \\
\sum_j w_j &= 1,
\qquad
\sum_j w_j\lambda_j^k = 0
\quad(1\leq k\leq m).
\end{split}
\label{eq:zne}
\end{equation}
When the observable has a sufficiently regular expansion in the scaled noise strength and the intended scaling is accurately realized, these conditions cancel the first $m$ noise-dependent terms~\cite{li2017variational,temme2017mitigation}. Noise can be amplified through pulse stretching, circuit folding or more targeted stochastic noise injection. These procedures are not equivalent for general hardware noise. Pulse stretching changes exposure to decoherence and may alter control errors, while gate folding can modify coherent-error accumulation and leakage. A reliable ZNE pipeline must therefore validate that the implemented circuit family follows a suitable noise-scaling model.

ZNE was experimentally demonstrated in variational calculations on superconducting devices~\cite{kandala2019error}. Subsequent experiments combined noise characterization and suppression techniques with extrapolation on larger circuits. Kim et al.\ demonstrated ZNE using up to 26 qubits and 1080 CNOT gates~\cite{kim2023scalable}. They later used calibrated probabilistic error amplification to obtain observable estimates on a 127-qubit processor~\cite{kim2023utility}. The latter experiment provided substantial evidence that error-mitigated expectation values can be measured beyond the scale of direct brute-force classical simulation. Its results, however, concerned selected observables and circuit families, rather than arbitrary output distributions or long computations with a guaranteed error bound. Finite-order ZNE generally retains extrapolation bias. Its reliability depends on the choice of extrapolation model and the range of accessible noise strengths.

PEC takes a different approach. It decomposes an ideal operation into a signed combination of experimentally accessible noisy operations and samples this decomposition to obtain an unbiased estimator when the model is exact~\cite{temme2017mitigation,endo2018practical}. PEC cancels the modeled noise without extrapolating from higher noise levels. Negative quasiprobabilities make this cancellation costly. The sampling factor in Eq.~\eqref{eq:pec-overhead} can become prohibitively large as circuit depth grows. If the learned channel differs from the hardware process, the estimator can remain biased on the device.

Sparse noise models have made this approach more practical. Van den Berg et al.\ constructed a learnable sparse Pauli-Lindblad model, including specified correlations, and used it for experimental PEC on superconducting processors~\cite{vandenberg2023pec}. Pauli randomization helps bring the effective noise closer to the assumed stochastic structure, although it does not remove all forms of crosstalk, leakage or temporal correlation. The resulting mitigation capability depends on which noise parameters can be identified from characterization experiments and whether they remain valid for the target schedule. Circuit calibration supplies the model, but the mitigation procedure must additionally record its inversion cost and uncertainty.

Other methods use structural information about the computation rather than an explicit inverse for every gate. Symmetry verification measures conserved quantities and discards or reweights outcomes inconsistent with the intended symmetry sector~\cite{bonet2018symmetry}. For a noisy output state $\rho$ and a projector $\Pi$ onto that sector, the post-selected expectation is
\begin{equation}
\mu_{\mathrm{SV}}
=
\frac{\operatorname{Tr}[O\Pi\rho\Pi]}
{\operatorname{Tr}[\Pi\rho]},
\label{eq:symmetry-verification}
\end{equation}
provided the denominator is nonzero and the measurement protocol implements the required projection. The estimator gives the expectation in the accepted symmetry sector. Errors within that sector can still bias the result, and rejected shots increase the execution cost.

Clifford data regression learns a mapping from noisy to ideal observables using related circuits whose exact values can be computed classically~\cite{czarnik2021regression}. Its effectiveness depends on the training circuits being representative of the target noise and observable. Virtual distillation uses $M$ copies of a noisy state $\rho$ to estimate expectation values associated with $\rho^M/\operatorname{Tr}(\rho^M)$. This procedure suppresses subdominant eigencomponents and, for a nondegenerate largest eigenvalue, selects the dominant eigenstate as $M$ grows. That state need not coincide with the ideal target~\cite{huggins2021distillation}. These methods provide complementary choices when noise inversion is too expensive or the circuit has additional exploitable structure.

The choice of estimator determines which parts of the execution system must participate. Readout mitigation can operate mainly on measurement records, whereas ZNE and PEC require the Logical Compiler or execution scheduler to generate compatible physical circuit variants. Symmetry verification and virtual distillation may require additional quantum operations or resources. The choice among them must be made using the target observable, the available Noise model and the total shot budget.

\subsection{Logical error mitigation}
\label{subsec:logical-mitigation}

Logical Error Mitigation addresses the residual errors left after QEC and decoding. It acts on decoded logical outcomes. Below threshold, an error-correcting code suppresses many low-weight physical faults, so the effective logical noise per protected operation can be much smaller than the physical noise accumulated in the underlying circuit. Mitigating the residual channel can therefore cost less, although correlations across logical operations can complicate its characterization.

The earliest proposals combined QEC and mitigation by targeting the operations that were hardest to protect. Piveteau et al.\ considered encoded Clifford+$T$ circuits in which Clifford operations are protected by error correction while noisy encoded $T$ gates are mitigated through quasiprobability sampling~\cite{piveteau2021encoded}. This replaces some of the hardware cost of fault-tolerant non-Clifford operations with a statistical cost, and is advantageous only over a restricted range of circuit sizes and error strengths. Suzuki et al.\ developed a broader framework for QEC-assisted mitigation and analyzed how it can reduce the resources needed in early fault-tolerant computation~\cite{suzuki2022universal}. The resource savings depend on how the sampling cost grows with circuit size and error strength.

A second direction uses the information already generated by error correction. A conventional decoder maps a syndrome history to a correction or Pauli-frame update. Some decoders also estimate the probability that the correction fails under the assumed noise model. Exclusive decoding uses confidence scores such as matching-weight gaps to reject instances for which the decoder cannot identify a sufficiently reliable correction. Smith et al.\ studied such decoders for surface codes and showed, in numerical analyses, improved conditional logical failure rates together with an explicit trade-off in acceptance probability~\cite{smith2024exclusive}. They also examined their resource implications for magic-state distillation.

Decoder-informed mitigation extends this idea beyond a binary accept-or-reject decision. A decoder may provide class likelihoods or posterior probabilities of logical errors given the syndrome history. Such soft information can be used to select shots, estimate effective logical channels or construct weighted estimators. Zhou et al.\ proposed a framework using this information for post-selection, PEC and ZNE in fault-tolerant circuits~\cite{zhou2025soft}. Their numerical studies of surface-code circuits and application benchmarks found that reusing QEC records reduced errors and saved resources without separately characterizing every logical operation in full. The savings depend on the noise model and the accuracy of the decoder likelihoods. Quantifying end-to-end savings also requires measuring the cost of extracting and using these likelihoods on hardware.

Error detection can also reduce the overhead of mitigating residual faults. Fischer et al.\ developed a spacetime description of post-selected noise and combined error detection with PEC~\cite{fischer2026spacetime}. Their superconducting experiments tested the noise description and applied the combined protocol to transverse-field Ising dynamics. At six Trotter steps, the inferred sampling overhead fell by a factor of 63 relative to PEC alone. Both protocols used the same filter for non-Markovian errors. The comparison includes the cost of syndrome-based rejection and excludes the time per circuit execution.

A third direction adapts standard mitigation methods to encoded computations. In an experimental demonstration, Zhang et al.\ applied ZNE to error-correction circuits on superconducting processors, including repetition codes of distances 3, 5 and 7 and a distance-3 rotated surface code~\cite{zhang2026logical}. Their method amplifies noise on physical qubits, then extrapolates the decoded logical observables. The dependence of logical error on amplified physical noise reflects the fault structure and code distance, providing a basis for polynomial extrapolation. Adding ZNE to QEC reduced errors further, including in multiround repetition-code circuits. The distance-3 surface-code experiment shows how amplifying physical noise enables logical extrapolation without a tunable source of logical noise. The scaling of extrapolation error and sampling cost in large universal logical circuits remains an open question.

Physical noise mitigation can also preserve the original decoder. Jeon and Cai proposed a framework for applying linear QEM methods at the physical level before QEC and showed that the resulting linear estimator can be evaluated with the original decoder~\cite{jeon2026physical}. For the PEC memory protocols and noise assumptions they studied, cancellation of leading-order faults increased the effective distance scaling, with numerical examples in repetition and surface codes. The effective distance describes the scaling of the mitigated estimator's error. The underlying code distance is unchanged.

Liu et al.\ developed virtual channel purification and related it to virtual error correction, providing another route to combine purification and coding rather than treating the two procedures as independent layers~\cite{liu2025virtualchannel}. These proposals illustrate that the boundary between physical and logical mitigation is an architectural interface rather than a strict separation between applicable mathematical techniques.

The characterization problem is particularly important for logical PEC. A naive approach would reconstruct the complete logical channel for every gate and invert it, but this becomes increasingly costly as the number of encoded qubits grows. Moreover, a decoder error model does not always determine the logical channel uniquely. Xie et al.\ introduced spacetime noise inversion, a theoretical construction for temporally uncorrelated Pauli noise with error-free Pauli gates. The estimator is unbiased when the total nonidentity probability of the spacetime channel is known and below one half and the sampler reproduces its Pauli distribution~\cite{xie2026noiseagnostic}. This construction reduces the number of noise parameters that must be estimated explicitly. Its accuracy still depends on the estimated error parameter, and estimating the mitigated observable incurs a sampling cost.

Which logical noise parameters can the system infer from the available records? Their values can depend on the syndrome and decoder. The mitigation procedure must also establish whether an effective channel description remains valid throughout the logical circuit. Logical faults can be correlated across qubits and time, and the correlations induced by decoding or conditioning may differ from those of the physical noise model. A complete logical-channel model is usually more demanding than a set of scalar logical error rates measured in memory experiments. Before Logical Error Mitigation uses the Noise model supplied by calibration, the system must validate the predictions relevant to the target observable.

\subsection{Mitigation loops and execution interfaces}
\label{subsec:mitigation-loops}

Both physical and logical mitigation require the system to construct an estimator, execute the required circuit variants and validate the result. Unlike the calibration loops of Sec.~\ref{subsec:calibration-loops}, these activities do not primarily retune the device. They use measurement records and noise information to return a mitigated estimate and its uncertainty.

The estimator-construction loop starts from the computational task. The Logical Compiler identifies the desired observable or output quantity, its required accuracy, the available quantum resources and the allowed execution time. It selects whether mitigation should act on physical readout, physical circuit noise, logical operations or decoded logical results. This choice determines the required auxiliary circuits and calibration data.

ZNE requires noise-scaled circuit variants and an extrapolation rule. PEC requires a decomposition into implementable noisy operations with their sampling weights. Symmetry-based methods need verifiable constraints, and logical post-selection needs a decoding-confidence criterion. The Calibration Gadget provides characterized measurement and circuit noise where required, while the Decoder Station supplies the decoding information relevant to logical mitigation. Estimator construction must also determine the sampling budget and expected overhead before the additional circuits are dispatched.

The mitigated-execution loop collects the measurements needed by the selected estimator. The Logical-level Controller schedules the circuit variants prepared by the Logical Compiler and passes the corresponding physical operations to the Physical Controller. The device executes these variants according to the selected distribution of noise strengths or quasiprobability samples. Raw measurement records and, where applicable, syndrome histories are retained together with the circuit version, calibration model, sampling weights and execution settings. Physical readout mitigation processes the measurement outcomes using the applicable readout model. For encoded computations, the Decoder Station interprets syndrome records and produces logical outcomes and the available decoding diagnostics. Logical Error Mitigation then combines the decoded data through extrapolation, signed weighting or conditional selection.

The timing of a rejection determines whether post-selection can save execution time. The protocol specifies how a rejected run contributes to the estimator. For independent repeated experiments, a rejected shot can be discarded and replaced. For a long logical computation, an early abort is useful only if the architecture can stop or restart the affected task without corrupting other live logical data. Decoder confidence may also become available only after later syndrome measurements have been processed. Retrospective post-selection acts on completed records. A runtime abort changes the schedule of subsequent operations~\cite{smith2024exclusive,zhou2025soft}. The latter requires cooperation with the Logical Compiler and the Logical-level Controller.

The validation loop determines whether mitigation has improved the result at its actual resource cost. It estimates statistical uncertainty from the weighted samples or extrapolation fit and evaluates systematic uncertainty from the noise model, finite extrapolation order, imperfect noise amplification or selection rule. The reported result must retain these contributions separately where possible. Repeating a biased estimator with more shots reduces its statistical uncertainty but does not remove model mismatch. Likewise, a logical estimator can display lower variance after selecting apparently reliable shots while remaining biased by undetected logical failures.

Measurement variance alone cannot certify the estimate. Whenever possible, validation should draw on independent data from circuits with known ideal outputs, comparisons between mitigation methods and tests of the assumed noise scaling or logical channel.

Calibration updates can invalidate a previously constructed PEC decomposition or ZNE noise-scaling model, while decoder updates can change the interpretation of logical confidence. Circuit versions, noise-model versions and decoder versions must consequently remain associated with every batch of mitigation data. Updated estimators should take effect at defined task boundaries, consistently with the update policy of the Calibration Gadget (Sec.~\ref{subsec:calibration-loops}).

The estimator determines which data to collect. Execution reveals the statistical cost, and validation indicates whether to revise the estimator or the noise model. The two mitigation blocks of Fig.~\ref{fig:roadmap} are thus closely connected to calibration, compilation and decoding. Physical Error Mitigation uses physical measurement records and Logical Error Mitigation uses interpreted logical outcomes. Depending on the estimator, they may also require readout characterization or a validated model of residual logical noise, respectively. Combining the outputs requires evaluating the estimator end to end. The analysis must account for correlations between stages and avoid counting any correction twice.

\subsection{Status and open problems}
\label{subsec:mitigation-status}

Error mitigation is established as a method for improving selected expectation-value estimates on noisy physical processors, while its use as a systematic function of fault-tolerant execution remains at an earlier stage. Readout mitigation, ZNE and PEC have hardware demonstrations~\cite{cai2023review,vandenberg2023pec}. ZNE has been demonstrated on circuits using 127 physical qubits~\cite{kim2023utility}. The combination with error correction is supported by analytical results, numerical resource studies and increasingly direct experiments on small logical codes~\cite{piveteau2021encoded,smith2024exclusive,zhang2026logical}. More recent work on decoder soft information and spacetime noise inversion offers promising routes toward reducing logical mitigation costs~\cite{xie2026noiseagnostic,zhou2025soft,fischer2026spacetime}. For long fault-tolerant computations, it remains open how to certify the accuracy of mitigated observables within a fixed resource budget. Several problems stand in the way.

\begin{enumerate}

\item \emph{Scalability and total cost.}
Reducing estimator bias can require extra samples, quantum resources or classical computation. At a specified accuracy, the total cost of QEM includes sampling overhead, the effect of rejection probability and the cost of learning the noise model. These costs determine whether mitigation is cheaper than increasing code distance or improving physical calibration.

\item \emph{Logical noise characterization.}
Syndrome statistics and decoder priors do not uniquely specify an arbitrary logical channel. Logical mitigation requires identifiable parameters for the intended operation and observable, together with uncertainty estimates for unresolved correlations and model assumptions. Methods using decoder soft information are promising but depend on calibrated probabilities and accurate treatment of decoding ambiguity.

\item \emph{Noise scaling and model mismatch.}
ZNE requires controlled, interpretable noise amplification, while PEC requires an accurate inverse representation of the effective noise. Coherent errors, leakage, crosstalk, non-Markovian effects and drift can violate the models used to construct either estimator. These effects must be assessed under the same execution schedule as the target computation.

\item \emph{Compatibility with live logical execution.}
Logical mitigation must coexist with syndrome extraction, real-time decoding, Pauli-frame tracking and protected logical data. Circuit modifications must preserve the intended encoded computation, and runtime abort decisions must be made without disrupting unrelated protected tasks. Methods that require extra code blocks or multiple state copies also need explicit scheduling and resource allocation.

\item \emph{Task dependence.}
Most experimental demonstrations target expectation values or selected logical observables. Estimating an observable, reconstructing an output distribution, producing a high-quality output state and obtaining a correct answer in one execution are different objectives. Mitigation methods effective for one objective need not solve the others.

\item \emph{Certification and architecture-level optimization.}
Each mitigated estimate should include statistical uncertainty, estimated systematic bias, model provenance and a full account of resource use. Jointly optimizing code distance, logical operation fidelity, sampling strategy and execution time helps identify when accumulated logical noise makes statistical correction impractical.

\end{enumerate}

Physical mitigation addresses imperfect measurements and operations. Logical mitigation can improve an estimate when residual errors in the encoded computation still exceed the application's tolerance. If the unmitigated estimate meets the same accuracy target within budget, mitigation is optional. Reusing these methods across workloads requires reliable noise characterization and coordination with compilation, decoding and execution.

\addtocontents{toc}{\protect\SIrightcolumn}
\section{Workload-level criteria for architectural evolution}\label{sec:budgets}

A processor that can run a short circuit between calibrations may still need online updates for a longer one. To decide whether a mechanism can be removed, we hold the workload and its accuracy targets fixed. The revised schedule must meet those targets and the deadlines at commit points with the available qubits, classical processing capacity and execution time (Fig.~3b of the main text).

\subsection{Logical reliability and failure budgets}

For a finite workload, let $M_i$ be the event that decision $i$ is required and misses its deadline. Assign each decision a tolerance $\varepsilon_i$ and require $\Pr(M_i)\leq\varepsilon_i$. Let $M=\bigcup_i M_i$ be the event of any missed deadline, and let $G$ be the event of a wrong or discarded workload result. If $p_{\mathrm L}$ bounds $\Pr(G\cap M^{\mathrm c})$ and the validated bounds sum to at most the workload's failure budget $\delta$, the union bound gives
\begin{equation}
\Pr(G\cup M)\leq p_{\mathrm L}+\sum_i\varepsilon_i\leq\delta .
\label{eq:failure}
\end{equation}
This budget bounds failure or lateness without assuming independent errors. The $p_{\mathrm L}$ term includes wrong logical outcomes caused by on-time feedback. For a fixed allocation to logical errors, a longer sequence of decisions must share the same remaining budget for missed deadlines.

For a workload that estimates an observable, Eq.~\eqref{eq:mitigation-mse} gives the additional accuracy test. The bias and variance of the estimate must meet the application's targets at the number of shots the schedule allows.

\subsection{Throughput and decision deadlines}\label{subsec:si-deadlines}

To apply the workload criteria in the main text, we track when each decision is required, when the controller can act on it and how often it may arrive late.

A decoder can keep pace with repeated rounds of QEC while a single late decision stalls an adaptive operation~\cite{skoric2023parallel,battistel2023real}. Conversely, a short response to an isolated request gives no bound on the queue that builds up when several blocks share a decoder.

Let $\lambda$ be the sustained rate of syndrome work generated by the workload and $\mu_{\mathrm{dec}}$ the service capacity of the complete decoding path in the same units. Avoiding sustained backlog growth requires $\lambda\leq\mu_{\mathrm{dec}}$. Buffers and scheduling must also accommodate bursts.

To specify a deadline for each possible adaptive decision $i$, let $I_i$ denote that the program requires the decision. When it does, let $s_i$ be the declared timing origin, such as the start of a specified readout, and $a_i$ the first time the dependent action can begin with a decoded result. A deadline interval $D_i$ and the same tolerance $\varepsilon_i$ applied whenever the decision is required give the target
\begin{equation}
L_i=a_i-s_i, \qquad \Pr(L_i>D_i\mid I_i)\leq\varepsilon_i .
\label{eq:deadline}
\end{equation}
A required result that never arrives has infinite latency. The elapsed time includes any remaining acquisition, routing, queueing, decoding, and control delays on the critical path.

With $s_i$ at the start of the triggering measurement's final readout, $L_i$ is the end-to-end latency in Eq.~\eqref{eq:e2e-latency}. Multiplying the conditional probability in Eq.~\eqref{eq:deadline} by $\Pr(I_i)$ gives $\Pr(M_i)\leq\varepsilon_i$ for each decision that can occur.

\subsection{Resource requirements and architectural simplification}\label{subsec:si-resources}

The upper panel of Fig.~3a in the main text illustrates how code distance affects resource use for a surface-code workload of $V=10^4$ logical qubit-steps, each lasting $d$ rounds. We allocate $\delta_{\mathrm{log}}=1\%$ to logical errors alone. For physical error rate $p$ below threshold $p_{\mathrm{th}}$, we use the phenomenological logical error probability per qubit-step~\cite{beverland2022assessing}
\begin{equation}
P(d)=0.03\,(p/p_{\mathrm{th}})^{(d+1)/2}.
\label{eq:distance-model}
\end{equation}
We choose the smallest odd distance $d\geq 3$ that meets the logical error budget $V P(d)\leq\delta_{\mathrm{log}}$ at the nominal error rate. We then hold that distance fixed when evaluating the effect of drift. The amplification factor therefore changes only when the selected distance changes.

Each patch uses approximately $2d^2$ physical qubits. At fixed threshold and prefactor, a uniform $10\%$ increase in $p$ multiplies $P(d)$ by $1.1^{(d+1)/2}$ (Sec.~\ref{sec:calibration}). A smaller code reduces both the qubit count and this amplification factor, but may consume more of the error budget at the nominal rate. Calibration between runs suffices only if the control settings and decoder model remain accurate enough throughout the computation.

The lower panel holds the distance at $d=9$. For independent, characterized weak logical Pauli noise and ideal Pauli corrections, the expected number of faults is $V P(9)$. The variance bound for probabilistic error cancellation in Eq.~\eqref{eq:pec-overhead} then scales as $\Gamma_{\mathrm{PEC}}\simeq\exp[4V P(9)]$. Where $V P(9)>\delta_{\mathrm{log}}$ and this factor stays within the illustrative $10^3$ sampling budget, error cancellation is a candidate for observable estimation. If the unmitigated estimate already meets the bias and variance targets within budget, the extra circuit variants and sampling can be dropped.

Even within Stage~1, a change that saves quantum resources can tighten a classical deadline. When the code and decoder permit fewer syndrome rounds per operation at the required accuracy~\cite{zhou2025low}, the controller collects fewer records but may have less time to overlap decoding with quantum operations. The three schedules below show how the resulting bottleneck depends on the hardware.

\section*{Common workload and timing conventions}
\ifdefined\SIincluded
  \addcontentsline{toc}{section}{Common workload and timing conventions}
\fi

We model two Trotter steps of a four-site transverse-field Ising chain on distance-15 rotated surface-code blocks. The two steps contain 14 non-Clifford rotations in total. The superconducting implementation uses lattice surgery. The two atomic implementations use transversal gates and teleportation~\cite{cain2024correlated,zhou2025low}.

All three models assume that decoding returns the correct outcome. The reference superconducting model supplies magic states on demand. The atomic models schedule the carrier blocks explicitly. Each platform section specifies the timing endpoints and identifies the quantities averaged over runs or taken from a representative trace. The schedules quantify delays and resource use. Evaluating Eq.~\eqref{eq:failure} also requires logical error rates and the tails of the latency distributions.

Sections~\ref{sec:example}, \ref{sec:na-transversal} and~\ref{sec:qccd-transversal} give the schedules behind Fig.~4 and Table~1 of the main text. The superconducting reaction interval runs from the end of a merge to the start of the correction measurement. In the two teleportation schedules, the controller must also wait for checks on the new carrier. These waiting times span different parts of the feedback path and cannot rank decoder speeds.

\section{Superconducting circuits: lattice surgery and feedback}\label{sec:example}

To evaluate how the complete decoding stack governs conditional feedback in Stage~1, we model the Decoder Station of Fig.~\ref{fig:decoder} as a discrete-event pseudo-decoding system (Fig.~\ref{fig:example-system}). The simulator routes syndrome packets and decoding tasks among modules, representing inference by service times and latencies drawn from measurements, simulations, or explicit assumptions. A conditional quantum operation begins only after its decoded input reaches the controller. This abstraction isolates throughput and latency---two of the four requirements in Sec.~\ref{subsec:decoder-problem}---while circuit-level studies assess logical accuracy.

A decoder can keep up with the syndrome stream while the controller still waits for a decision. In the baseline stacks, most of this wait comes from acquiring post-merge syndrome records and decoding the final window. Removing batch window delays exposes communication latency. In the stress tests, input-router congestion, whole-patch fusion, or contention in a shared decoder pool can each become the dominant source of delay.

\subsection{An instance of Stage 1}\label{subsec:example-route}

We specify the hardware, workload, and modules for the Stage~1 execution loop in Table~\ref{tab:example-instance}. The modeled device is a superconducting processor with the $1.1~\mu\mathrm{s}$ QEC cycle demonstrated in a below-threshold surface-code memory~\cite{acharya2025quantum}. We encode each logical qubit in a distance-$15$ rotated surface-code patch. Logical operations follow lattice surgery in Pauli-based computation (PBC), where each $\pi/8$ rotation uses the auto-corrected gadget comprising a magic patch $M$ and a correction patch $C$~\cite{litinski2019game}. For this simulation we set $J\,\delta t=h\,\delta t=\pi/8$, where $J$ is the nearest-neighbour coupling, $h$ the transverse field and $\delta t$ the simulated time per Trotter step. The resulting 14 exact $\pi/8$ rotations form four dependency layers determined by anticommutation. These layers differ from the physical gate layers in the atomic schedules below. We map the rotations onto four data patches, one routing row, four $\pi/8$ units, and four magic-state factories.

To set the decoding workload, we sample detection events from a Poisson distribution. We assume a uniform baseline fraction $q=1.35\%$ per detector and round across both check types and all distances. We derive this fraction from single-type circuit-level simulations at $d=23$ and physical error rate $p=10^{-3}$~\cite{barber2025real}. Because the fraction of weight-four bulk detectors grows with code distance, this $d=23$ anchor is slightly higher than a distance-15 bulk--boundary average. To probe high-noise overload, the bulk value $q=8.5\%$ measured on a distance-5 memory~\cite{acharya2025quantum} serves as a stress case.

\begin{figure*}[tp]
\centering
\includegraphics[width=\textwidth]{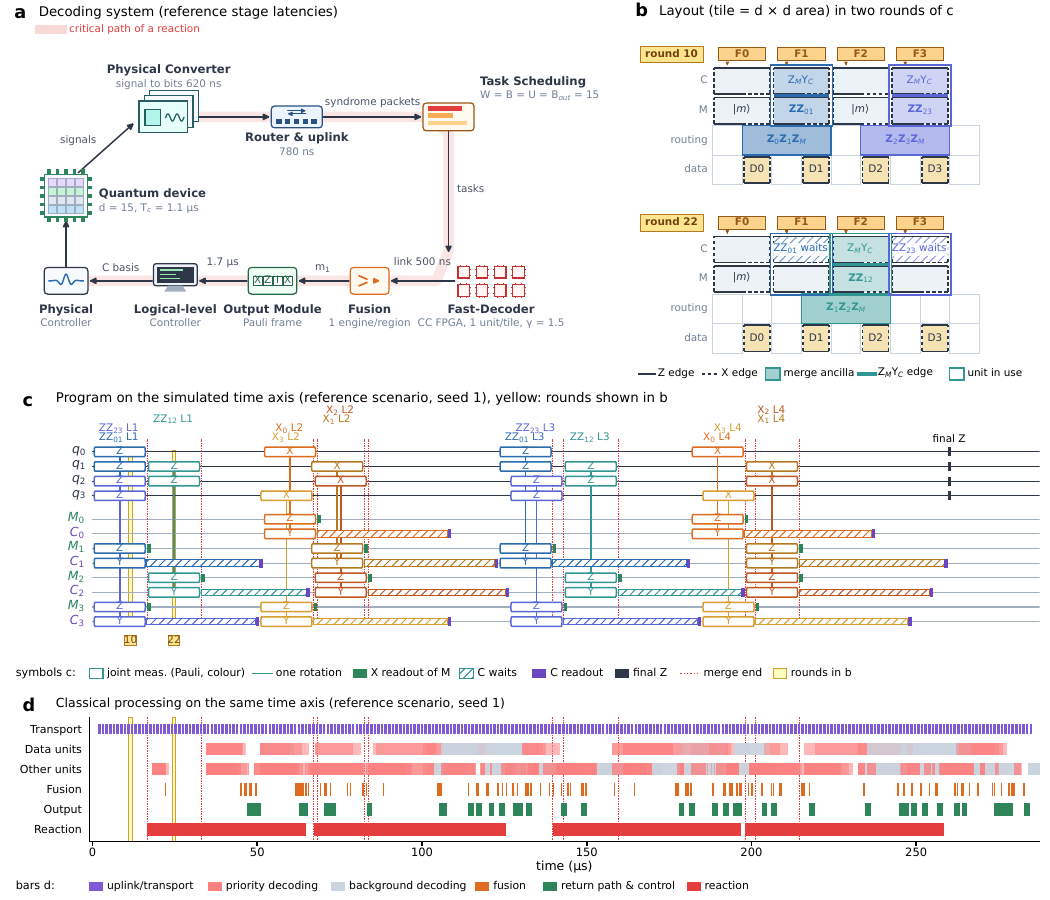}
\caption{The superconducting example system (reference scenario). (a)~One component per module of Fig.~\ref{fig:decoder}a used by the route, with the reference stage latencies. The shaded band marks the critical path of a reaction. (b)~Layout in the style of Ref.~\cite{litinski2019game} at rounds 10 and 22, which are marked by yellow bands in (c) and (d). Each tile covers a $d\times d$ area. Solid and dashed edges mark $Z$ and $X$ boundaries, respectively. Data patches D0--D3 alternate with routing sites below the routing row. Each unit $u$ above it holds $M_u$ and $C_u$ as elongated patches and receives states from a schematic factory $F_u$. Shading marks the lattice-surgery ancilla for a merge. Its label gives the measured Pauli product. The thick line between $M$ and $C$ marks the simultaneous measurement of $Z_M\otimes Y_C$. An $M$ patch shows the rotation in progress, a ready magic state $|m\rangle$ or the $X$ measurement. A $C$ patch shows $Z_MY_C$ during the merge, the wait (hatched) or the $X$ or $Z$ measurement. An outline marks a unit in use from the start of its merge to the readout of $C$. Units are those assigned by the tile-routing check. The legends below (c) and (d) give the meaning of every symbol and bar. (c)~The program in PBC form on the simulated time axis (reference scenario, seed~1). Rows $q_0$--$q_3$ are the logical data qubits, and rows $M_u$ and $C_u$ are the magic and correction patches of unit $u$ in (b). Every patch is a distance-$d$ surface-code patch with its own syndrome qubits and decoding units. Each $\pi/8$ rotation (label and dependency layer L) is a $d$-round joint measurement, drawn as linked boxes whose letters give the Pauli operator measured on each patch, so that $Y$ in a $C$ row is the Pauli $Y$ of $Z_M\otimes Y_C$. It is followed by the $X$ measurement of $M$ (green), the wait of $C$ (hatched, the reaction time) and the $X$ or $Z$ measurement of $C$ (purple). The layer of a rotation is one more than the highest layer among the earlier rotations whose Pauli operators anticommute with it. Rotations of one layer start at different times because patches, routing tiles and units become free at different times. Red dotted lines mark the end of each merge and continue into (d). (d)~Classical processing on the same axis, with uplink transport, the units of data patches and of the other patches, fusion and output stages grouped into rows. Red and grey denote decoding tasks marked as priority and background, respectively, when they start, and the bottom row shows each reaction interval. Transport, fusion and output tasks shorter than a fraction of a microsecond are drawn wider than their duration so that they remain visible. The instance is summarised in Table~\ref{tab:example-instance}.}
\label{fig:example-system}
\end{figure*}

We assign hardware and algorithms to each active module of Fig.~\ref{fig:decoder}a (Fig.~\ref{fig:example-system}a). Our primary \emph{reference scenario} models an integrated superconducting control stack using the $3.1~\mu\mathrm{s}$ aggregate communication-and-control budget of Ref.~\cite{caune2026demonstrating}. We divide this $3.100~\mu\mathrm{s}$ communication-and-control budget into $0.62~\mu\mathrm{s}$ for signal delay, classification and serialization, $0.78~\mu\mathrm{s}$ derived uplink (from the $1.4~\mu\mathrm{s}$ readout-to-decoder path), and $1.70~\mu\mathrm{s}$ assigned to return and control (D/A). Each inter-decoder hop adds an assumed $0.50~\mu\mathrm{s}$ ($3.600~\mu\mathrm{s}$ with one hop).

After a merge, the reference decoder uses $B_{\mathrm{out}}=15$ context rounds on continuing data and correction tiles. These rounds can overlap a subsequent commuting merge. Magic and routing tiles supply records only up to the merge end. We hold this wait at 15 rounds across the distance sweep and assume superlinear batch scaling $(L/d)^{1.5}$ with window length $L$ ($\gamma=1.5$, A). Task Scheduling uses sliding windows with a commit span $W$ and a forward buffer $B$. At entry to a merge, a tile carries over up to $U$ trailing rounds. The new task can reprocess rounds assigned to an earlier window once that window finishes. By default $W=B=d$ and $U=B$.

\begingroup
\brokenpenalty=10000 %
Each tile has a dedicated Fast-Decoder running Collision Clustering (CC). We assume that published $d$-round batch FPGA per-round averages apply to sliding windows ($\tau=250, 370, 550, 810,$ and $1180~\mathrm{ns}$/round at $d=15, 17, 19, 21,$ and $23$~\cite{barber2025real}, with $W=B=d$). We separate an assumed $60~\mathrm{ns}$/round event-independent floor from an event-proportional remainder ($\phi=1-60/\tau$, with $\tau$ in ns per round). For each $L$-round tile window, including overlapping windows, we draw a separate Poisson event count $n$ with mean $q(d^2-1)L$ and assign a service time of $\tau L[(1-\phi)+\phi(n/\lambda_{\mathrm{ref}})](L/d)^{\gamma-1}$, where $\lambda_{\mathrm{ref}}=q_{\mathrm{ref}}(d^2-1)L$ ($q_{\mathrm{ref}}=1.35\%$). We multiply each service time by an assumed unit-mean lognormal jitter factor with log-scale standard deviation $\sigma=0.1$, giving a service-time coefficient of variation of $0.13$ for a regular $L=30$ window at $d=15$ and $q=q_{\mathrm{ref}}$. For comparison, task-level coefficients range from $0.11$ to $0.21$ in DECONET~\cite{liyanage2025network}, and the workstation latency in Ref.~\cite{acharya2025quantum} has a coefficient of $0.27$.
\par\endgroup

For each window with $N_{\mathrm{part}}>1$ parts, a per-region fusion engine combines the parts after they finish. Let $L_{\mathrm{seam}}$ be the longest overlap of a part with the region, excluding hand-over and post-merge context. Parallel binary-tree fusion takes $\lceil\log_2 N_{\mathrm{part}}\rceil(1/d)\,\tau L_{\mathrm{seam}}\,\bar{L}$ times a lognormal factor with the same $\sigma=0.1$, with mean noise factor $\bar{L}=(1-\phi)+\phi(q\,r_{\mathrm{pre}}/q_{\mathrm{ref}})$, where $r_{\mathrm{pre}}$ is the pre-decoder residual factor ($r_{\mathrm{pre}}=1$ when the Pre-decoder is off). The Output Module tracks the Pauli frame, and the Pre-decoder is off by default.

We compare the reference configuration with an optimistic \emph{low-latency scenario}. For communication and control we combine stage delays from separate prototypes, including $54~\mathrm{ns}$ FPGA discrimination~\cite{vora2024ml}, RFSoC aggregation, uplink, distribution and return stages of $49$, $157$, $25$ and $164~\mathrm{ns}$~\cite{liu2026scalable}, and $88~\mathrm{ns}$ from backplane-trigger propagation through DAC output~\cite{yang2026real}. The budget totals $0.537~\mu\mathrm{s}$ without or $0.694~\mu\mathrm{s}$ with the assumed $0.157~\mu\mathrm{s}$ inter-unit link (versus $3.100$ and $3.600~\mu\mathrm{s}$ in the reference). The low-latency scenario also requires no post-merge context ($B_{\mathrm{out}}=0$) and adopts linear batch scaling ($\gamma=1.0$). Both scenarios keep $q=1.35\%$ and on-demand magic-state factories to isolate decoding and feedback dynamics.

Each rotation reaches a commit point when the controller must select the measurement basis of its correction patch. Let $P$ be the Pauli product generating the rotation, either $Z_iZ_{i+1}$ or $X_i$. The gadget measures $P\otimes Z_M$ and $Z_M\otimes Y_C$ jointly for $d$ rounds. In the next round it measures $M$ in the $X$ basis. It then measures $C$ in the $X$ or $Z$ basis selected by the frame-adjusted decoded outcome $m_1$ of $P\otimes Z_M$ (Fig.~\ref{fig:example-loop}a). This choice cannot be absorbed into the Pauli frame, so it is a commit point in the sense of Sec.~\ref{subsec:decoder-processing}, and requires the complete frames of all earlier rotations that anticommute with the current one.

\begin{table}[!htbp]
\centering
\caption{Instance of Stage~1 used in the superconducting example. Sources are measured (M), simulated (S), derived (D) or assumed (A). Entries list the primary reference scenario first, followed by the low-latency contrast where they differ.}
\label{tab:example-instance}
\footnotesize
\setlength{\tabcolsep}{3pt}
\renewcommand{\arraystretch}{1.15}
\begin{tabular}{@{}>{\raggedright\arraybackslash}p{0.20\columnwidth}>{\raggedright\arraybackslash}p{0.35\columnwidth}>{\raggedright\arraybackslash}p{0.25\columnwidth}>{\raggedright\arraybackslash}p{0.11\columnwidth}@{}}
\hline
Module & Choice & Key value & Src \\
\hline
Device, code & Superconducting, rotated surface code & $T_c=1.1~\mu\mathrm{s}$, $d=15$ & M/A \\
Event rate (noise) & Circuit-level, $p=10^{-3}$, Poisson event counts & $q=1.35\%$ & S/A \\
Logical Compiler & PBC, four-site transverse-field Ising model, two Trotter steps & 14 $\pi/8$ rotations, 4 layers & -- \\
Logical-level Controller & Auto-corrected $\pi/8$, dependency-driven start & Post-merge context $B_{\mathrm{out}}=15$ (low-latency: $0$) & A \\
Layout & 4 data patches, one routing row, 4 units of $M$ and $C$, 4 factories & 9 tiles per $ZZ$ merge, 7 per $X$ merge & A \\
Comm.\ \& control & Integrated path~\cite{caune2026demonstrating} (low-latency: RFSoC~\cite{vora2024ml,liu2026scalable,yang2026real}) & $3.10~\mu\mathrm{s}$ ($+0.50~\mu\mathrm{s}$ decoder link; low-lat.: $0.54+0.16~\mu\mathrm{s}$) & M/D/A \\
Pre-decoder & Off (neural local decoding unit as variant) & $4.51~\mu\mathrm{s}$ ($3T_c + 1.21~\mu\mathrm{s}$) & M/S/A \\
Task Scheduling & Sliding windows with trailing-round hand-over & $W=B=U=15$ & A \\
Fast-Decoder & Collision Clustering on an FPGA, one unit per tile & $250~\mathrm{ns}$/round anchor, $\gamma=1.5$ (low-latency: $\gamma=1.0$) & M/A \\
Fusion & One binary-tree engine per multi-tile region & One boundary layer ($1/d$) per interface & A \\
Output Module & Pauli frame, commit at the basis of $C$ & -- & -- \\
\hline
\end{tabular}
\end{table}

We measure reaction time $T_{\mathrm{reaction}}$ from the end of the merge to the start of the $C$ measurement and count any wait for the next round boundary as cycle alignment. The controller acts on the later of the arrival of $m_1$ and the last required predecessor frame, adds the control delay and selects the next eligible boundary. $T_{\mathrm{e2e}}$ in Eq.~\eqref{eq:e2e-latency} starts at the beginning of the final merge readout, so $T_{\mathrm{e2e}}=T_{\mathrm{readout}}+T_{\mathrm{reaction}}$. Acquiring post-merge context can overlap earlier decoding and frame delivery.

The gadget and workload fix the two-dimensional layout of Fig.~\ref{fig:example-system}b, whose tile counts directly govern decoding work. In the bottom row, the four data patches alternate with routing sites so each data patch exposes a $Z$ edge to the routing row and an $X$ edge to a neighbouring site. Consequently, every Pauli product in this program---neighbouring $ZZ$ or single-qubit $X$---is measured in one step without patch rotation. Above the routing row, each $\pi/8$ unit arranges $M$ and $C$ as two elongated patches adapted from Fig.~17c of Ref.~\cite{litinski2019game}. In the timing model we measure $Z_M\otimes Y_C$ across their shared boundary without charging a separate ancilla tile or extra surgery step. For boundary-access and twist-based realizations see Refs.~\cite{litinski2018lattice,chamberland2022circuit}. The timing model does not verify the stabilizer-level fault distance of this layout.

A $ZZ$ merge uses three routing tiles (9 tiles in total) and an $X$ merge uses two (7 in total), while the routing row accommodates up to three concurrent merges. Across 120 simulated schedules (20 seeds for each of six decoder, link, and commit settings across both scenarios), a separate routing check with freely assignable units embeds every merge on connected, disjoint tiles.

The controller schedules independent work while a decision is pending, as in the dynamic schedule of Sec.~\ref{subsec:execution-loop}. In PBC, Clifford operations commute into the final measurements and Pauli updates remain in the classical frame. Idle patches, $X$ readouts of $M$, and independent merges therefore proceed concurrently while a correction patch waits (Figs.~\ref{fig:example-system}c and d). Each rotation still waits until the correction patches of its anticommuting predecessors finish measurement, a conservative ordering that Clifford-frame tracking could relax.

The idealized zero-latency, zero-context baseline takes $106.7~\mu\mathrm{s}$ (removing both classical delays and the $B_{\mathrm{out}}=15$ context wait). Relative to this baseline, the reference runtime increases by a factor of $2.69\times$ ($287.2~\mu\mathrm{s}$) with the Collision Clustering FPGA decoder and $2.03\times$ ($217.1~\mu\mathrm{s}$) with a projected ASIC. Under the same reference settings, the streaming Micro Blossom model lowers the slowdown to $1.81\times$ ($193.2~\mu\mathrm{s}$), whereas a 64-worker PyMatching software pool raises it to $5.19\times$ ($553.6~\mu\mathrm{s}$). In the low-latency contrast, these slowdowns drop to $1.46\times$ ($155.9~\mu\mathrm{s}$) for the FPGA, $1.16\times$ for the projected ASIC, $1.08\times$ for streaming, and $2.42\times$ for the software pool. Only reaction waits on the critical path add directly to program duration. Independent work overlaps the remaining waits.

\subsection{Where the reaction time goes}\label{subsec:example-attribution}

Batch windowing and post-merge context dominate the reaction time of the reference FPGA stack (Fig.~\ref{fig:example-loop}b). Measured from the end of the merge across 20 seeds of 14 rotations each, the reference mean reaction time for batch Collision Clustering is $39.58\pm0.30~\mu\mathrm{s}$ (approximate 95\% interval, $1.96$ times the standard error of the 20 seed means on either side). Batch decoding on the critical path contributes $19.1~\mu\mathrm{s}$ (48\%), while the mean critical-path wait for the 15 post-merge context rounds contributes $15.3~\mu\mathrm{s}$ (38.7\%). Part of the $16.5~\mu\mathrm{s}$ context span overlaps with work on earlier windows. The remaining delay splits across classification, uplink transport, and feedback ($3.1~\mu\mathrm{s}$, 8\%), boundary fusion ($0.9~\mu\mathrm{s}$, 2.3\%), the decoder link ($0.6~\mu\mathrm{s}$, 1.4\%), and cycle alignment ($0.5~\mu\mathrm{s}$, 1.4\%).

The final window can include records acquired before, during, and after the merge. Each batch task waits for its own records. Patches entering the merge can also bring trailing rounds from earlier regions. In the representative $37.4~\mu\mathrm{s}$ reaction of Fig.~\ref{fig:example-loop}c, data patch D2 finishes last. Its window contains 15 merge rounds and 15 context rounds. D1 also processes three earlier rounds but finishes sooner. Eliminating this hand-over ($U=0$) trims the reference mean from $39.6$ to $33.2~\mu\mathrm{s}$ (and the low-latency mean from $9.04$ to $6.68~\mu\mathrm{s}$), at the cost of a shorter temporal buffer adjacent to the merge.

In the low-latency contrast (RFSoC links, $B_{\mathrm{out}}=0$, $\gamma=1.0$), the same FPGA decoder reacts in $9.04\pm0.09~\mu\mathrm{s}$ (about eight cycles). Batch decoding still accounts for the largest share ($7.0~\mu\mathrm{s}$, 77\%), followed by fusion ($0.9~\mu\mathrm{s}$), links and control ($0.7~\mu\mathrm{s}$), and cycle alignment ($0.5~\mu\mathrm{s}$). The delay from a long final window arises from batch processing and can therefore persist across hardware implementations.

To isolate the delays that remain when we remove batch windowing and separate inter-patch fusion, we model a hypothetical multi-patch streaming decoder. Micro Blossom reports a mean single-patch decoding latency of $0.8~\mu\mathrm{s}$ from final-round receipt to the result at $d=13$~\cite{wu2025micro}. This includes CPU--FPGA transfers and excludes external controller I/O. At $d=15$ we assume an independent stream per active region, no separate fusion and a service time of $61.5~\mathrm{ns}$ per round times $q/q_{\mathrm{ref}}$, independent of region area. Each window adds a lognormal completion delay with mean $0.8~\mu\mathrm{s}$ and log-scale standard deviation $0.2$ (A). In hardware, Ref.~\cite{wu2025micro} reaches $43~\mathrm{MHz}$ at $d=15$ against an estimated $68~\mathrm{MHz}$ target for sub-microsecond single-patch decoding.

Under these assumptions, the reference mean reaction time falls to $20.91\pm0.01~\mu\mathrm{s}$ (Fig.~\ref{fig:example-loop}b). The 15 post-merge context rounds account for $16.5~\mu\mathrm{s}$ (79\%) and communication and control take $3.1~\mu\mathrm{s}$, leaving only $0.9~\mu\mathrm{s}$ for decoding and $0.5~\mu\mathrm{s}$ for cycle alignment. In the low-latency scenario with no post-merge context, the mean falls to $2.16\pm0.02~\mu\mathrm{s}$ (about two cycles), set jointly by links, post-final-round latency, and cycle alignment.

Exposed link latency then adds almost one for one to reaction time (Fig.~\ref{fig:example-levers}a). We assume sufficient link capacity, split the measured $2.92~\mu\mathrm{s}$ FPGA--GPU round trip equally and budget $10~\mu\mathrm{s}$ each way for the workstation using its inbound timing as a guide (D/A). Sweeping across RFSoC, integrated~\cite{caune2026demonstrating}, FPGA--GPU~\cite{caldwell2026introducing}, budgeted~\cite{khalid2025impacts}, and workstation~\cite{acharya2025quantum} links raises Micro Blossom's reference reaction time from $18.7$ to $20.9$, $20.9$, $25.3$, and $38.3~\mu\mathrm{s}$, and its low-latency contrast from $2.16$ to $4.40$, $4.41$, $8.80$, and $21.8~\mu\mathrm{s}$.

By contrast, a 64-worker PyMatching CPU pool remains decoding-dominated. We extrapolate from its $0.62~\mu\mathrm{s}$/round single-core $d=17$ anchor~\cite{higgott2025sparse} via $d^2$ work scaling and discrete-event queueing. The pool reacts in $78.7~\mu\mathrm{s}$ ($98.2~\mu\mathrm{s}$ on workstation links) in the reference and $23.4~\mu\mathrm{s}$ ($48.5~\mu\mathrm{s}$ on workstation links) in the low-latency contrast. Faster links help most when communication lies on the critical path.

\begin{figure*}[tp]
\centering
\includegraphics[width=\textwidth]{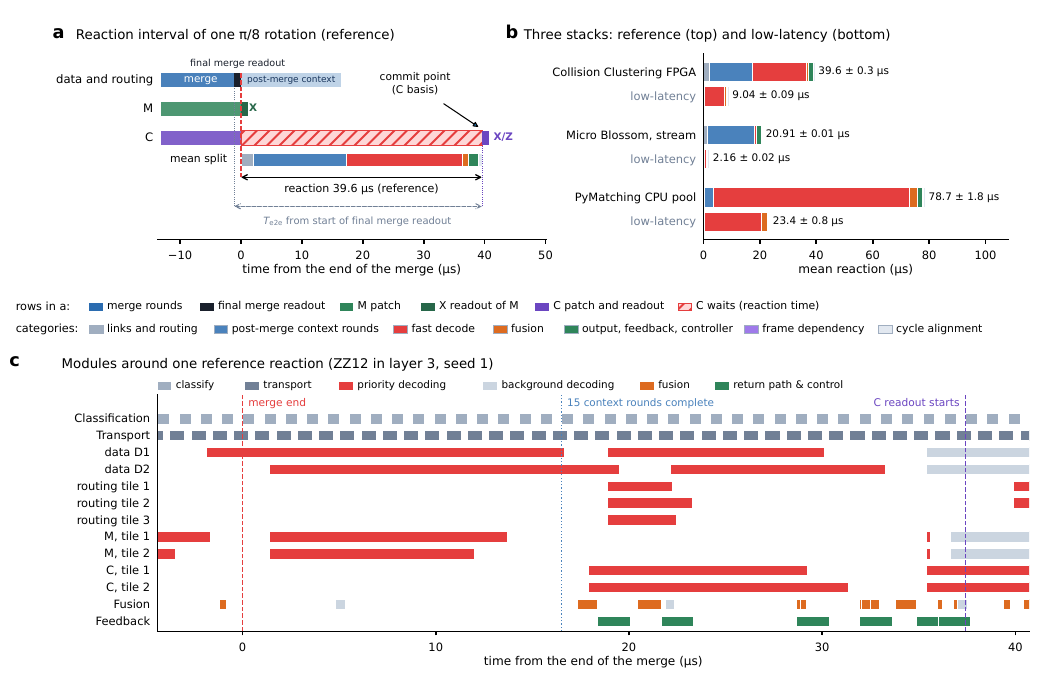}
\caption{Closing the execution loop at a commit point. (a)~Schematic of an auto-corrected $\pi/8$ rotation at the mean reference reaction time. Rows show the last merge rounds (final readout in dark shading, drawn as one round for visibility), the post-merge context rounds on continuing patches, the $X$ measurement of $M$, and the wait (hatched) and measurement of $C$. The bar below is the mean reference split, coloured by the categories of the legend, where cycle alignment is the wait for the next round boundary. The reaction time starts at the end of the merge (and thus encompasses the post-merge context wait), whereas $T_{\mathrm{e2e}}$ of Eq.~\eqref{eq:e2e-latency} starts at the beginning of the final merge readout. Both end when the $C$ measurement starts. (b)~Mean reaction time and its attribution for three stacks at $d=15$ in the reference scenario (integrated links~\cite{caune2026demonstrating}, $B_{\mathrm{out}}=15$ post-merge context rounds, $\gamma=1.5$; top) and the low-latency contrast (RFSoC links, $B_{\mathrm{out}}=0$, $\gamma=1.0$; bottom) (20 seeds, 14 rotations each, approximate 95\% confidence intervals of the seed means). Links and routing correspond to $T_{\mathrm{classify}}$, $T_{\mathrm{agg}}$ and $T_{\mathrm{route}}$, fast decode and fusion to $T_{\mathrm{dec}}$, and output, feedback, controller and cycle alignment to $T_{\mathrm{feedback}}$, while post-merge context and frame dependency account for $T_{\mathrm{wait}}$. The reported critical paths have zero queueing delay. Frame dependency measures any further wait for earlier frames. Categories are totals, not event order. Micro Blossom and PyMatching timings are extrapolated to $d=15$ from $d=13$ and $d=17$. (c)~Decoder Station modules around one reaction of the reference run ($Z_1Z_2$ in layer~3, seed~1) whose reaction time ($37.4~\mu\mathrm{s}$) lies near the mean. Unit rows name the tile decoded by each unit, and $M$ and $C$ have two tiles each. Dashed lines mark the end of the merge (red) and the start of the readout of $C$ (purple), and D2 finishes last after processing the merge and its post-merge context. Red tasks carry the scheduler’s priority flag at launch.}
\label{fig:example-loop}
\end{figure*}

\subsection{Throughput is necessary but not sufficient}\label{subsec:example-throughput}

We define the nominal load $\rho$ as the steady decoding work per unit time on the busiest decoder resource divided by its capacity. We count only regular idle-tile windows, excluding fusion and task dependencies. For this input, $\rho<1$ leaves spare capacity on that resource. A strict throughput margin for the full workload ($T^{\mathrm{dec}}_{\mathrm{inv}}<T_{c}$) also depends on boundary processing, bursts and scheduling dependencies. Hence $\rho\le 1$ alone cannot establish the full-workload condition $T^{\mathrm{dec}}_{\mathrm{inv}}\le T_{c}$ of Sec.~\ref{subsec:decoder-problem}.

In the reference scenario ($\gamma=1.5$), the Collision Clustering FPGA nears saturation at $d=17$ ($\rho=0.95$, reaction $52.2~\mu\mathrm{s}$) and exceeds nominal capacity at $d=19$ ($\rho=1.41$, $189.9~\mu\mathrm{s}$). At $d=21$ ($\rho=2.08$), all 20 seeds time out. Each run is capped at 30 times the schedule duration with zero classical delay, here $3{,}990$ cycles ($4.389~\mathrm{ms}$) (Fig.~\ref{fig:example-levers}b). At $d=15$ the cap is $2{,}910$ cycles. Increasing the detection fraction takes the FPGA above nominal capacity at $q=2.7\%$ ($\rho=1.13$, $77.5~\mu\mathrm{s}$) and times out in 19 of 20 seeds at $q=4.05\%$ ($\rho=1.62$). At $q=5.4\%$, $6.75\%$, and the bulk stress point $q=8.5\%$ ($\rho=3.23$), all 20 seeds time out.

Faster decoding raises the throughput ceiling. We model a projected Collision Clustering ASIC by two-point log-log interpolation between post-layout estimates of $10~\mathrm{ns}$/round at $d=7$ and $240~\mathrm{ns}$/round at $d=23$~\cite{barber2025real}. This interpolation gives $76.6~\mathrm{ns}$/round at $d=15$. We assume a $10~\mathrm{ns}$/round event-independent floor anchored to $d=7$ ($\phi=1-10/\tau=0.87$). Under reference settings, this projected ASIC stays below nominal capacity through $q=6.75\%$ ($\rho=0.88$, $47.4~\mu\mathrm{s}$) and reaches $\rho=1.10$ ($69.4~\mu\mathrm{s}$) at $q=8.5\%$. Meanwhile, the assumed Micro Blossom streaming service model---combining the $61.5~\mathrm{ns}$/round linear-in-$q$ term with the $0.8~\mu\mathrm{s}$ fixed delay amortized over $W=15$ rounds---remains unsaturated at $\rho=0.40$ ($21.1~\mu\mathrm{s}$).

In the low-latency scenario ($\gamma=1.0$), the FPGA reaches the nominal capacity boundary $\rho=1.00$ at $d=19$ ($29.6~\mu\mathrm{s}$) and falls behind at $d=21$ or $q\approx 3.5\%$. At $q=8.5\%$, the projected ASIC ($\rho=0.78$), the union-find decoder Helios~\cite{liyanage2024fpga}, and the assumed Micro Blossom streaming model ($\rho=0.40$) all remain below nominal capacity.

Even when $\rho<1$, the time to a decision depends on the tasks that lie on its critical path. At $q=1.35\%$ in the reference scenario, the 64-worker PyMatching pool runs at $\rho=0.30$ yet reacts in $78.7~\mu\mathrm{s}$. Similarly, at $q=6.75\%$, the projected ASIC runs at $\rho=0.88$ yet reacts in $47.4~\mu\mathrm{s}$, versus $21.0~\mu\mathrm{s}$ for Micro Blossom ($\rho=0.33$). In the low-latency contrast at $q=8.5\%$, the projected ASIC operates at $\rho=0.78$ ($16.5~\mu\mathrm{s}$) versus $2.20~\mu\mathrm{s}$ for Micro Blossom ($\rho=0.40$).

A faster quantum cycle can delay a decision if the decoder cannot keep up (Fig.~\ref{fig:example-levers}d). Halving $T_c$ from $1.1$ to $0.55~\mu\mathrm{s}$ pushes the reference FPGA past nominal capacity ($\rho=1.29$) and raises its reaction time by $93\%$ to $76.5~\mu\mathrm{s}$. The same change reduces reaction time for the projected ASIC from $26.3$ to $17.8~\mu\mathrm{s}$ and for Micro Blossom from $20.9$ to $12.5~\mu\mathrm{s}$.

Even below nominal capacity, a faster cycle can shorten the program while increasing the mean wait at commit points. In the low-latency contrast, halving $T_c$ trims total FPGA program duration by $23\%$ while raising load to $\rho=0.91$ and stretching reaction time by $22\%$ to $11.05~\mu\mathrm{s}$ ($8.2$ to $20.1$ cycles). Meanwhile, both the projected ASIC ($3.69$ to $3.33~\mu\mathrm{s}$) and Micro Blossom ($2.16$ to $1.67~\mu\mathrm{s}$) speed up.

\begin{figure*}[tp]
\centering
\includegraphics[width=\textwidth]{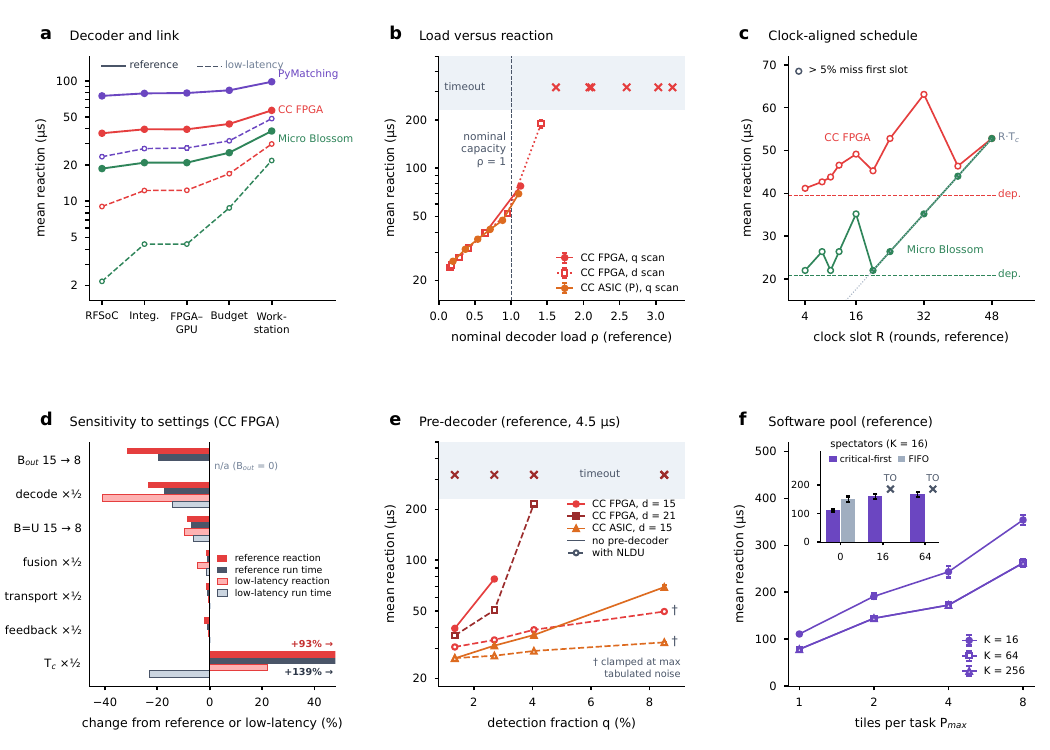}
\caption{What sets the reaction time (reference scenario primary, low-latency contrast shown in a and d). Line colours identify decoders and are not the category colours of Figs.~\ref{fig:example-system} and \ref{fig:example-loop}. Means over 20 seeds and 14 rotations each, with $d=15$, $q=1.35\%$, integrated links~\cite{caune2026demonstrating}, $B_{\mathrm{out}}=15$, and $\gamma=1.5$ unless stated. Error bars give approximate 95\% confidence intervals of the seed means and are often smaller than the symbols. (a)~Three decoding stacks across five link profiles in the reference (solid) and low-latency (dashed) scenarios. (b)~Mean reaction time against the nominal decoder load $\rho$ (reference scenario), the steady decoding work of regular idle-tile windows divided by capacity, for the $q$ and $d$ sweeps of the legend. The vertical line marks nominal capacity ($\rho=1$) for these windows alone. The load excludes fusion and task dependencies. Crosses in the shaded band mark settings with at least one timeout. (c)~Clock-aligned schedules with a slot every $R$ rounds ($R=4$ to $48$, reference scenario) against the dependency-driven schedule (dashed horizontal lines). The dotted diagonal is the slot length $R\,T_{c}$; open symbols mark slots missed by more than 5\% of decisions. (d)~Percentage change in reference reaction time (red), reference program run time (dark grey), low-latency reaction time (light red), and low-latency program run time (light grey) when halving each indicated delay or reducing $B_{\mathrm{out}}$ or $B=U$ from 15 to 8 rounds; bars extending beyond the axis carry their numerical values. Halving $T_{c}$ shortens all quantum operations while holding decoding speed fixed. (e)~The neural local decoding unit (NLDU) pre-decoder of Ref.~\cite{zhang2025latte} (dashed) against none (solid) in the reference scenario for the FPGA decoder at $d=15$ and $d=21$ and the projected ASIC at $d=15$. Daggers mark residual fractions clamped at the highest tabulated noise. (f)~PyMatching pool of shared CPU workers (reference scenario). The main panel varies the maximum number of tiles decoded together in one task, $P_{\max}$, for $K=16$, 64 and 256 workers (64 and 256 coincide). Inset: critical-first priority against first-in-first-out (FIFO) service for $K=16$ workers sharing the pool with 0, 16, or 64 idle spectator patches (offered load $\rho=1.1$--$1.2$, $2.3$--$2.4$, $5.7$--$5.9$ from run-averaged active tile count across policies; crosses mark FIFO timeouts). Under critical-first scheduling, tasks needed for pending decisions and their unfinished prerequisites take priority, with FIFO service within each class. Decoder timings combine measured (M) or projected (P, ASIC) anchors with explicit scaling rules, with Micro Blossom and PyMatching extrapolated to $d=15$.}
\label{fig:example-levers}
\end{figure*}

The largest savings depend on the source of the delay. For the reference FPGA, reducing post-merge context $B_{\mathrm{out}}$ from 15 to 8 rounds saves $31.4\%$, halving fast-decoding work saves $23.4\%$, and reducing both the buffer and the hand-over depth ($B=U$) from 15 to 8 saves $8.6\%$. Halving the time for fusion, transport, or feedback alone changes reaction time by only $1.3\%$ to $2.0\%$. In the low-latency contrast, halving fast-decoding work saves $41\%$.

A decoder with spare nominal capacity can still accumulate lag because $\rho$ omits fusion and inter-task waiting. Consider the bulk detection fraction $q=8.5\%$ with the projected ASIC, linear scaling ($\gamma=1.0$), reference links and post-merge context, and whole-patch fusion. Although $\rho=0.78$, the mean time from data arrival to decode completion for regular windows on idle tiles and stored $M$ patches climbs from $47~\mu\mathrm{s}$ in the first quarter of completed windows by arrival time to $243~\mu\mathrm{s}$ in the last quarter, pushing mean reaction time to $168.0~\mu\mathrm{s}$. Changing only the fusion rule back to a single boundary layer keeps lag near $14~\mu\mathrm{s}$ and reaction time at $40.5~\mu\mathrm{s}$. Throughput and latency therefore act as distinct constraints (Sec.~\ref{subsec:decoder-problem}), and a hardware upgrade reduces reaction time only if it shortens the critical path to the decision.

\subsection{System choices and their costs}\label{subsec:example-levers}

Design choices at every stage of the Decoder Station trade reaction time against throughput headroom or unmodeled accuracy costs. Following a decision from input to output (Figs.~\ref{fig:example-levers}e, f, and c), we compare settings at each stage. Additional settings appear in Table~\ref{tab:example-assumptions}.

Queueing at the Router can delay a decision before decoding begins. When a Router taking $30~\mathrm{ns}$ per active tile is shared with 32 idle spectator patches, it saturates and adds $84.4~\mu\mathrm{s}$ of queueing delay. This router congestion lifts the reference mean reaction time to $125.2~\mu\mathrm{s}$, and the low-latency contrast to $63.0~\mu\mathrm{s}$ ($51.5~\mu\mathrm{s}$ queueing; Table~\ref{tab:example-assumptions}).

A hierarchical local pre-decoder reduces downstream event density before global decoding~\cite{chamberland2023techniques,zhang2025latte}, but introduces its own fixed delay. For the neural local decoding unit (NLDU) of Ref.~\cite{zhang2025latte}, we model the pipeline delay as three context rounds and add $1.21~\mu\mathrm{s}$ of inference (about $4.5~\mu\mathrm{s}$ total). We assume that its simulated $d=13$ circuit-noise residual table ($8.53\%$ at $p=10^{-3}$) applies to CC and other distances. We map $q$ to $p=q/13.5$ and interpolate the residual fraction $r_{\mathrm{pre}}$ in $(\ln p,\ln r_{\mathrm{pre}})$ between $p=10^{-3}$ and $3\times10^{-3}$. At $q=8.5\%$ we use the last tabulated value, $21.91\%$. At program end, pending packets share the last available context and are released together.

For the reference FPGA, adding the NLDU cuts reaction time at $d=15, q=1.35\%$ from $39.6$ to $30.7~\mu\mathrm{s}$ and keeps $d=15$ below nominal capacity even at $q=8.5\%$ ($49.8~\mu\mathrm{s}$, $\rho=0.83$). At $q=1.35\%$, it also restores $d=21$ from timeout to $35.9~\mu\mathrm{s}$ ($\rho=0.32$; Fig.~\ref{fig:example-levers}e), though $d=21$ still times out at $q=8.5\%$.

\begin{table*}[tp]
\centering
\caption{Selected superconducting timing results complementing Fig.~\ref{fig:example-levers}. Each row lists changes from the primary reference scenario (Collision Clustering FPGA decoder, integrated $3.1~\mu\mathrm{s}$ links~\cite{caune2026demonstrating}, $d=15$, $q=1.35\%$, $W=B=U=15$, $B_{\mathrm{out}}=15$, $\gamma=1.5$, one fused boundary layer per interface); the final row gives the low-latency scenario for direct contrast. Values are means over 20 seeds and 14 rotations each (approximate 95\% intervals from seed means), and $\rho$ is the nominal decoder load.}
\label{tab:example-assumptions}
\footnotesize
\setlength{\tabcolsep}{4pt}
\renewcommand{\arraystretch}{1.2}
\begin{tabular}{>{\raggedright\arraybackslash}p{0.14\textwidth}>{\raggedright\arraybackslash}p{0.29\textwidth}>{\raggedright\arraybackslash}p{0.11\textwidth}>{\raggedright\arraybackslash}p{0.06\textwidth}>{\raggedright\arraybackslash}p{0.31\textwidth}}
\hline
Module & Setting or change from reference & Reaction ($\mu$s) & $\rho$ & System interpretation \\
\hline
Reference & Integrated links~\cite{caune2026demonstrating}, $B_{\mathrm{out}}=15$, $\gamma=1.5$ & $39.58\pm0.30$ & 0.64 & Primary reference operating point ($287.2~\mu\mathrm{s}$ run time) \\
Router & 32 spectator patches, $30~\mathrm{ns}$ per active tile & 125.18 & 0.64 & Router saturates; mean queueing contribution $84.4~\mu\mathrm{s}$ \\
Task Scheduling & Commit span $W=5$, $B=U=3$ & 27.46 & 0.27 & Short temporal buffer across window boundaries \\
Task Scheduling & Commit span $W=3$, buffer $B=15$ & 163.85 & 1.49 & Heavy window overlap drives a growing backlog \\
Task Scheduling & No hand-over, $U=0$ & 33.24 & 0.64 & Commits pre-merge rounds with shortened buffer \\
Output & Zero post-merge context, $B_{\mathrm{out}}=0$ & 15.37 & 0.64 & No extra context rounds (Micro Blossom: $4.40~\mu\mathrm{s}$) \\
Fast-Decoder & Linear batch window scaling, $\gamma=1.0$ & 32.22 & 0.45 & Isolates sensitivity to batch length exponent \\
Converter, links & RFSoC link stages ($25$--$164~\mathrm{ns}$) & 36.69 & 0.64 & Isolates link reduction under $B_{\mathrm{out}}=15$ \\
Fusion & Cost of a whole patch instead of one boundary layer & 55.91 & 0.64 & High-cost fusion case across inter-tile seams \\
Fast-Decoder & Detection fraction $q=2.7\%$ & 77.53 & 1.13 & FPGA decoder exceeds sustained capacity \\
Fast-Decoder & Bulk detection fraction $q=8.5\%$ of Ref.~\cite{acharya2025quantum} & timeout & 3.23 & FPGA decoder falls behind the syndrome stream \\
Supply & Two factories, one ready state each, then 10 rounds per attempt at 20\% acceptance (A) & 40.10 & 0.64 & Supply waits stretch program to $615.2~\mu\mathrm{s}$ \\
Low-latency & RFSoC links, $B_{\mathrm{out}}=0$, $\gamma=1.0$ & $9.04\pm0.09$ & 0.45 & Optimistic contrast ($155.9~\mu\mathrm{s}$; Micro Blossom: $2.16~\mu\mathrm{s}$) \\
\hline
\end{tabular}
\end{table*}

For the faster projected ASIC, however, the NLDU leaves reference reaction time essentially unchanged ($26.3$ to $26.4~\mu\mathrm{s}$) and slows the low-latency contrast from $3.69$ to $6.6~\mu\mathrm{s}$ (versus $9.04$ to $8.1~\mu\mathrm{s}$ for the FPGA at $d=15$ and $10.9~\mu\mathrm{s}$ at $d=21$). The NLDU speeds up feedback when the downstream time saved on the critical path exceeds the added delay on that path.

Within Task Scheduling, window geometry, hand-over, and post-merge context set the final window length, while inter-tile fusion adds delay afterward (Table~\ref{tab:example-assumptions}). Relative to the $39.6~\mu\mathrm{s}$ reference, setting the commit span and buffers to $W=5, B=U=3$ cuts reaction time to $27.5~\mu\mathrm{s}$ ($\rho=0.27$) by shortening the temporal buffer across boundaries. With a small commit span ($W=3, B=15$), repeated decoding of the same rounds drives a growing backlog ($163.8~\mu\mathrm{s}$, $\rho=1.49$).

We next change one reference assumption at a time. Removing post-merge context ($B_{\mathrm{out}}=0$) drops reaction time to $15.4~\mu\mathrm{s}$. Linear batch scaling ($\gamma=1.0$) lowers it to $32.2~\mu\mathrm{s}$, and switching to RFSoC links alone yields $36.7~\mu\mathrm{s}$. Charging a full-patch decode rather than one boundary layer per interface raises the reference mean to $55.9~\mu\mathrm{s}$ (and the low-latency contrast to $23.2~\mu\mathrm{s}$).

In a shared software pool, task size and contention both matter. Each task groups at most $P_{\max}$ tiles. Scheduling policy then determines how much background work can delay a pending decision. Without spectator patches in the reference scenario, 64 and 256 PyMatching workers yield identical reaction times set by task granularity, rising from $78.7~\mu\mathrm{s}$ at $P_{\max}=1$ to $262.5~\mu\mathrm{s}$ at $P_{\max}=8$ (Fig.~\ref{fig:example-levers}f). By contrast, the load on 16 workers already exceeds nominal capacity ($\rho=1.22$, realized utilization $0.91$), stretching reaction time across $111.2$ to $354.1~\mu\mathrm{s}$.

For a $K$-worker pool, nominal offered load $\rho$ equals the run-averaged active tile count $\bar{n}_{\mathrm{active}}$ of seed~1 (program tiles plus spectators) times the steady parallel-window work per tile ($1.14$ worker-equivalents in the reference), divided by $K$. Because active-unit occupancy shifts slightly with program timing over the finite run, $\rho$ differs mildly across policies.

At $P_{\max}=1$, adding 16 or 64 idle spectators to the 16-worker pool pushes offered load to $\rho=2.32$ and $5.74$ under critical-first priority (realized utilization $0.95$, up from $\rho=1.22$ and $0.91$ without spectators). Under FIFO, the same spectator counts yield $\rho=2.37$ and $5.85$ (up from $\rho=1.09$ and $0.94$ utilization). With either spectator count, FIFO times out in all 20 seeds. Critical-first priority, however, completes all 14 rotations with mean reaction times of $160.1$ and $166.3~\mu\mathrm{s}$, while completed idle and storage windows incur elevated lag (first- and last-quarter means of $187.3$--$203.5~\mu\mathrm{s}$) at $0.95$ utilization. Priority protects critical decisions over this short workload. Under sustained overload, background work still accumulates.

In the low-latency contrast, the mean reaction times with 16, 64 and 256 workers agree within $1.2\%$ at each fixed task size. They range from $23.4$ to $115.5~\mu\mathrm{s}$ across task sizes. With 16 workers, $P_{\max}=1$ and 16 spectators, the mean is $38.6~\mu\mathrm{s}$ with priority versus $113~\mu\mathrm{s}$ under FIFO. Returning to the reference with 16 spectators, provisioning 64 workers lowers offered load to $\rho=0.59$ (utilization $0.49$) and yields identical $78.7~\mu\mathrm{s}$ reaction times under either policy (window lag $77$ to $62~\mu\mathrm{s}$).

Once a result is ready, the Output Module and controller determine when the dependent action can start (Sec.~\ref{subsec:decoder-output}). A clock-aligned schedule reserves dispatch slots $R,2R,\ldots$ rounds after each merge ends, rounding reaction time up to a multiple of $R\,T_{c}$ and deferring late decisions to the next eligible slot (Fig.~\ref{fig:example-levers}c). The dependency-driven baselines are $39.6~\mu\mathrm{s}$ (FPGA) and $20.9~\mu\mathrm{s}$ (Micro Blossom). With clock-aligned dispatch, reference FPGA decisions miss the first slot for small periods (e.g., $R=4, 8, 10$, yielding $41.2, 42.7,$ and $43.8~\mu\mathrm{s}$) and still miss $79\%$ of first slots at $R=32$ ($63.1~\mu\mathrm{s}$). At $R=40$, $94.6\%$ meet the first slot ($46.4~\mu\mathrm{s}$ mean, $88.0~\mu\mathrm{s}$ 95th percentile). This success rate is just below the $95\%$ open-symbol threshold in Fig.~\ref{fig:example-levers}c. The fraction meeting the first slot rises to $100\%$ at $R=48$ ($52.8~\mu\mathrm{s}$). By comparison, the Micro Blossom streaming model meets $100\%$ of first slots by $R=20$ ($22.0~\mu\mathrm{s}$).

In the low-latency contrast, $94.6\%$ of FPGA decisions meet $R=10$ ($11.6~\mu\mathrm{s}$ mean, $22.0~\mu\mathrm{s}$ 95th percentile) versus $9.04~\mu\mathrm{s}$ dependency-driven. Dependency-driven dispatch matches the mean latency of clock-aligned dispatch at $R=1$ and avoids the cost of waiting for slots at larger $R$. It requires a dynamic schedule that can vary between runs.

\subsection{Scope and implications}\label{subsec:example-scope}

The 498 frozen sweep entries (9{,}960 seed-runs) comprise 464 fully completed entries (9{,}280 runs) and 34 entries with timeouts. The latter contain 677 timed-out runs plus 3 completed runs in the three 19/20-timeout $q=4.05\%$ entries (9{,}283 completed runs total). Every fully completed entry passes causality, completeness, and resource-exclusivity checks with zero violations (maximum absolute mismatch between reaction time and summed critical-path contributions $0.0~\mathrm{ns}$). On timed-out runs, partial checks of the state reached at the time limit detect zero violations. On 100 randomized configurations, all 90 completed runs pass with zero failures (10 time out and are skipped), and the self-test catches all four planted faults (including task-volume corruption).

After two rounds of clarification, an independent implementation based solely on the finalized written protocol reproduces all nine tested dedicated-unit configurations across both operating points (excluding shared-pool PyMatching). Agreement lies within $1.1\%$ in mean reaction time (max $1.09\%$) and $0.61\%$ in mean program run time (max $0.604\%$ on whole-patch fusion). Comparing the independent implementation with the original gives mean reaction times of $39.53\pm0.30$ versus $39.58\pm0.30~\mu\mathrm{s}$ in the reference and $9.06\pm0.11$ versus $9.04\pm0.09~\mu\mathrm{s}$ in the low-latency scenario. The independent implementation uses the Student $t$ multiplier $2.093$ for 19 degrees of freedom, versus $1.96$ in the sweep. Both give the same nominal load $\rho$.

Our model and the hardware benchmarks differ in workload, decoder and timing endpoints. Isolating the contributions of host processing and decoding requires measurements on matched workloads with common timing endpoints. For a distance-5, 10-round memory at $q=8.5\%$, our compute-only PyMatching time is $3.38~\mu\mathrm{s}$ ($4.73~\mu\mathrm{s}$ with two fusion layers). The workstation experiment reports $63\pm17~\mu\mathrm{s}$ from receipt of the final round by the decoding software to return of the correction~\cite{acharya2025quantum}. In our Helios model, decoding, fusion and decoder communication together take $0.32~\mu\mathrm{s}$ after the final round. DECONET reports a last-round-to-result latency of $2.00\pm0.36~\mu\mathrm{s}$ on a two-logical-qubit, $3d$-round distance-5 merge-and-split benchmark~\cite{liyanage2025network}. This benchmark differs from the multi-logical-qubit scalability benchmark whose mean appears in Table~\ref{tab:decoder-status}.

For Stage~1, circuit-level noise simulations are needed to determine which window and pre-decoder settings meet a target logical error rate. Modeling drift also requires tracking how the Slow-Decoder and calibration loops update decoder priors. Resolving the far tail of the latency distribution beyond cycle discretization requires workloads much longer than 14 rotations.

Even on this short workload, a limited magic-state supply can extend program runtime with little change in reaction time. Replacing on-demand factories with two modeled cultivation factories (one ready state each, then an assumed 10 rounds per attempt with 20\% acceptance) keeps reference reaction time near $40.1~\mu\mathrm{s}$ but stretches total program runtime to $615.2~\mu\mathrm{s}$. When those two factories bind to fixed units, the greedy tile router leaves a merge unplaced in 15 of 20 reference seeds (14 of 20 in the low-latency contrast), showing the sensitivity of greedy routing to fixed factory locations.

In our superconducting model, reaction time at a commit point depends on syndrome acquisition, decoding and control along the critical path (Sec.~\ref{sec:decoder}). For scale, resource estimates for factoring 2048-bit RSA integers budget a $10~\mu\mathrm{s}$ reaction time at a $1~\mu\mathrm{s}$ cycle~\cite{gidney2025factor}. Within the configurations tested here, approaching a budget of that order points to streaming or low-latency hardware decoding, short communication links, and bounded post-merge context. The batch FPGA decoder reacts in $39.6~\mu\mathrm{s}$ under the reference assumptions and reaches $9.04~\mu\mathrm{s}$ only in the low-latency scenario. Reporting end-to-end latency $T_{\mathrm{e2e}}$ and its tail distribution at workload commit points directly addresses the benchmarking and tail-latency challenges identified in Sec.~\ref{subsec:decoder-status}.

Our superconducting example varies the Decoder Station for a prescribed compilation and quantum execution protocol. To examine physical execution and runtime compilation in the same Stage~1 loop, we now fix a short decoder latency and assume sufficient throughput. We retain the distance-$15$ surface code, the 14 logical rotations, and the need for mid-circuit feedback. We implement conditional operations with the gadgets available on each platform, first for neutral atoms and then for trapped ions. The logical workload is common to all three platforms. Each implementation has its own compilation, feedback timing conventions (merge end for superconducting circuits, decoded old-block records for neutral atoms, and measured-block records for trapped ions), and architectural assumptions. These choices determine which subsystem limits execution.

\section{Neutral atoms: shared readout and atom loss}
\label{sec:na-transversal}

The timing and loss calculations below correspond to Fig.~4c,d of the main text. In the loss calculation, the two return policies impose different completion conditions on each batch.

We model the execution of the four-qubit program with transversal gates on a zoned neutral-atom processor. Each $T$ injection transfers a logical qubit to a fresh block. Its former carrier and the check atoms share a readout lane, so the order in which the readout zone (R) measures them matters both for feedback and for atom reuse.

\subsection{Layout and implementation of a rotation}
\label{subsec:tb-layout}

\begin{figure}[!htbp]
\centering
\includegraphics[width=\columnwidth]{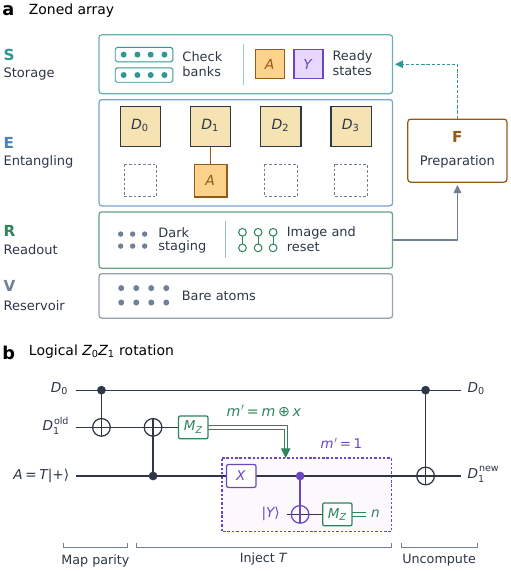}
\caption{A transversal $Z_0Z_1$ rotation on a zoned processor. (a) Symbols in S denote resource types, and dashed squares in E mark vacant docking sites. The solid arrow returns reset atoms from R to F using the shared acousto-optic deflector (AOD), and the dashed arrow delivers a requested resource from F to S through an independent port. (b) The first CNOT maps parity onto the old $D_1$, and the last removes it from the new carrier. For $m'=0$ the circuit skips the dashed box. For $m'=1$ it executes the boxed correction, whose measurement outcome $n$ updates the Pauli frame.}
\label{fig:tb-mechanism}
\end{figure}

The program starts in $\lvert+\rangle^{\otimes4}$. Each of its two Trotter steps applies $U(P)=\exp(-i\pi P/8)$ in three successive groups. The first contains the disjoint $Z_0Z_1$ and $Z_2Z_3$ rotations, the second contains $Z_1Z_2$, and the third contains all four $X_i$ rotations. The program ends with four logical $Z$ measurements. Each carrier in the entangling zone E is a distance-15 rotated surface-code block with 225 data sites and 224 check sites per extraction round. Storage S initially holds two ready check banks and accepts encoded inputs from the external preparation service F. Readout R has dark waiting sites and one lane for measurement and reset. Reservoir V holds the bare atoms reserved for a run that requires refill (Fig.~\ref{fig:tb-mechanism}(a)).

For a $Z_iZ_j$ rotation, a transversal CNOT maps parity onto $D_j$. A fresh $A=T\lvert+\rangle$ block then controls a CNOT onto the same target (Fig.~\ref{fig:tb-mechanism}(b)). Measuring the old $D_j$ in $Z$ leaves $A$ as its new carrier. If the old target enters injection with frame $X^xZ^z$, we use the logical outcome $m$ inferred from the terminal record and the required syndromes to form $m'=m\oplus x$. For $m'=0$, the new carrier has frame $Z^z$. For $m'=1$, we apply a physical logical $X$ along a weight-15 string on the new carrier, then use it to control a CNOT onto $Y=S\lvert+\rangle$. We measure $Y$ in $Z$ and, once its syndrome window closes, use the decoded bit $n$ to update the frame to $Z^{z\oplus n}$. The final parity CNOT uses the new target on either branch. For an $X_i$ rotation, two Hadamards replace the parity gates. Each acts on all 225 data sites and is followed by a site permutation to restore the block orientation. The parity CNOTs and Hadamards also propagate the Pauli frame by Clifford conjugation.

\subsection{Timing model and execution protocol}
\label{subsec:tb-services}

\begin{figure*}[tp]
\centering
\includegraphics[width=.92\textwidth]{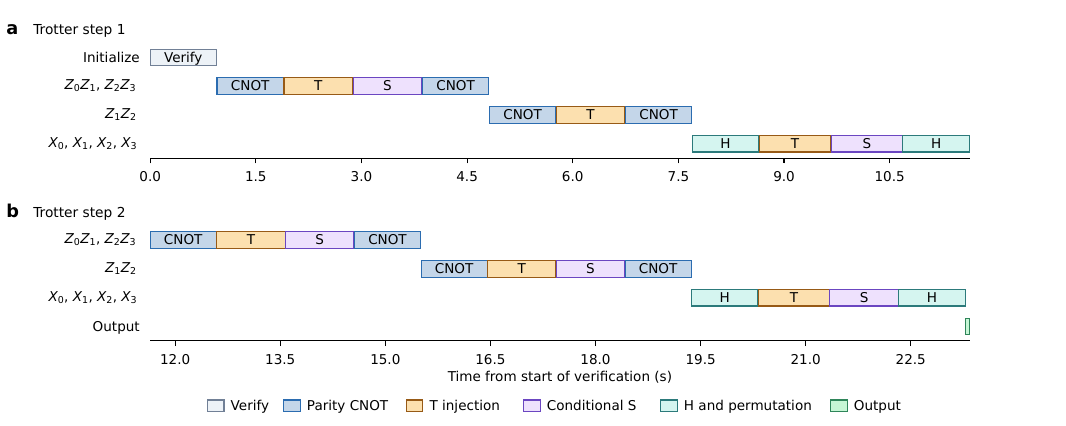}\\[2pt]
\includegraphics[width=.92\textwidth]{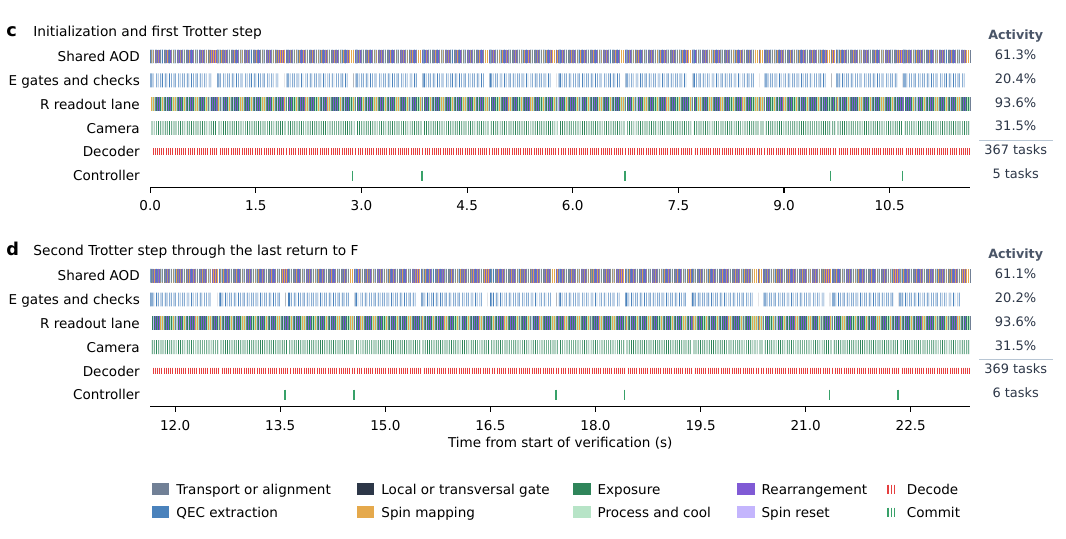}
\caption{Logical and physical schedules for the same execution with parallel optics. (a) and (b) The two Trotter steps. Each gate layer includes its subsequent check rounds. (c) and (d) Resource use through final clearance. An event appears on each resource it reserves. Percentages give the fraction of each panel interval occupied by a hardware resource. Short ticks mark decoder and controller task completions, with counts at right. All four panels measure time from the start of verification.}
\label{fig:tb-schedule}
\end{figure*}

\begin{figure*}[tp]
\centering
\includegraphics[width=.94\textwidth]{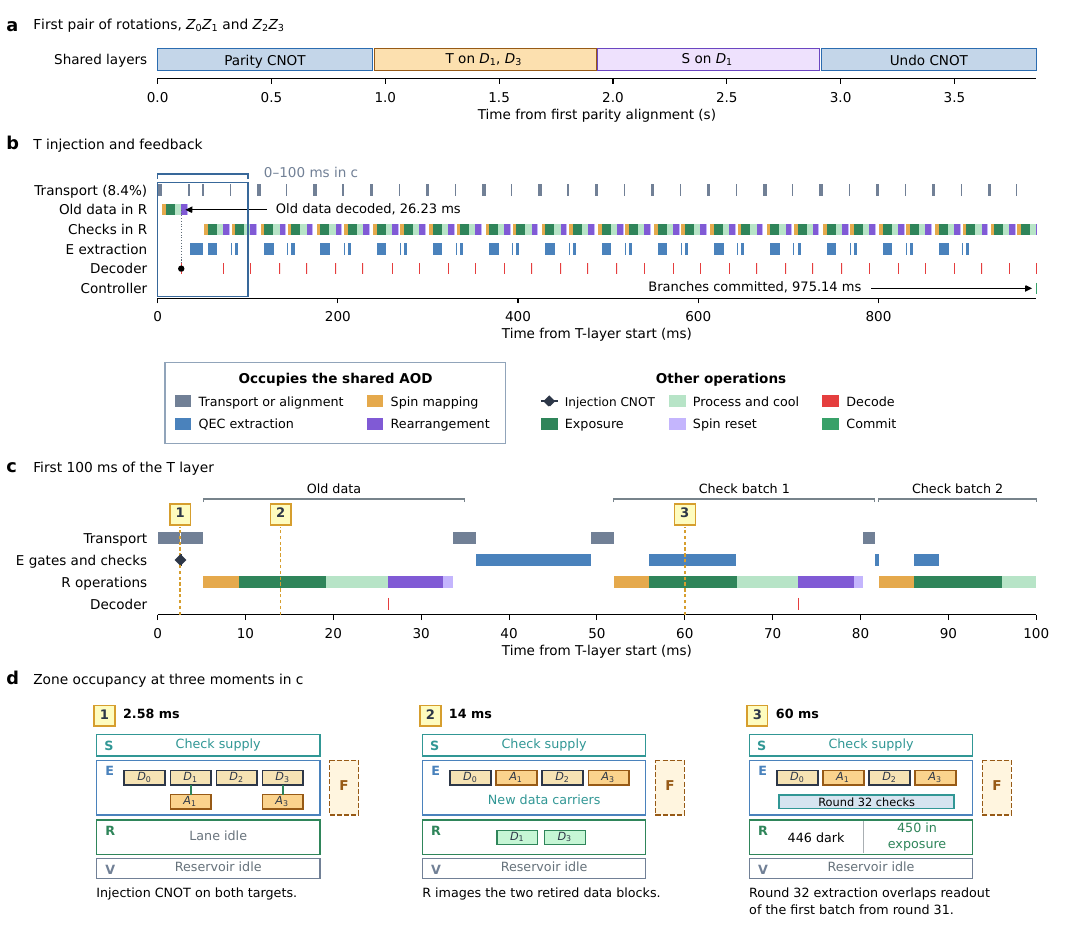}
\caption{Feedback in the first simultaneous $ZZ$ rotations. (a) Both rotations share the $T$ layer, and only $D_1$ needs correction. (b) The $T$ layer from first $A$ admission to branch commitment. The 26.23 ms marker denotes completion of packet processing for the old data. The joint decision still requires the subsequent syndrome records. (c) Its first 100 ms, boxed in (b). The diamond marks four injection pulses spanning 0.080 ms. Operations in the boxed legend use the shared AOD. (d) Zone occupancy at the three instants marked in (c). $A_1$ and $A_3$ become the carriers of $D_1$ and $D_3$.}
\label{fig:tb-feedback}
\end{figure*}

Table~\ref{tab:na-primitives} gives the component times from zoned processors~\cite{bluvstein2024logical,bluvstein2026architecture} and our extrapolations to four distance-15 blocks. One acousto-optic deflector (AOD) handles S to E, E to R and R to F transport, target alignment for parity CNOTs, and site permutations in E. Incoming resource states dock in gate position. An independent port delivers each input from F to S when transport to E can start. Preparation and loading add no delay. F can supply new inputs regardless of how many atoms return. We schedule transport and each block permutation as service intervals and assume compatible trajectories without resolving individual tweezer paths.

\begin{table}[!htbp]
\centering
\caption{Neutral-atom timing and capacity assumptions. M denotes a reported component time, D a value derived from it, and A a model assumption. We combine component values from different configurations in Ref.~\cite{bluvstein2026architecture} (Methods and Extended Data Fig.~3(d)). The larger readout zone and simultaneous extraction and imaging are assumptions of our model.}
\label{tab:na-primitives}
\footnotesize
\setlength{\tabcolsep}{2.4pt}
\renewcommand{\arraystretch}{1.12}
\begin{tabular}{@{}>{\raggedright\arraybackslash}p{.26\columnwidth}>{\raggedright\arraybackslash}p{.23\columnwidth}>{\raggedright\arraybackslash}p{.46\columnwidth}@{}}
\hline
Operation & Model value & Basis and scope \\
\hline
AOD transport or alignment & 1.285 ms per move & D, half a 2.57 ms ancilla exchange. A, at most 1,800 atoms on a compatible route. \\
Extraction wave & 0.47 ms, up to 128 pairs & M, interval between gate layers. A, one such interval per wave across $8\times16$ reported gate sites. \\
Aligned gate wave & 0.020 ms for CNOT, 0.005 ms for $H$ or $X$ & A, up to 128 pairs or 128 individually addressed atoms, respectively. \\
Readout batch & Up to 450 atoms & A, scaled from a reported capacity of 128 atoms, with two candidate positions per atom. \\
Spin mapping and exposure & 4 and 10 ms & M, spin-to-position conversion followed by camera exposure. \\
Cooling and rearrangement & 13.3 ms total & M, includes about 7 ms of processing. A, publish the record at 7 ms and reserve the AOD for the remaining 6.3 ms. \\
Spin reset & 1.1 ms & M, reinitialize after rearrangement. \\
Decode and feedback & 0.010 ms per packet, 0.070 ms per group commit & A, one decoder. One controller commits all bits together for each $T$ layer or active $S$ layer. \\
\hline
\end{tabular}
\end{table}

The program clock starts with 15 rounds of input verification. All four carriers then undergo $r$ check rounds after every gate layer, including the last, with $r=15$ in the reference run. Each of four extraction layers makes $4\times210=840$ contacts in seven waves of at most 128 pairs. One round thus occupies E and the AOD for $4\times7\times0.47=13.16$ ms of extraction and sends 896 checks to R in two batches. The two banks can alternate, but each retains its slot until its last batch returns to F.

\begin{figure*}[tp]
\ifdefined\SIincluded\hypertarget{si-atom-sweeps}{}\fi
\centering
\includegraphics[width=\textwidth]{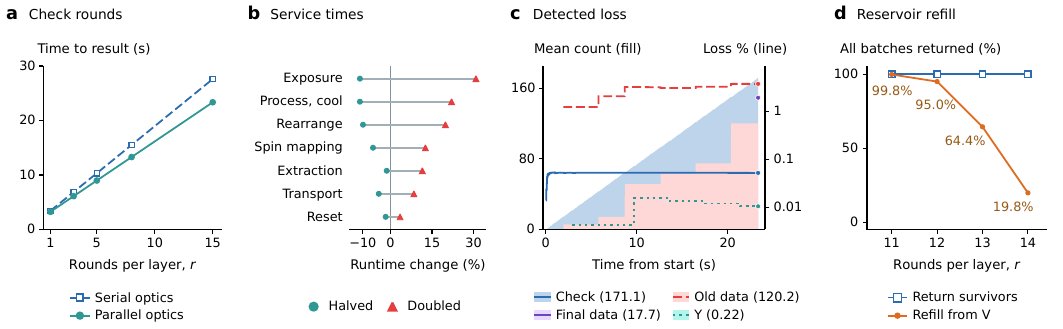}
\caption{Timing and atom loss on the reference measurement branch. (a) Time to the four logical results as the number of check rounds per layer changes. (b) Change in that time when one service duration is halved or doubled, with $r=15$ and parallel optics. (c) Each shaded area extends from zero to its role's mean cumulative loss count in 1,024 runs (left axis, final means in parentheses). Curves give the percentage lost among that role's site uses classified by the same time (right axis, logarithmic). (d) Percentage of 8,192 paired runs that return every batch to F at each setting. Each run begins with 15 verification rounds. The same number $r$ of check rounds follows each of the 23 gate layers. Within each pair, the two policies use identical loss samples for atoms sent to R until the first blocked batch. F accepts survivors with V off and requires a full batch with V on.}
\label{fig:tb-sweeps}
\end{figure*}

In R, spin-to-position conversion maps the basis states onto distinct sites. Under ideal classification, occupancy of the first or second gives $0$ or $1$, and two empty sites flag loss. These pairs are separate from the waiting sites in R. Decoding starts when processing releases the record, while the AOD rearranges the batch. With V off, as in Fig.~\ref{fig:tb-sweeps}(a)--(c), R resets and returns the survivors to F. If F requires full batches, the controller reserves atoms in V before the run according to the expected workload. R draws from the surviving reserve to fill observed vacancies before reset. If too few live atoms remain in V to fill the batch, the run stops at that request. The logical output of an injection already resides in E.

Both schedules assume that stationary data in E are protected during R illumination. Serial optics separate optical work in E and R. The parallel model further assumes that the hardware allows an R exposure during E extraction or an entangling pulse, while positioning and rearrangement still claim the AOD. After injection, both the old target and checks on the retained data can request service. Faults can propagate across the transversal CNOT~\cite{cain2024correlated}, so our feedback protocol waits for both the terminal measurement and the complete syndrome window. Decoding is ideal given these records.

\subsection{Execution schedule and feedback latency}
\label{subsec:tb-execution}

For the timing traces we inject no atom loss. The reference measurement branch consumes 14 $A$ states and nine $Y$ states. Each of six rotation groups has three unconditional layers, and five groups require a correction, giving 23 layers and $15+23r=360$ check rounds at $r=15$ (Fig.~\ref{fig:tb-schedule}). The four frame-corrected results are available at 27.604 s with serial optics and 23.340 s with parallel optics. The last return to F finishes at 27.613 and 23.349 s, respectively. The difference, 4.264 s, equals the optical overlap in this trace. Even before their return trips, the 720 check batches alone require $720\times28.4~\mathrm{ms}=20.448~\mathrm{s}$ on the lane. Including the 16 terminal batches and all returns, lane occupancy reaches 21.848 s, including 7.360 s of exposure. The 736 packets occupy the decoder for 7.36 ms in total. Six branch commits and five frame commits occupy the controller for 0.77 ms.

The first $ZZ$ pair enters its $T$ layer at 1900.330 ms (Fig.~\ref{fig:tb-feedback}). Across the 975.140 ms in panel (b), 64 transfers between zones occupy 82.240 ms (8.4\%). Panel (c) resolves individual moves. Extraction in E, spin mapping in R and rearrangement in R also reserve the AOD.

At moment 1 (2.58 ms), the incoming $A$ blocks are coupled to the old targets in E. The pulses end at 2.650 ms, and the AOD takes the targets to R in succession. Spin mapping starts at 5.220 ms. At moment 2 (14 ms), R is exposing their 450 atoms while the new carriers remain in E. Exposure ends at 19.220 ms, the record arrives at 26.220 ms, and the decoder finishes processing this packet at 26.230 ms during rearrangement. Reset and return finish at 34.905 ms.

The old targets have transport priority, so the next check bank waits in S during their exposure. After their return the bank enters E and round 31 starts extraction at 36.190 ms. At 55.920 ms R begins exposing the first 450 checks from round 31. By then the round 32 bank is in E, allowing extraction and exposure to proceed together, as moment 3 (60 ms) shows. The remaining 446 checks wait in the dark. Feedback still requires the records through round 45. The decoder finishes the last packet at 975.070 ms. The controller commits both branch bits at 975.140 ms (2875.470 ms on the program clock), 948.910 ms after processing of the old-target packet ends. The last batch still occupies R during rearrangement and reset. The first conditional $X$ pulse starts when reset ends, 7.320 ms after commitment (2882.790 ms on the program clock).

\subsection{Runtime sensitivity and detected atom loss}
\label{subsec:tb-policies}

With parallel optics, reducing the number of check rounds $r$ from 15 to 5, 3 or 1 shortens the time to the results from 23.340 s to 8.986, 6.115 or 3.244 s (Fig.~\ref{fig:tb-sweeps}(a)). Constant-round transversal protocols motivate the sweep~\cite{zhou2025low}, while choosing $r$ at a specified accuracy requires noisy decoding. Branch placement also matters. The program takes 19.413 s when four corrections using $Y$ resource blocks fall in one group and 22.319 s when they span four groups and add 45 rounds. Across 64 sampled ideal branches at $r=15$ the median is 22.356 s, with 5th and 95th percentiles of 21.338 and 24.289 s.

Panel (b) rescales one service at a time and reschedules the fixed branch. Doubling the exposure increases the time to the results by 30.9\%, while halving it saves 11.0\%. Exposure already overlaps extraction during part of the reference schedule. Halving the extraction wave alone saves 1.35\%. Readout width sets how often the entire lane is needed. Reducing the batch from 450 to 128 atoms raises the exposures per check round from two to seven and the time to 77.901 s, with transport capacity fixed at 1,800 atoms.

An atom can leave its trap long before readout identifies the vacant site~\cite{baranes2026leveraging}. We assign each atom an independent exponential lifetime of 150 s, using the reported vacuum lifetime of over 150 s on another device as a scale~\cite{chiu2025continuous}. For atoms read in R, the clock runs from verification or later admission until the start of exposure, and loss becomes visible when the classified record arrives. We assume ideal classification and no additional loss from gates, transport or imaging. We report 95\% intervals for mean counts using the sample mean plus or minus 1.96 standard errors across trials. In 1,024 runs on the fixed branch, the 322,560 check-site uses per run yield a mean of 171.14 losses (95\% interval for the mean, 170.32--171.96). The 6,075 other uses, comprising 3,150 old data, 2,025 $Y$ and 900 final data sites, yield 138.07 losses (137.34--138.79).

The shaded counts and percentage curves in panel (c) rank old data and checks differently. Old data account for fewer losses than checks, 120.18 against 171.14 per run, but a larger fraction of old data are lost, 3.815\% against 0.053\%. The fraction across all noncheck roles is 2.273\%. Each record adds surviving and lost sites to its role's denominator. Checks are replaced every round, whereas a data carrier can remain in E for several layers. Pooling individual loss events across trials, we find median detection delays of 3.116 s for old data and 0.058 s for checks. A logical failure estimate would require a noisy circuit and a decoder that uses the flagged sites.

For Fig.~\ref{fig:tb-sweeps}(d) we use parallel optics and extend the six-row reservoir of up to 196 atoms in Ref.~\cite{bluvstein2026architecture} to nine rows of 33 initially occupied sites. We chose this capacity to probe the onset of reserve depletion as $r$ increases. We load 297 atoms into V before verification and do not replenish the stock during the run. Atoms waiting in V are lost independently with the same 150 s mean lifetime as those sent to R. We assume the controller knows which donors survive and can draw from any row without another exposure. At the start of rearrangement we withdraw one live donor per vacancy. The AOD can transfer up to 16 donors in each 1.285 ms move. Across the four settings, the largest refill used 47 donors in three moves (3.855 ms), within the 6.3 ms rearrangement interval. We assume no extra time for locating donors or routing them from different rows. A run that completes under both policies therefore returns its last batch to F at the same time under either policy. When F accepts survivors, all 8,192 runs complete at each of the four settings. When F requires full batches, the reserve suffices in 99.8\%, 95.0\%, 64.4\% and 19.8\% of runs at $r=11$, 12, 13 and 14, respectively.

\section{Trapped ions: transport, cooling and feedback}
\label{sec:qccd-transversal}

Figure~4f of the main text counts outbound and inbound transit for transversal CNOTs, including teleportation. The broader transport share reported alongside Fig.~4e also includes supply docking and reset and return. Both conventions assign hops within a syndrome round to the round time.

On a quantum charge-coupled device (QCCD) trapped-ion processor, electrode voltages shuttle ions between storage, gate, and measurement zones~\cite{pino2021demonstration,moses2023race,ransford2025helios}. As in the neutral-atom schedule, the QCCD compiler brings distance-15 rotated surface-code blocks together for transversal gates and returns them to syndrome extraction. Here, however, junction transport, finite gate-zone parallelism, sympathetic cooling, and physical ion reuse govern the schedule.

We compile the same four-qubit program using only transversal gates. We assign a fixed decoding latency to each decision and explicitly schedule the physical carrier blocks drawn from an abstract magic-state supply service. Our primary \emph{reference scenario} models finite gate-zone parallelism with Helios-style 2:1 batched cooling and $r=d=15$ check rounds per transversal layer, matching the neutral-atom reference. We compare this reference with an accelerated $r=1$ check schedule and an optimistic \emph{idealized scenario} featuring single-wave parallel gates, incremental re-cooling, and the same sorting-hop duration but shorter split and merge times. The baseline assumes conflict-free parallel junction routing. We vary a transit congestion factor to model contention between blocks.

\begin{figure*}[tp]
\centering
\includegraphics[width=0.94\textwidth]{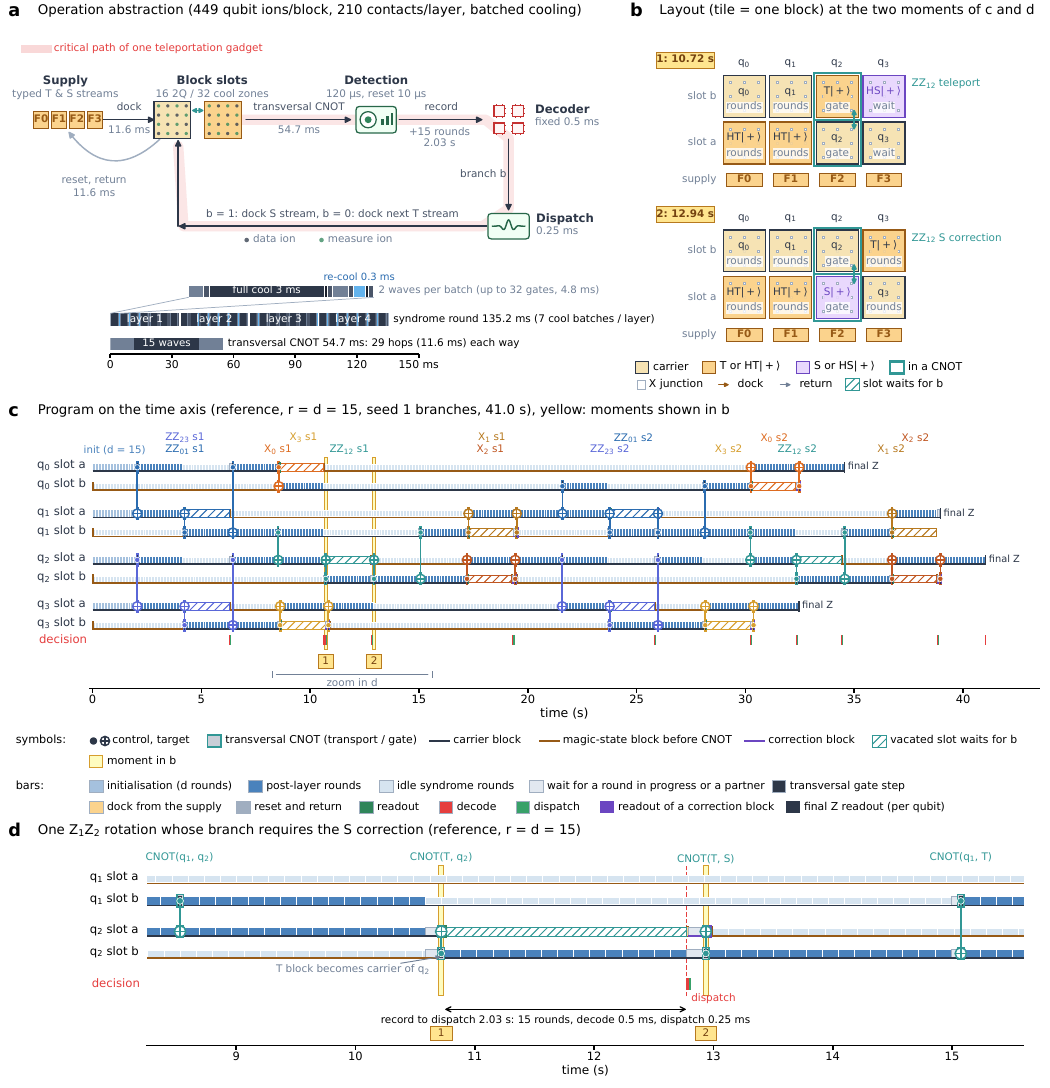}
\caption{Transversal execution of the four-qubit program on the reference QCCD machine ($r=d=15$, Helios-style 2:1 batched cooling), using the colours of Figs.~\ref{fig:example-system} to \ref{fig:example-levers}. (a)~The teleportation gadget docks a $T$ block from the qubit's magic-state stream into the free slot, applies a transversal CNOT, and reads out the old block while the new carrier runs $r=15$ syndrome rounds. Reset and return of the old block can overlap these rounds. The next $S$ or $T$ block can dock once the slot is free, the decision is dispatched and the supply is ready. The bars break down a syndrome round ($135.2~\mathrm{ms}$) and a transversal CNOT ($54.7~\mathrm{ms}$) using Table~\ref{tab:qccd-primitives}. The enlarged 2:1 batch pairs a fully cooled gate step ($3.36~\mathrm{ms}$) with an incrementally re-cooled step ($0.66~\mathrm{ms}$), with up to 16 two-qubit gates per wave. Each gate step follows a $0.40~\mathrm{ms}$ transport hop. Including both hops, the batch takes about $4.8~\mathrm{ms}$ for up to 32 two-qubit gates. The dark sliver denotes the $70~\mu\mathrm{s}$ entangling gate with two $5~\mu\mathrm{s}$ single-qubit basis changes. (b)~Layout at the times marked in c and d. Each tile holds one distance-15 block ($449$ qubit ions), the supply row holds separate $T$ and $S$ streams for each qubit, outlined tiles participate in a transversal CNOT, arrows mark docking, and labels show each block's activity. (c)~The full program with $r=d=15$ for the branch outcomes of seed~1 ($41.0~\mathrm{s}$). Rows are block slots and decisions, symbols and bars follow the legend (dark blue bars mark prescribed post-layer rounds while light blue-grey bars show ongoing idle syndrome rounds on active carrier and docked magic-state blocks), and transversal CNOTs are coloured by rotation as in Fig.~\ref{fig:example-system}c. Short events have a minimum display width. Dispatch appears next to decoding. (d)~The $Z_1Z_2$ rotation of the first Trotter step, whose branch requires an $S$ correction ($2.03~\mathrm{s}$ from measured-block record to dispatch). T denotes the $T\lvert+\rangle$ block that becomes the new carrier of $q_2$, and the dashed line marks branch dispatch.}
\label{fig:qccd}
\end{figure*}

\subsection{Operation abstraction and compilation}
\label{subsec:qccd-ops}

The hardware abstraction reduces every logical operation to measured transport and gate primitives paired with explicit architectural assumptions (Table~\ref{tab:qccd-primitives}). Each code block resides on a two-dimensional grid of capacity-two traps joined by X junctions. Each trap holds up to two qubit ions plus sympathetic coolants. The capacity-two grid follows a compiler study of surface-code cycles~\cite{jones2025architecting}. Local multispecies junction transport has been demonstrated experimentally~\cite{delaney2024scalable}.

A distance-$15$ rotated surface-code block holds $225$ data ions and $224$ measure ions. Its syndrome round consists of four balanced interaction layers, each executing $d(d-1)=210$ active contacts ($196$ bulk weight-four checks and $14$ active weight-two boundary checks, matching the neutral-atom contact count). In each contact, a measure ion crosses one junction to a data neighbour, merges, cools, undergoes a two-qubit entangling gate bracketed by two single-qubit basis rotations, and splits. Parallel detection, optical-pumping reset, and two basis-change single-qubit gates then close the fourth layer.

To reflect finite zone parallelism, our reference adopts the 2:1 cooling-to-gate zone ratio of the 98-qubit Helios processor (8 cooling-capable operation zones per 4 simultaneous two-qubit gate zones~\cite{ransford2025helios}). Each active block of 449 qubit ions thus receives 16 simultaneous two-qubit gate zones and 32 cooling-capable zones ($3.56$ gate zones per 100 qubit ions, comparable to Helios's $4.08$). The 210 contacts per layer execute in $\lceil 210/16\rceil=14$ gate waves grouped into 7 cooling batches.

Each pair of waves shares one $3~\mathrm{ms}$ full ground-state cooling cycle across the 32 cooling-capable zones. The first wave takes a $3.362~\mathrm{ms}$ full gate step ($3.0~\mathrm{ms}$ cooling, $140.8~\mu\mathrm{s}$ merge, $70~\mu\mathrm{s}$ entangling gate, two $5~\mu\mathrm{s}$ single-qubit gates, and $140.8~\mu\mathrm{s}$ split). The second wave then shifts into the 16 entangling zones with a $300~\mu\mathrm{s}$ incremental re-cooling step ($0.662~\mathrm{ms}$ gate step).

Moving a crystal past neighbouring ions in a populated capacity-two grid requires conditional sorting. We model each grid step using a $400~\mu\mathrm{s}$ sorting-hop proxy. This duration comes from the $2.5~\mathrm{kHz}$ $^{138}\mathrm{Ba}^+$--$^{171}\mathrm{Yb}^+$ conditional swap-or-stay exchange~\cite{delaney2024scalable}, matching the Ba--Yb element pair of Helios's $^{137}\mathrm{Ba}^+$--$^{171}\mathrm{Yb}^+$ crystals. We also test an optimistic $125~\mu\mathrm{s}$ bare-transit time derived from the $750~\mu\mathrm{m}$ spacing and $6~\mathrm{m/s}$ transport speed of Ref.~\cite{burton2023transport}.

Under conflict-free routing and non-blocking wave transfer, each syndrome layer takes $33.76~\mathrm{ms}$. With $120~\mu\mathrm{s}$ simultaneous detection of all 224 measure ions and no added protection time, a reference round takes $135.2~\mathrm{ms}$. In the idealized scenario, the $60~\mu\mathrm{s}$ low-crosstalk setting shortens a round from $4.284$ to $4.224~\mathrm{ms}$.

For a transversal CNOT, we model the 225 data ions of one block crossing $2d-1=29$ junctions each way ($23.20~\mathrm{ms}$ round-trip transit at $400~\mu\mathrm{s}$/hop). Verifying that all 225 ions can move simultaneously requires a schedule that resolves occupancy at each junction. The 225 gates execute in an interleaved 15-wave sequence with 8 fully cooled waves and 7 incrementally re-cooled waves. With overlapping intra-zone shifts, the sequence takes $31.52~\mathrm{ms}$. Including transit brings one transversal CNOT to $54.7~\mathrm{ms}$.

Together with check depth $r$ and inter-block scheduling, the ratio of transversal CNOT duration to syndrome round duration determines which phase dominates the critical path. In the reference scenario, one transversal CNOT costs only $0.40$ of a syndrome round. By contrast, our idealized scenario runs every extraction layer and transversal CNOT in a single wave with $300~\mu\mathrm{s}$ incremental re-cooling, $128~\mu\mathrm{s}$ bare split/merge, and the same $400~\mu\mathrm{s}$ Yb--Ba sorting hop (holding the ion species fixed). A syndrome round then falls to $4.28~\mathrm{ms}$---close to the roughly $4.1~\mathrm{ms}$ cycle estimated in the compiler study of Ref.~\cite{jones2025architecting}---while a transversal CNOT takes $23.8~\mathrm{ms}$, or $5.6$ rounds. Note that this idealized limit assumes both single-wave parallelism and incremental-only cooling after 29-hop block transit, while removing the 10\% split/merge overhead. In our $r=1$ grid, transversal-CNOT transit alone exceeds half the critical path only near this high-parallelism, short-cooling limit. Earlier trapped-ion CNOT studies also identified junction crossings as a major cost~\cite{gutierrez2019transversality}.

Each logical rotation is compiled via gate teleportation~\cite{zhou2000methodology}, eliminating any need for a transversal Hadamard on data blocks. Specifically, a $Z_iZ_j$ rotation applies $\mathrm{CNOT}(i,j)$, teleports $T$ onto qubit $j$ using a fresh $T\lvert+\rangle$ control block, measures the old carrier of $j$ in $Z$, and closes with $\mathrm{CNOT}(i,j)$ on the new carrier. An $X_i$ rotation uses the $H$-conjugated circuit with an $HT\lvert+\rangle$ target block and $X$-basis readout of the old carrier; conjugation is built into the resource state and circuit, avoiding any transversal Hadamard. Combining the measured outcome $m$ with the old carrier's Pauli frame $X^xZ^z$ yields the branch bit: $b=m\oplus x$ for $Z$-type rotations and $b=m\oplus z$ for $X$-type rotations. When $b=1$, the gadget invokes a non-Pauli Clifford correction---$SX$ for $Z$ type or $(HSH)Z$ for $X$ type---using the qubit's $S$ stream for the phase gate and tracking the Pauli part in the frame. A QCCD experiment demonstrated the related conditional $SX$ correction on a Steane code~\cite{mayer2024benchmarking}. In the $Z$ case, the new $T\lvert+\rangle$ carrier controls a transversal CNOT onto a fresh $S\lvert+\rangle$ block, which is measured in $Z$ (outcome $n$), reset, and returned to the $S$ stream, updating the carrier's frame to $(x',z')=(b,\,z\oplus b(1\oplus n))$. In the $X$ case, a fresh $HS\lvert+\rangle$ block controls a transversal CNOT onto the new $HT\lvert+\rangle$ carrier, is measured in $X$ (outcome $n$), reset, and returned to the $S$ stream. The retained carrier acquires frame $(x\oplus b(1\oplus n),\,b)$. In both cases, the old carrier measured during $T$ teleportation returns to the $T$ stream, while the model assumes that $n$ is available for frame tracking when needed, with no separate decoding delay.

Execution follows gadget dependencies across a fixed layout of block slots and typed supply streams. Each logical qubit owns two active tile slots and two dedicated supply streams: one for $T\lvert+\rangle$ (or $HT\lvert+\rangle$) magic states and one for $S\lvert+\rangle$ (or $HS\lvert+\rangle$) correction states. Holding one physical block per stream by default gives 8 supply blocks plus 4 initial data blocks (12 blocks total). A fresh block docks from the matching stream into the free slot ($2d-1=29$ hops), while a measured block undergoes reset ($10~\mu\mathrm{s}$) and returns ($29$ hops) to its own stream, causing the logical qubit to alternate slots. Because the next block docked into a vacated slot depends on the pending branch ($S$ stream for $b=1$, $T$ stream otherwise), docking begins only after branch dispatch. Every stream serves one qubit and one resource type, ensuring strictly time-ordered requests and returns. Prefix causality tests verify this rule across 22 configurations (including reference, idealized, and congestion variants) over 12 random branch patterns with every decision flipped in turn: the tested slot-event types and times agree before dispatch of the flipped decision. In addition, an independent deterministic implementation written solely from the text protocol reproduces all 18 benchmark and sensitivity run times (maximum raw difference $1.42\times 10^{-14}~\mathrm{s}$) and both reference 64-seed quantile triples to reported precision.

After a transversal layer, each participating block that retains data runs $r$ syndrome rounds. Each block continues idle rounds until its first eligible boundary for the next gate. If a partner is ready later, the earlier block waits without further checks. Each branch decision waits for both the measured block's record and these $r$ rounds on the new carrier to provide the measurement and syndrome records needed for joint decoding of faults propagated across the CNOT~\cite{cain2024correlated}.

In each Trotter step, the compiler schedules the rotations in the order $Z_0Z_1, Z_2Z_3, Z_1Z_2, X_0, X_1, X_2, X_3$. For the representative seed-1 trace, the sequence of branch outcomes $(0,0,1,0,1,1,1,1,0,0,1,0,1,1)$ triggers eight $S$ corrections out of 14 rotations (versus nine in the neutral-atom trace). The program closes with four terminal $Z$ measurements ($120~\mu\mathrm{s}$ detection plus $5~\mu\mathrm{s}$ single-qubit gate) and a final $0.5~\mathrm{ms}$ decode. Runtime ends there. Supply reset, return and preparation affect runtime when they delay a subsequent operation.

As in the neutral-atom reference, our primary schedule uses $r=d=15$. To isolate the timing effect of check depth, we also evaluate a single-round schedule ($r=1$) motivated by constant-round transversal protocols~\cite{zhou2025low}. Even at $r=1$, each data block retains the full initialization sequence of the reference schedule, beginning with a reset and a single-qubit gate ($15~\mu\mathrm{s}$) followed by $d=15$ rounds ($2.03~\mathrm{s}$, nearly the record-to-dispatch interval at $r=15$). The $r=d$ and $r=1$ schedules thus differ in their post-layer checks. Choosing the minimum $r$ for a target logical error rate requires circuit-level noisy decoding.

\begin{table}[!htbp]
\centering
\caption{Trapped-ion primitives of the timing model in the reference and the idealized scenario. M, measured on hardware; D, derived from a measurement; A, architectural assumption. Both scenarios share the same Yb--Ba ion-species hop duration so that parallelism and cooling are separated from species choice.}
\label{tab:qccd-primitives}
\footnotesize
\setlength{\tabcolsep}{2.5pt}
\renewcommand{\arraystretch}{1.15}
\begin{tabular}{@{}>{\raggedright\arraybackslash}p{0.25\columnwidth}>{\raggedright\arraybackslash}p{0.16\columnwidth}>{\raggedright\arraybackslash}p{0.13\columnwidth}>{\raggedright\arraybackslash}p{0.39\columnwidth}@{}}
\hline
Primitive & Reference & Idealized & Source \\
\hline
Two-qubit gate & $70~\mu\mathrm{s}$ & $70~\mu\mathrm{s}$ & M, Helios entangling operation~\cite{ransford2025helios} \\
Cooling before a two-qubit gate & $3~\mathrm{ms}$ / $0.3~\mathrm{ms}$ (2:1 batched) & $300~\mu\mathrm{s}$ & M/A, Helios full cooling and one-zone re-cooling~\cite{ransford2025helios} \\
Single-qubit gate & $5~\mu\mathrm{s}$ & $5~\mu\mathrm{s}$ & M/A, $5~\mu\mathrm{s}$ $\pi/2$ pulse (M~\cite{pino2021demonstration}); two per CNOT (A) \\
Split or merge & $140.8~\mu\mathrm{s}$ & $128~\mu\mathrm{s}$ & M/D/A, bare $128~\mu\mathrm{s}$ (M~\cite{pino2021demonstration}) plus an assumed 10\% overhead in the reference, cross-platform transfer (A) \\
Detection, reset & $120$, $10~\mu\mathrm{s}$ & $120$, $10~\mu\mathrm{s}$ & M/A, $120~\mu\mathrm{s}$ parallel detection charged per round ($60~\mu\mathrm{s}$ low-crosstalk variant), reset~\cite{pino2021demonstration} \\
Junction hop & $400~\mu\mathrm{s}$ & $400~\mu\mathrm{s}$ & D/A, compound sorting-hop proxy from $2.5~\mathrm{kHz}$ $^{138}\mathrm{Ba}$--$^{171}\mathrm{Yb}$ swap-or-stay~\cite{delaney2024scalable} ($313~\mu\mathrm{s}$ Ba--Sr and optimistic $125~\mu\mathrm{s}$ bare-transit~\cite{burton2023transport} sensitivity variants) \\
Gate / cooling zones per block & 16 / 32 & one wave & A, Helios 2:1 cooling-to-gate zone ratio~\cite{ransford2025helios} \\
Decoder, dispatch & $0.5$, $0.25~\mathrm{ms}$ & $0.5$, $0.25~\mathrm{ms}$ & A, dispatch set to the upper bound on result-distribution latency in Ref.~\cite{RyanAnderson2021} \\
\hline
\end{tabular}
\end{table}

\subsection{Schedule and timing}
\label{subsec:qccd-timing}

In the reference scenario, syndrome rounds govern runtime under both check-round schedules (Figs.~\ref{fig:qccd}c and~\ref{fig:qccd-levers}a). At the full-distance reference $r=d=15$, the representative run takes $41.01~\mathrm{s}$ ($2.03~\mathrm{s}$ cold-start initialization plus $38.98~\mathrm{s}$ post-initialization execution). The 64-seed median is $41.08~\mathrm{s}$ (5th--95th percentiles $36.70$--$43.37~\mathrm{s}$). In the representative run, the critical path comprises $89.0\%$ post-layer syndrome rounds, $4.9\%$ initialization, $3.6\%$ round-phase and partner alignment waits, $1.4\%$ transversal gate steps, $1.0\%$ inter-block transport (transversal-CNOT transit, with docking and return hidden off the critical path), and under $0.1\%$ decoding and dispatch. This breakdown groups costs by schedule phase, so intra-round junction hops ($16.6\%$ of each $135.2~\mathrm{ms}$ round) and cooling sit inside syndrome rounds. Adding initialization and post-layer intra-round hops to inter-block transport (excluding hops on partner blocks during alignment waits) yields $16.6\%$ of the $r=d$ critical path.

Dropping check depth to $r=1$ cuts runtime by $5.9\times$ to $6.94~\mathrm{s}$ ($2.03~\mathrm{s}$ initialization plus $4.92~\mathrm{s}$ execution). The 64-seed median is $7.01~\mathrm{s}$ (5th--95th percentiles $6.43$--$7.41~\mathrm{s}$). At $r=1$, initialization and alignment together take longer than post-layer rounds. The critical path comprises about $35\%$ post-layer rounds, $29.2\%$ initialization, $21.5\%$ alignment waits, $8.2\%$ transversal gate steps, $6.0\%$ inter-block transport ($16.7\%$ adding initialization and post-layer intra-round hops), and under $0.1\%$ decoding and dispatch.

\begin{table*}[t]
\centering
\caption{Sensitivity of QCCD runtime to individual changes in the seed-1 schedule. Each row varies one setting from the reference in Table~\ref{tab:qccd-primitives}. Percentages give the change in total runtime at the indicated check depth, relative to $41.01~\mathrm{s}$ at $r=15$ and $6.94~\mathrm{s}$ at $r=1$. The last three rows report changes at fixed delays.}
\label{tab:qccd-sensitivities}
\footnotesize
\renewcommand{\arraystretch}{1.10}
\begin{tabular*}{\textwidth}{@{\extracolsep{\fill}}llrr@{}}
\hline
Setting & Change from reference & $r=15$ & $r=1$ \\
\hline
Cooling batches & Serial 1:1 full cooling & $63.82~\mathrm{s}$ ($+55.6\%$) & $10.70~\mathrm{s}$ ($+54.2\%$) \\
Gate parallelism & 64 two-qubit gate zones per block & $12.06~\mathrm{s}$ ($-70.6\%$) & $2.30~\mathrm{s}$ ($-66.8\%$) \\
 & 4 two-qubit gate zones per block & $155.05~\mathrm{s}$ ($+278.1\%$) & $24.82~\mathrm{s}$ ($+257.4\%$) \\
Full cooling time & $1~\mathrm{ms}$ & $24.18~\mathrm{s}$ ($-41.0\%$) & $4.22~\mathrm{s}$ ($-39.2\%$) \\
 & $300~\mu\mathrm{s}$ & $18.24~\mathrm{s}$ ($-55.5\%$) & $3.22~\mathrm{s}$ ($-53.6\%$) \\
Hop overlap & Hop during the preceding gate wave & $34.89~\mathrm{s}$ ($-14.9\%$) & $6.06~\mathrm{s}$ ($-12.7\%$) \\
Junction hop time & $313~\mu\mathrm{s}$ (Ba--Sr) & $39.63~\mathrm{s}$ ($-3.4\%$) & $6.79~\mathrm{s}$ ($-2.2\%$) \\
 & $125~\mu\mathrm{s}$ (bare transit~\cite{burton2023transport}) & $36.11~\mathrm{s}$ ($-11.9\%$) & $5.92~\mathrm{s}$ ($-14.7\%$) \\
Transit congestion & $2\times$ inter-block transit time & $41.38~\mathrm{s}$ ($+0.9\%$) & $7.31~\mathrm{s}$ ($+5.3\%$) \\
 & $3\times$ inter-block transit time & $41.88~\mathrm{s}$ ($+2.1\%$) & $7.81~\mathrm{s}$ ($+12.5\%$) \\
Slot interleaving & One hop between slots, two per extraction layer & $47.26~\mathrm{s}$ ($+15.2\%$) & $7.55~\mathrm{s}$ ($+8.7\%$) \\
\hline
Decoder latency & $200~\mathrm{ms}$ per decision & $+2.29\%$ & $+13.53\%$ \\
 & $1~\mathrm{s}$ per decision & $+16.08\%$ & $+94.99\%$ \\
Supply preparation & $1~\mathrm{s}$ per returned supply block & $0.00\%$ & $+10.64\%$ \\
\hline
\end{tabular*}
\end{table*}

The checks on the new carrier account for nearly all the time from measurement record to branch dispatch. For every decision, dispatch follows the measured-block record by $2.03~\mathrm{s}$ at $r=d$ and $135.8~\mathrm{ms}$ at $r=1$, corresponding to the $r$ rounds on the new carrier and the subsequent classical processing. Outbound transport for the correction CNOT begins after docking and round alignment ($+134.4~\mathrm{ms}$ after dispatch in Fig.~\ref{fig:qccd}d).

Increasing gate parallelism and shortening cooling expose the cost of transport. In the idealized scenario (single-wave gates, $300~\mu\mathrm{s}$ cooling, same $400~\mu\mathrm{s}$ Yb--Ba sorting hop), runtime drops to $1.72~\mathrm{s}$ at $r=d$. Post-layer rounds still occupy $67.1\%$ and inter-block transport takes $26.9\%$ ($24.2\%$ transversal-CNOT transit plus $2.7\%$ docking, reset and return). Because four $0.40~\mathrm{ms}$ hops account for $37.3\%$ of each $4.28~\mathrm{ms}$ idealized round, adding post-layer intra-round hops lifts that share to $52.0\%$ ($53.4\%$ including initialization hops).

Reducing the check depth in the idealized scenario to $r=1$ lowers runtime to $0.68~\mathrm{s}$. Inter-block transport now occupies $75.2\%$ of the critical path ($61.5\%$ transversal-CNOT transit and $13.7\%$ docking, reset and return), or $82.0\%$ including initialization and post-layer intra-round hops.

How sensitive is this shift to the assumed hop time? Substituting the optimistic $125~\mu\mathrm{s}$ bare-transit time~\cite{burton2023transport} in the idealized architecture further lowers runtime to $1.09~\mathrm{s}$ at $r=d$ ($13.3\%$ inter-block transport, $26.4\%$ adding initialization and post-layer hops) and $0.286~\mathrm{s}$ at $r=1$. Even under bare transit at $r=1$, inter-block transport still accounts for $50.7\%$ of the critical path ($45.6\%$ transversal-CNOT transit; $56.5\%$ adding initialization and post-layer hops). With either hop time, inter-block transport dominates the idealized $r=1$ schedule.

Because a syndrome round lasts $2.5$ times as long as a transversal CNOT in the reference, aligning round phases between partner blocks becomes the main scheduling overhead once check depth is reduced. An operation must wait for the round in progress on each participating block. In Fig.~\ref{fig:qccd}d, for example, the $S\lvert+\rangle$ block docks within $11.6~\mathrm{ms}$ and then waits $123~\mathrm{ms}$ for the ongoing round on the new carrier. Such alignment waits represent $3.6\%$ of the $r=d$ critical path and $21.5\%$ at $r=1$, versus $1.3\%$ and $4.4\%$ in the idealized scenario.

The compiler can reduce these waits by choosing when to dock a block. Enforcing a global round clock slows the reference by $2.2\%$ at $r=d$ and $12.9\%$ at $r=1$. Conversely, just-in-time docking when a gadget becomes ready shifts later round phases and trims runtime by $0.9\%$ ($r=d$) and $5.2\%$ ($r=1$).

Table~\ref{tab:qccd-sensitivities} compares changes to the same QCCD schedule at two check depths. Within a round, overlapping each wave's one-junction hop with the preceding wave's gate step shortens a syndrome round from $135.2$ to $114.4~\mathrm{ms}$.

Gate-zone availability and cooling affect runtime primarily through the duration of a syndrome round (Figs.~\ref{fig:qccd-levers}a and b). Replacing 2:1 cooling batches with serial 1:1 full cooling per wave ($210.8~\mathrm{ms}$/round) lengthens every round.

\begin{figure*}[tp]
\centering
\includegraphics[width=\textwidth]{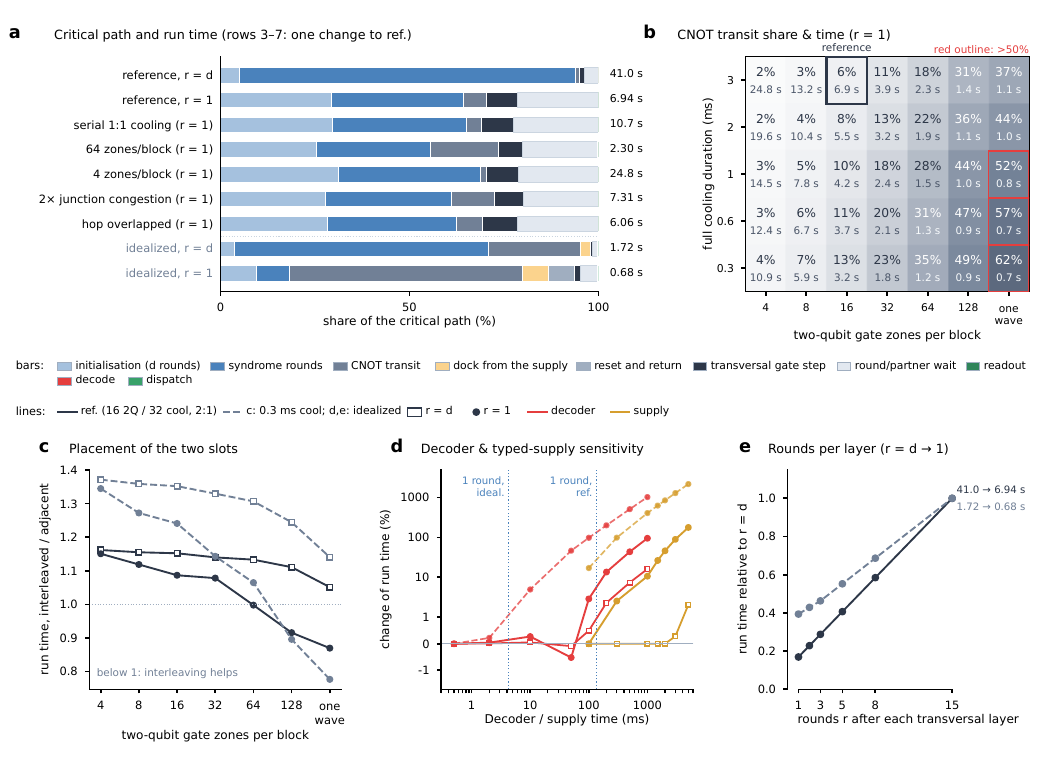}
\caption{What sets the QCCD run time (reference $r=d=15$ primary, followed by $r=1$, single-change variants, and idealized contrast). (a)~Composition of the critical path by schedule phase and total run time for the reference ($r=d$ and $r=1$), five single changes to the reference at $r=1$ (including serial 1:1 cooling and $2\times$ junction congestion), and the idealized scenario ($r=d$ and $r=1$). (b)~Share of transversal-CNOT transit in the $r=1$ critical path (excluding docking, reset, return and intra-round hops), with run time below, against two-qubit gate zones per block and full-cooling duration (2:1 batched cooling, other primitives as in the reference); red outlines mark shares above 50\%. (c)~Run time with interleaved slots relative to adjacent slots for $3~\mathrm{ms}$ and $0.3~\mathrm{ms}$ full cooling at $r=d$ and $r=1$ (rightmost point: single wave for both extraction layers and transversal CNOTs). (d)~Change of run time against decoder latency per decision and preparation time of a returned type-specific supply block for the reference ($r=d$ and $r=1$) and idealized ($r=1$) scenarios, with both round durations marked ($135.2$ and $4.28~\mathrm{ms}$). The abscissa is logarithmic, the ordinate is linear between $-1\%$ and $1\%$ and logarithmic beyond, negative shifts arise from round-phase alignment, and extremes quoted in the text come from denser scans. (e)~Run time against the number of check rounds $r$ after each transversal layer, normalized to $r=d=15$. All results use the branch outcomes of seed~1, and lines join evaluated points.}
\label{fig:qccd-levers}
\end{figure*}

At either check depth, increasing the number of gate zones per block from 16 to 64 saves more time than reducing the hop time from $400$ to $125~\mu\mathrm{s}$. More zones allow the controller to complete each round in fewer waves of gates and cooling.

Long rounds also limit the effect of inter-block congestion. Without resolving individual junction schedules, we model congestion by multiplying inter-block transit times by $2\times$ or $3\times$ while keeping the $135.2~\mathrm{ms}$ round fixed. This congestion scaling adds only $0.9\%$ or $2.1\%$ at $r=d$ and $5.3\%$ or $12.5\%$ at $r=1$ (raising inter-block transport share to $11.4\%$ and $16.0\%$). Inserting incremental re-cooling every 10 transit hops adds under $0.2\%$, while adding $2~\mathrm{ms}$ per round for readout sheltering and recoil cooling adds $1.5\%$ ($r=d$) and $1.4\%$ ($r=1$).

A layout change can save time well before transport takes up half the runtime. On the $r=1$ design grid of Fig.~\ref{fig:qccd-levers}b, the $50\%$ transport crossover depends on which hops are counted. Transversal-CNOT transit alone (plotted in Fig.~\ref{fig:qccd-levers}b) exceeds $50\%$ only in the single-wave column at $\le 1.0~\mathrm{ms}$ full cooling. Its share is $61.5\%$ at $0.3~\mathrm{ms}$, $57.3\%$ at $0.6~\mathrm{ms}$, and $52.3\%$ at $1.0~\mathrm{ms}$, falling to $36.7\%$ at $3~\mathrm{ms}$.

Counting all inter-block transport adds docking, reset and return but excludes intra-round hops. The crossover then occurs at 128 zones (two waves per layer) at $\le 0.6~\mathrm{ms}$ cooling ($60.0\%$ at $0.3~\mathrm{ms}$ and $57.0\%$ at $0.6~\mathrm{ms}$, where transversal-CNOT transit alone is $49.1\%$ and $46.6\%$).

Adding initialization and post-layer intra-round hops (excluding hops during alignment waits) shifts the $50\%$ threshold further to 64 zones at $0.3~\mathrm{ms}$ cooling ($52.7\%$), 128 zones at $\le 1.0~\mathrm{ms}$ ($59.4\%$--$70.9\%$), and single-wave extraction and transversal CNOTs at $\le 2.0~\mathrm{ms}$ ($53.9\%$--$82.0\%$). At $3~\mathrm{ms}$ full cooling, however, even this combined hop share stays below $50\%$ across all zone counts ($13.0\%$--$41.3\%$, and $16.7\%$ at the 16-zone reference).

The benefit of changing the layout depends on which hops it shortens (Fig.~\ref{fig:qccd-levers}c). Interleaving each qubit's two slots allows one-junction teleportation CNOTs at the cost of two-junction check hops. This layout lengthens both reference schedules. In the idealized schedule it saves $23.2\%$ at $r=1$ but costs $15.1\%$ at $r=d$.

For the seed-1 branch pattern, we tested this trade-off at every integer zone count from 1 to 210 with $3~\mathrm{ms}$ cooling. Interleaving slows $r=d$ everywhere ($+4.8\%$ to $+16.5\%$). For $r=1$, interleaving increases runtime below 57 zones ($+2.0\%$ to $+15.8\%$) and reduces it from 57 to 209 zones ($-0.2\%$ to $-8.4\%$). The change reaches $-14.1\%$ at 210 zones---where 210-contact extraction runs in one wave while 225-ion CNOTs still take two waves---compared with $-13.0\%$ in the full single-wave column of Fig.~\ref{fig:qccd-levers}c.

Slow rounds also absorb classical decoding and supply preparation latency through distinct mechanisms (Fig.~\ref{fig:qccd-levers}d). We model decoding and dispatch as an independent fixed-latency service for each decision, without shared queueing. Once the $r$ post-teleportation rounds have finished, a longer decoding delay mainly affects runtime if it pushes dispatch past a round boundary on a waiting block.

Evaluated in $0.1~\mathrm{ms}$ steps, decoder latencies from $0.5$ to $200~\mathrm{ms}$ shift reference $r=d$ runtime by only $-0.1\%$ to $+2.8\%$. At reference $r=1$, the shift spans $-0.7\%$ to $+3.2\%$ up to $50~\mathrm{ms}$ and $-0.7\%$ to $+16.8\%$ up to $200~\mathrm{ms}$. By contrast, in the idealized scenario a $10~\mathrm{ms}$ decoder latency already adds $4.0\%$ ($r=d$) and $4.9\%$ ($r=1$).

A supply block can undergo preparation between its return and its next use. This interval determines how much preparation time the schedule can absorb for each block type. Assuming verified states of known frame, one block per type per qubit, and zero storage-protection overhead while idle in supply, returned blocks wait $2.02$ to $19.3~\mathrm{s}$ (median $2.22~\mathrm{s}$) at $r=d$ and $124~\mathrm{ms}$ to $2.30~\mathrm{s}$ (median $325~\mathrm{ms}$) at $r=1$. Scanning in $1~\mathrm{ms}$ steps, supply preparation up to $3~\mathrm{s}$ shifts reference $r=d$ runtime by only $-0.2\%$ to $+0.8\%$. At $r=1$, preparation up to $0.5~\mathrm{s}$ shifts runtime by $-1.5\%$ to $+4.7\%$. Across $0$--$1~\mathrm{s}$ the change ranges from $-1.5\%$ to $+12.4\%$.

Combining $200~\mathrm{ms}$ decoding with $1~\mathrm{s}$ preparation adds just $2.3\%$ at $r=d$ ($42.0~\mathrm{s}$) and gives a combined change of $+21.3\%$ at $r=1$ ($8.42~\mathrm{s}$). At idealized $r=1$, $100~\mathrm{ms}$ preparation already adds $17.0\%$. A late decision can cost a full round if dispatch misses a boundary. Preparation delays execution only once it exhausts the interval before reuse, which depends on round duration and check depth $r$.

\begin{table*}[tp]
\centering
\caption{Scheduling the same distance-15 adaptive Ising workload on three platforms. Each model measures feedback between the events listed in the second column. Superconducting results are means over 20 seeds. The neutral-atom and QCCD results use the reference branch and the seed-1 branch, respectively.}
\label{tab:cross-platform-synthesis}
\footnotesize
\setlength{\tabcolsep}{4pt}
\renewcommand{\arraystretch}{1.18}
\begin{tabular*}{\textwidth}{@{\extracolsep{\fill}} >{\raggedright\arraybackslash}p{0.145\textwidth} >{\raggedright\arraybackslash}p{0.215\textwidth} >{\raggedright\arraybackslash}p{0.321\textwidth} >{\raggedright\arraybackslash}p{0.25\textwidth}@{}}
\hline
Platform & Feedback interval & Timing within each model & Compiler or runtime decision \\
\hline
Superconducting circuits (Sec.~\ref{sec:example}) &
End of the lattice-surgery merge to the start of the correction-patch measurement. &
Mean reaction time falls from $39.6~\mu\mathrm{s}$ for the reference batch decoder to $9.04~\mu\mathrm{s}$ for batch decoding or $2.16~\mu\mathrm{s}$ for streaming in the low-latency scenario. &
Schedule decoding windows around the merge and align the correction measurement with the first available cycle. \\[3pt]
Neutral atoms (Sec.~\ref{sec:na-transversal}) &
End of processing of the old-target packet to the joint branch commit for the first $ZZ$ pair. &
Overlapping exposure with extraction cuts time to the logical results from $27.60$ to $23.34~\mathrm{s}$ at $r=15$. With parallel optics and $r=1$, it falls to $3.24~\mathrm{s}$. &
Order readout batches so that checks on the new carriers reach the decoder in time. Schedule atom returns and optional refills on the same transport system. \\[3pt]
Trapped ions (Sec.~\ref{sec:qccd-transversal}) &
Receipt of the measured block's readout record to dispatch of the conditional branch. &
At $r=15$, the idealized hardware reduces runtime from $41.0~\mathrm{s}$ to $1.72~\mathrm{s}$. On that hardware, reducing $r$ to 1 brings runtime to $0.68~\mathrm{s}$ and raises the inter-block transport share from $26.9\%$ to $75.2\%$. &
Choose block placement and docking times jointly with the check schedule. Allow for decoding and preparation before each block is needed. \\
\hline
\end{tabular*}
\end{table*}

Check depth $r$ is the dominant protocol lever (Fig.~\ref{fig:qccd-levers}e). Reducing $r$ from $d=15$ to $1$ accelerates the reference by $5.9\times$ ($41.0$ to $6.94~\mathrm{s}$, or $7.9\times$ excluding cold-start initialization) and the idealized run by $2.5\times$ ($1.72$ to $0.68~\mathrm{s}$).

The reference allocation for four distance-15 logical qubits uses 12 physical blocks of 449 qubit ions, totaling 5{,}388 qubit ions, or 10{,}776 ions with 1:1 sympathetic coolants. Allocating 16 simultaneous two-qubit gate zones and 32 cooling-capable zones per slot gives 128 and 256, respectively, across eight active slots. For experimental scale, Helios integrates 98 qubit ions across four simultaneous two-qubit and eight cooling-capable zones~\cite{ransford2025helios}. Meanwhile, a cryogenic wiring blueprint for roughly 1{,}000 qubits budgets 855 linear sites and 171 junctions~\cite{malinowski2023wire}, and an early distance-3 color-code experiment ran below $200~\mathrm{ms}$ per cycle~\cite{RyanAnderson2021}.

Reserving all 10{,}776 ions until final decoding corresponds to $122.8$ ion-hours at $r=d$ and $20.8$ ion-hours at $r=1$ (versus $5.2$ and $2.0$ ion-hours in the idealized scenario), underscoring strict budgets on transport-induced leakage and motional heating. Helios measures transport and cooling errors with random-pairing sequences without two-qubit gates. The reported quantity is per-qubit memory infidelity, distinct from a whole-machine failure rate or a rate per ion-hour. Its average is $6.0(3)\times 10^{-4}$ at depth 1 (including $4.4(2)\times 10^{-4}$ leakage) and $84(5)\times 10^{-4}$ at depth 8~\cite{ransford2025helios}.

Cold-start initialization of the four data blocks takes $2.03~\mathrm{s}$ ($4.9\%$ at $r=d$, $29.2\%$ at $r=1$), and the baseline assigns no storage-protection rounds to idle supply blocks. The supply scan varies preparation and verification delays.

At Helios-like zone density, gate-zone parallelism and cooling determine the syndrome-round duration. With conflict-free routing and non-blocking wave transfer, runtime depends on that duration, check depth $r$, and round-phase alignment. At $3~\mathrm{ms}$ cooling, interleaving shortens the $r=1$ schedule (seed~1) from 57 zones upward but lengthens the $r=d$ schedule at every zone count tested.

At $r=1$, interleaving can thus save time below the $50\%$ transport threshold. Transversal-CNOT transit alone exceeds $50\%$ in the single-wave column at $\le 1.0~\mathrm{ms}$ cooling, while adding docking, reset and return lowers the threshold to 128 zones at $\le 0.6~\mathrm{ms}$. Counting hops within initialization and post-layer rounds but excluding alignment waits lowers it to 64 zones at $0.3~\mathrm{ms}$. With this broadest definition, transport accounts for $16.7\%$ of runtime at the 16-zone, $3~\mathrm{ms}$ reference.

The effect of classical feedback also depends on check depth. In the reference configuration at $r=1$, a $1~\mathrm{s}$ decoder latency nearly doubles total runtime ($+95.0\%$, $13.5~\mathrm{s}$) and makes decoding and dispatch the largest phase of the critical path ($51.7\%$). The time available for classical feedback thus depends on the quantum schedule. A decoding delay can extend the critical path when it pushes dispatch past the end of a waiting block’s syndrome round.

\section{Cross-platform implications for architectural evolution}\label{sec:cross-platform-synthesis}

The same logical rotation places different demands on the controller in the three schedules (Table~\ref{tab:cross-platform-synthesis}). In lattice surgery the controller needs the decoded merge parity to choose a measurement basis. In both teleportation schedules, the controller waits for the old carrier’s measurement and the syndrome records from the new carrier.

The critical path to that decision determines where faster processing can save time. In the superconducting low-latency scenario, batch decoding accounts for $77\%$ of the reaction time. For the streaming decoder without a separate fusion step, the delay depends on link latency, final decoding and cycle alignment. The batch and streaming models complete the program in $155.9~\mu\mathrm{s}$ and $115.6~\mu\mathrm{s}$, respectively.

In the neutral-atom schedule, readout batches compete for a single optical lane even when exposure overlaps extraction. Halving extraction time then saves only $1.35\%$ at $r=15$. Readout scheduling must account for atom returns and optional refills, which share the same transport system.

In the QCCD reference trace, post-layer checks occupy $89\%$ of the critical path at $r=15$. Faster cooling and greater gate parallelism can change which layout gives the shorter runtime. Interleaving each qubit's two slots lengthens the reference schedule at both check depths but shortens the idealized schedule at $r=1$ (Fig.~\ref{fig:qccd-levers}c).

These examples suggest a division of work between the compiler and the runtime system. The compiler can preserve the logical dependencies across platforms and expose the operations that may proceed while a decision is pending. The runtime system can then use that time for checks, transport or state preparation. As hardware improves, the time available for this work can shrink. To decide whether fewer checks suffice, we need the logical error rate of the revised circuit and the tail of the feedback latency distribution under contention (Sec.~\ref{sec:budgets}). These quantities determine whether the shorter schedule can meet the same reliability and timing targets with the available resources.

\ifdefined\SIincluded

  \end{bibunit}
  \makeatletter
  \immediate\write\@auxout{\string\gdef\string\@extra@binfo{}}
  \makeatother
\fi

\fi

\end{document}